\documentclass[11pt]{article}

\usepackage{placeins}

\usepackage{amsmath,amssymb,amsopn}
\usepackage{amsthm}
\usepackage{bm}
\usepackage{amssymb}                 
\usepackage{mathtools}
\usepackage{pdflscape}
\usepackage{comment}
\usepackage[utf8]{inputenc}
\usepackage{natbib}
\usepackage{stackrel}
\usepackage{enumerate}
\usepackage{setspace}
\usepackage{longtable}
\usepackage{adjustbox}
\usepackage{graphics}
\usepackage{graphicx}
\graphicspath{{images/}}
\usepackage{caption}
\usepackage{subcaption}
\usepackage{multirow}
\usepackage{placeins}
\usepackage{textcomp}
\usepackage{tabularx}
\usepackage{booktabs}

\usepackage{array}
\usepackage{rotating}
\usepackage{epstopdf}
\usepackage{dcolumn}
\usepackage[para,flushleft]{threeparttable}
\usepackage{hyperref}
\usepackage[margin=1in]{geometry}
\usepackage{changepage}
\usepackage{setspace} 
\usepackage{footmisc}
\usepackage{verbatim}
\usepackage{lscape}  
\usepackage{xcolor}
\usepackage{authblk}

\newtheorem{assumption}{Assumption}
\newtheorem{theorem}{Theorem}

\newtheorem{lemma}{Lemma}
\newtheorem{proposition}{Proposition}

\title{\Large{CUSUM tests of common-break models\thanks{We would like to thank Siegfried Hörmann, Dominik Wied, participants of the DEXA Workshop 2022, the MATRIX Workshop ``Multivariate Dependence Modelling: Theory and Applications'', and participants in research seminars at TU Munich, TU Dresden, University of Cologne, Monash University, RMIT University, and University of Melbourne for useful comments and feedback.}}}

\author[1]{Hans Manner\thanks{Corresponding author: Universit\"{a}tsstr. 15/F4, 8010 Graz, Austria. hans.manner@uni-graz.at}}
\author[2]{Sven Otto}

\affil[1]{Department of Economics, University of Graz}
\affil[2]{Institute of Econometrics and Statistics, University of Cologne}

\date{\small{\today}}



\begin{document}
\maketitle
\onehalfspace

\begin{abstract}
We develop CUSUM tests for assessing the adequacy of common-break models for multivariate time series. Multivariate changepoint procedures can detect breaks with greater power and estimate their locations more precisely than separate univariate analyses, but assume that breaks occur at the same time across series. We propose tests of this assumption with power against a broad range of alternatives, including different break dates, temporary shifts and smooth changes. One approach treats common breaks as a common feature and uses linear combinations of the data to eliminate them. Maximizing the standardized CUSUM statistic over these linear combinations leads to a projection-based test. We also develop residual-based tests that remove the estimated common breaks directly. The tests extend to multivariate regression models with stable slope coefficients and multiple common intercept breaks. We derive asymptotic null distributions that account for estimation of the common break dates and model parameters and allow critical values to be tabulated. Local power analysis shows that projection can improve power by reducing dimension, but has no local power against additional changes in the common-break direction, which the residual tests can detect. We examine finite-sample performance through Monte Carlo simulations. An application to disaggregated US inflation reveals heterogeneity in the adequacy of common-break specifications, even when allowing for multiple breaks.
\end{abstract}

\begin{quote}

\end{quote}

\newpage
\noindent
\section{Introduction}
Testing and dating structural change in time series models is a topic that continues to draw attention in the econometrics and statistics literature. In this paper we propose tests for the null hypothesis of common mean breaks at unknown dates in a multivariate time series. Our tests can be viewed as specification tests for a fitted common-break model, without specifying the form or number of additional changes under the alternative.

The related literature is vast and offers a number of approaches for testing and dating changepoints at unknown points in time; see, e.g., the key contributions by \cite{Andrews1993} or \cite{Bai1997b} for single breakpoint and \cite{BaiPerron1998} for multiple breaks. This literature has been carefully surveyed in \cite{Perron2006, Perron2008}, \cite{AH2013}, or \cite{CasiniPerron2019}, and we refer the interested reader to these references for a systematic literature review. 

A popular approach to structural break testing is the CUSUM approach studied in \cite{PKK89}, \cite{PK90}, and \cite{PK92}, which form the basis for the approach developed in this paper.  A related more general approach is the fluctuation test studied in \cite{KH95}. These approaches are extended to monitoring structural change in \cite{CSW96} and \cite{LHK00}. \cite{inclan1994cumsum} adapt CUSUM tests to changes in variances, whereas \cite{AHHR2009} test for changepoints in the whole covariance matrix. 

Estimating changepoints based on multivariate data does not only result in higher power of the tests but in more precise estimation of the break location and narrower confidence intervals around the point estimates \citep{BaiLumsdaineStock1998}. \cite{QuPerron2007} provide a general treatment of breakpoints in multivariate regression allowing for multiple (partial) breakpoints both in regression coefficients and the error covariance matrix based on a likelihood ratio type statistic. Using multivariate data also provides clear advantages for monitoring procedures with higher power and shorter detection times \citep{GKP13,Hoga2017}. Studies relying on panel data for break estimation are  \cite{Bai2010}, \cite{Kim2011},  \cite{BaltagiFengKao2016} and \cite{OkuiWang2021}. \cite{BreitungEickmeier2011} study breaks in dynamic factor models. 

All of these papers assume that the breakpoints are common across series/equations. While this is often a reasonable assumption, it is rarely tested formally. Using a vector autoregressive model, \cite{BlattCandelonManner2015} rely on the framework by \cite{QuPerron2007} and distinguish breaks in conditional mean, error variance and error correlation and test their equality using bootstrap, however without theoretical justification. \cite{OttoStark2022} compare the location in copula-based dependence measures based on a heuristic using bootstrapped confidence intervals. \cite{OP2018} is the first paper to formally address the problem of testing whether breakpoints in different parameters of a multivariate regression model are distinct under general conditions. Under the null parameters within or across equations break at the same date, whereas under the alternative the break dates are not the same. They propose a quasi likelihood ratio test based on normally distributed error that is also valid under non-normality. The limiting null distribution depends on nuisance parameters that need to be estimated, and critical values are obtained by simulation. Their approach is extended in \cite{KimOkaEstradaPerron2020} to breaks in trends and it is applied to study global warming. 

Our paper is concerned with testing the equality of these breaks when their location is unknown based on a CUSUM type statistic. One of our proposed approaches is a projection test based on the observation that under the null hypothesis there exist linear combinations of the time series that do not have breakpoints. Breaks are thus treated as common features proposed in \cite{EK1993} that can be eliminated by linear combinations and we use the term co-breaking to describe this behavior.\footnote{\cite{HM07} study a related problem, but use the term co-breaking in a different way from what is meant here. They study the existence and economic interpretation of linear combinations that eliminate deterministic breaks assumed to be present in the data and treat these relationships as structural properties of the system. However, their analysis differs from the problem we study as they assume break dates to be known.} Unless there are only two series, the number of such linear combinations is infinity so the choice of the linear combination is a concern. We show that the linear combination leading to the largest CUSUM statistic is equivalent to projecting the data onto the null space spanned by all possible linear combinations. This allows for a computationally cheap test statistic. We also construct residual-based CUSUM tests from the common-break fit, which retain changes that may be removed by projection. The test can easily be applied to the situation of multiple co-breaks that only require a method for determining the number of breaks and estimating their locations such as the one proposed in \cite{BaiPerron1998}. Furthermore, the tests extend to common intercept shifts in static and dynamic regression models with stable slope coefficients. They thus allow applied researchers to assess whether a fitted common intercept shift adequately describes the data after controlling for regressors. A similar approach has recently been proposed in \cite{JK23}, however under the more restrictive assumption of diagonal error covariance across equations.  

While our framework is not as general as the one in \cite{OP2018}, our tests are much simpler to implement, computationally fast and easily applicable in higher-dimensional data. Furthermore, our tests have power against a broad range of alternatives and our simulations show that they have significantly more power than the \cite{OP2018} test for some alternatives.  We derive asymptotic null distributions accounting for estimation of the common break date, regime means, regression coefficients and long-run covariance matrix. The limiting distributions depend only on the dimension, the chosen norm and the common break fraction, allowing critical values to be tabulated. Our local power analysis characterizes the departures detected by the different procedures. The residual tests have nontrivial local power against additional breaks, temporary shifts and smooth changes whenever these cannot be absorbed into the two regime means. Projection can improve power by reducing the dimension of the limiting Brownian process, but has no local power against changes entirely in the common-break direction. Monte Carlo simulations show that the tests perform well in finite samples and that none of the different versions clearly dominates the others. 

We apply our methodology to testing for common mean shifts in monthly US CPI components at various levels of disaggregation and find that co-breaks cannot be assumed to hold in general, but only for subsets of the series. Allowing for multiple common breaks weakens the evidence against co-breaking for some of the components. A related analysis with three special aggregates was performed by \cite{OP2018} building on the analysis of \cite{Clark2006}, focusing on the reduction in persistence when allowing for (common) breaks in inflation. These findings are relevant in the light of the literature on inflation forecasts based on disaggregated data using hierarchical approaches such as \cite{CCR2010}, \cite{Weiss2018}, \cite{CPS2020} and \cite{Barkan2023}. Knowledge of (non) co-breaking may be relevant for improving such forecasts. Furthermore, monitoring approaches for inflation as suggested in \cite{GKP13} may be sharpened by knowledge of co-breaking behavior.

The rest of the paper is structured as follows. Section \ref{Sec:locationmodel} introduces the testing problem and develops the co-break tests for location models with a single breakpoint. Local power is studied in this setting. Section \ref{Sec:regression} extends the tests for intercept co-breaks in regression models with multiple breaks. Monte Carlo simulations are presented in Section \ref{Sec:MC} and an application to US CPI components can be found in Section \ref{Sec:App}. Section \ref{Sec:Conc} concludes the paper and technical proofs are in the appendix along with tables containing critical values.

\section{Co-break testing in location models}\label{Sec:locationmodel}

This section studies how to test the equality of changepoints in a
multivariate location model. Section \ref{Sec:setup} introduces the testing
problem and the null hypothesis of interest. The choice of weights that
yields linear combinations eliminating a common break is analyzed in
Section \ref{Sec:null}. Section \ref{Sec:feasible} introduces feasible
versions of the proposed tests and summarizes their asymptotic theory under the null hypothesis.
Section \ref{Sec:localpower} studies local power of the tests in the location model.
The extension to multivariate regression models and the corresponding
general asymptotic theory are developed in Section \ref{Sec:regression}.

\subsection{The co-break testing problem}\label{Sec:setup}

Consider the multivariate time series
\begin{equation}\label{eq:model}
Y_t=(Y_{1t},\ldots,Y_{dt})'=\mu_t+\varepsilon_t,
\qquad t=1,\ldots,T,\qquad d\geq2,
\end{equation}
with mean vector \(\mu_t=(\mu_{1t},\ldots,\mu_{dt})'=E(Y_t)\)
and mean-zero stochastic term \(\varepsilon_t\). Throughout, \(d\) is fixed.

\begin{assumption}\label{as:mixing}
The process \((\varepsilon_t)_{t\in\mathbb Z}\) satisfies
\(E(\varepsilon_t)=0\) and
\(\sup_{t\in\mathbb Z}E(\|\varepsilon_t\|_2^r)<\infty\)
for some \(r>2\), where \(\|\cdot\|_2\) denotes the Euclidean norm.
Moreover, \((\varepsilon_t)_{t\in\mathbb Z}\) is \(\alpha\)-mixing of size
\(-4r/(r-2)\), and the long-run covariance matrix
$
\Omega_\varepsilon
=\lim_{T\to\infty}\operatorname{Var}
(T^{-1/2}\sum_{t=1}^T\varepsilon_t)
$
exists and is positive definite.
\end{assumption}

These weak-dependence conditions yield the functional central limit theorem
(FCLT)
\begin{equation}\label{eq:FCLT}
\frac1{\sqrt T}\sum_{t=1}^{\lfloor Tz\rfloor}\varepsilon_t
\Rightarrow\Omega_\varepsilon^{1/2}W_d(z),
\qquad z\in[0,1],
\end{equation}
where \(W_d\) is a \(d\)-variate standard Brownian motion (see, for example, Theorem 7.30 of \citealt{white2001}).
Throughout, ``\(\Rightarrow\)'' denotes weak convergence in the \(d\)-fold càdlàg space on \([0,1]\), equipped with the Skorokhod topology, and $A^{1/2}$ denotes the symmetric positive-definite square root of a
positive-definite matrix $A$.

Testing for structural breaks in \(\mu_t\) is a well-understood statistical
problem (see, for example, \citealt{AH2013}). The usual workhorse is the
multivariate CUSUM process
\[
\mathcal Q_T(z;Y_{1:T})
=\frac1{\sqrt T}\Bigg(
\sum_{t=1}^{\lfloor Tz\rfloor}Y_t
-\frac{\lfloor Tz\rfloor}{T}\sum_{t=1}^T Y_t
\Bigg),
\qquad z\in[0,1],
\]
with \(Y_{1:T}:=(Y_1,\ldots,Y_T)\).
Under a constant mean, this process converges weakly to
\(\Omega_\varepsilon^{1/2}B_d\), where
\(B_d(z)=W_d(z)-zW_d(1)\) is a \(d\)-variate standard Brownian bridge.
Applying a suitable functional to the CUSUM process therefore yields
a test statistic for the presence of structural change. For instance,
\cite{horvath1999} propose
$\max_{1\leq k\leq T}\|\widehat\Omega_\varepsilon^{-1/2}
\mathcal Q_T(k/T;Y_{1:T})\|_2$,
where \(\widehat\Omega_\varepsilon\) consistently estimates
\(\Omega_\varepsilon\).

Such a test has power against various forms of mean change. A common
case in econometric research is a single common breakpoint, which we refer
to as a ``co-break.'' However, the test also has power when the series have
different numbers of breaks or break at different dates. Rejection therefore
provides evidence against a constant mean but does not distinguish a co-break
from these alternatives. 
Hence, upon rejection, \(k_0\) is not identified unless a co-break is
assumed, and a single estimated breakpoint may not be a meaningful statistic if there are
multiple or dispersed breaks.

In this paper, we test the null hypothesis of a co-break against the
alternative that the mean sequence does not exhibit a single common
changepoint. Let \(z_0\in(0,1)\) denote the fixed common break fraction and
\(k_0=\lfloor Tz_0\rfloor\) the corresponding common break date, and consider
\begin{equation}\label{eq:cobreakhypothesis}
H_0:\mu_t=\mu_0+\mathbf 1\{t>k_0\}\Delta,
\qquad \Delta\neq0,
\end{equation}
where \(\mu_0\), \(\Delta\), and \(z_0\) are fixed and
\(\mathbf 1\{\cdot\}\) denotes the indicator function.
In particular, \(z_0\) does not depend on \(T\).
Some components of \(\Delta=(\Delta_1,\ldots,\Delta_d)'\) may be zero, so the null allows some series to have no mean shift.
The restriction \(\Delta\neq0\) identifies
the common breakpoint.
Under the alternative, the mean sequence is nonconstant but cannot be
represented as a single common break of the form in
\eqref{eq:cobreakhypothesis}. This includes dispersed break dates, multiple
or temporary breaks, and smooth changes.

\subsection{Null-space CUSUM}\label{Sec:null}

For simplicity, let us assume for now that \(\Delta\) and
\(\Omega_\varepsilon\) are known. The key insight for our testing approach
is that, for any weight vector \(\alpha\) satisfying \(\alpha'\Delta=0\),
the linear combination \(\alpha'Y_t\) has constant mean under co-breaking:
\[
E(\alpha'Y_t)
=\alpha'\mu_0+\mathbf 1\{t>k_0\}\alpha'\Delta
=\alpha'\mu_0.
\]
Since the CUSUM operator is linear and invariant to constant shifts, it follows that
\[
\mathcal Q_T(z;\alpha'Y_{1:T})
=\alpha'\mathcal Q_T(z;Y_{1:T})
=\alpha'\mathcal Q_T(z;\varepsilon_{1:T}),
\]
where \(\varepsilon_{1:T}:=(\varepsilon_1,\ldots,\varepsilon_T)\).
Thus, for a fixed nonzero weight vector \(\alpha\) with \(\alpha'\Delta=0\), the FCLT gives
\[
\mathcal Q_T(z;\alpha'Y_{1:T})
\Rightarrow\alpha'\Omega_\varepsilon^{1/2}B_d(z)
\overset{d}{=}\sqrt{\alpha'\Omega_\varepsilon\alpha}\,B_1(z),
\]
where \(B_1\) is a univariate standard Brownian bridge.

The suitable weight vectors form the \((d-1)\)-dimensional null space
$
\operatorname{Null}(\Delta')
=\{\alpha\in\mathbb R^d:\alpha'\Delta=0\}
$.
Different directions in this space may respond to different deviations
from co-breaking. A systematic way to combine them is to maximize the standardized quantity
$
|\mathcal Q_T(z;\alpha'Y_{1:T})|/\sqrt{\alpha'\Omega_\varepsilon\alpha}
$
over all nonzero admissible weights. 
Let \(P\) be any \(d\times(d-1)\) matrix whose columns form an
orthonormal basis of \(\operatorname{Null}(\Delta')\).
Every admissible
vector can be written uniquely as \(\alpha=P\beta\).
Without loss of generality, we may impose the restriction
\(\alpha'\Omega_\varepsilon\alpha =1\), because the objective function does
not depend on the scaling of \(\alpha\).
For any such \(\beta\), the
Cauchy-Schwarz inequality gives
\begin{align*}
\big|\mathcal Q_T(z;\alpha'Y_{1:T})\big|
&= \big|\beta'\mathcal Q_T(z;P'Y_{1:T})\big| \\
&=
\big|
\beta'(P'\Omega_\varepsilon P)^{1/2}
(P'\Omega_\varepsilon P)^{-1/2}
\mathcal Q_T(z;P'Y_{1:T})
\big|\\
&\leq
\big\|(P'\Omega_\varepsilon P)^{1/2}\beta\big\|_2
\big\|(P'\Omega_\varepsilon P)^{-1/2}
\mathcal Q_T(z;P'Y_{1:T})\big\|_2\\
&=
\big\|(P'\Omega_\varepsilon P)^{-1/2}
\mathcal Q_T(z;P'Y_{1:T})\big\|_2.
\end{align*}
The last equality follows from
\(\|(P'\Omega_\varepsilon P)^{1/2}\beta\|_2^2 = \alpha'\Omega_\varepsilon\alpha=1\).
The inequality becomes tight by selecting
\[
\widetilde\beta(z)
=
\frac{
(P'\Omega_\varepsilon P)^{-1}
\mathcal Q_T(z;P'Y_{1:T})
}{
\|
(P'\Omega_\varepsilon P)^{-1/2}
\mathcal Q_T(z;P'Y_{1:T})
\|_2
}
\]
whenever
\(\mathcal Q_T(z;P'Y_{1:T})\neq0\).
If \(\mathcal Q_T(z;P'Y_{1:T})=0\), the inequality is trivially tight.
Hence
\[
\sup_{\substack{\alpha\in\operatorname{Null}(\Delta')\\
\alpha'\Omega_\varepsilon\alpha=1}}
\big|\mathcal Q_T(z;\alpha'Y_{1:T})\big|
=
\big\|(P'\Omega_\varepsilon P)^{-1/2}
\mathcal Q_T(z;P'Y_{1:T})\big\|_2 .
\]
Taking the supremum over \(z\) yields the null-space CUSUM statistic
\begin{align} \label{eq:nullspaceCUSUM}
\sup_{z\in[0,1]}
\big\|(P'\Omega_\varepsilon P)^{-1/2}
\mathcal Q_T(z;P'Y_{1:T})\big\|_2 .
\end{align}

This statistic is invariant to the choice of the orthonormal basis
\(P\). Indeed, any other orthonormal basis is of the form \(\widetilde P=PR\), where
\(R\) is orthogonal, and
\begin{align*}
	\big\|(\widetilde P'\Omega_\varepsilon \widetilde P)^{-1/2}
\mathcal Q_T(z;\widetilde P'Y_{1:T})\big\|_2^2 &= \mathcal Q_T(z;Y_{1:T})'
PR(R'P'\Omega_\varepsilon PR)^{-1}R'P'
\mathcal Q_T(z;Y_{1:T}) \\
&= \mathcal Q_T(z;Y_{1:T})'
P(P'\Omega_\varepsilon P)^{-1}P'
\mathcal Q_T(z;Y_{1:T}) \\
&= \big\|(P'\Omega_\varepsilon P)^{-1/2}
\mathcal Q_T(z;P'Y_{1:T})\big\|_2^2.
\end{align*}
Hence the value of \eqref{eq:nullspaceCUSUM} depends only on the null space
\(\operatorname{Null}(\Delta')\) and not on its particular orthonormal
basis.
Under \(H_0\),
\[
\mathcal Q_T(z;P'Y_{1:T})=P'\mathcal Q_T(z;\varepsilon_{1:T})
\Rightarrow P'\Omega_\varepsilon^{1/2}B_d(z)
\overset{d}{=}
(P'\Omega_\varepsilon P)^{1/2}B_{d-1}(z),
\]
where \(B_{d-1}\) is a \((d-1)\)-variate standard Brownian bridge.
Thus,
$
(P'\Omega_\varepsilon P)^{-1/2}
\mathcal Q_T(z;P'Y_{1:T})
\Rightarrow B_{d-1}(z)
$,
and the null-space CUSUM statistic satisfies
$$
\sup_{z\in[0,1]}
\big\|(P'\Omega_\varepsilon P)^{-1/2}
\mathcal Q_T(z;P'Y_{1:T})\big\|_2 \overset{d}{\longrightarrow} \sup_{z\in[0,1]}\big\|B_{d-1}(z)\big\|_2.
$$
This limit assumes that \(\Delta\) is known. 
In the next subsection we show that estimating the common-break
direction changes the limiting process.

\subsection{Feasible co-break tests}\label{Sec:feasible}

The null-space construction is infeasible because \(\Delta\) and
\(\Omega_\varepsilon\) are unknown. To estimate them, we first fit a common
break. Let \(\widehat k_0\in\{1,\ldots,T-1\}\) be a common break-date estimator
and set \(\widehat z_0=\widehat k_0/T\). We formulate the theory under the
following high-level condition.

\begin{assumption}\label{as:location_breakest}
Under \(H_0\), the common break-date estimator satisfies
\(\widehat k_0-k_0=O_P(1)\). Equivalently, in rescaled time,
\(\widehat z_0-z_0=O_P(T^{-1})\).
\end{assumption}

The results below apply to any estimator satisfying Assumption
\ref{as:location_breakest}. A possible choice is the CUSUM break-date
estimator
\begin{equation}\label{eq:location_cusum_break_date}
\widehat k_Q
=\min\operatorname*{argmax}_{1\leq k<T}
\bigl\|\mathcal Q_T(k/T;Y_{1:T})\bigr\|_2.
\end{equation}
Appendix \ref{app:superconsistency} verifies that Assumption
\ref{as:location_breakest} holds for \(\widehat k_Q\) under
Assumption \ref{as:mixing}.

We estimate the pre-break mean and the break magnitude by
\[
\widehat\mu_0=\frac{1}{\widehat k_0}
\sum_{t=1}^{\widehat k_0}Y_t,
\qquad
\widehat\Delta=\frac{1}{T-\widehat k_0}
\sum_{t=\widehat k_0+1}^T Y_t-\widehat\mu_0.
\]
The corresponding residuals are
\[
\widehat\varepsilon_t
=Y_t-\widehat\mu_0-\mathbf 1\{t>\widehat k_0\}\widehat\Delta,
\qquad t=1,\ldots,T.
\]
By construction, they sum to zero within both estimated regimes:
$
\sum_{t=1}^{\widehat k_0}\widehat\varepsilon_t
=\sum_{t=\widehat k_0+1}^T\widehat\varepsilon_t=0
$.
We define the residual partial-sum process by
\begin{equation}\label{eq:location_residual_process}
\widehat{\mathbb U}_T(z)
=\frac{1}{\sqrt T}\sum_{t=1}^{\lfloor Tz\rfloor}\widehat\varepsilon_t,
\qquad z\in[0,1].
\end{equation}
Since \(\sum_{t=1}^T\widehat\varepsilon_t=0\), it satisfies
$\widehat{\mathbb U}_T(z)=\mathcal Q_T(z;\widehat\varepsilon_{1:T})$.
To estimate the long-run covariance matrix, we consider
\begin{equation}\label{eq:lrv}
\widehat\Omega_\varepsilon
=\sum_{\tau=-(T-1)}^{T-1}\kappa(\tau/b_T)\widehat\Gamma(\tau),
\end{equation}
where, for \(\tau=0,\ldots,T-1\),
$\widehat\Gamma(\tau)
=\frac{1}{T}\sum_{t=1}^{T-\tau}
\widehat\varepsilon_t\widehat\varepsilon_{t+\tau}'$ and
$\widehat\Gamma(-\tau)=\widehat\Gamma(\tau)'$.

\begin{assumption}\label{as:kernel}
The kernel \(\kappa:\mathbb R\to\mathbb R\) is continuous at zero and
at all but finitely many points and satisfies
\(\kappa(x)=\kappa(-x)\), \(|\kappa(x)|\leq1\), \(\kappa(0)=1\), and
\(\int_{-\infty}^{\infty}|\kappa(x)|\,dx<\infty\).
Its Fourier transform
\(f_\kappa(\omega)=(2\pi)^{-1}\int_{-\infty}^{\infty}
\kappa(x)e^{\mathrm{i}\omega x}\,dx\)
satisfies \(\int_{-\infty}^{\infty}|f_\kappa(\omega)|\,d\omega<\infty\).
The bandwidth satisfies \(b_T\to\infty\) and \(b_T=o(T^{1/2})\), and
$\sum_{\tau=-(T-1)}^{T-1}|\kappa(\tau/b_T)|=O(b_T)$.
\end{assumption}

These conditions cover standard kernel choices such as the Bartlett,
Parzen, and quadratic spectral kernels
(see \citealt{deJongDavidson2000}).

We next define the feasible test statistics. Let \(\widehat P\) be any
\(d\times(d-1)\) matrix whose columns form an orthonormal basis of
\(\operatorname{Null}(\widehat\Delta')\). Since
\(\widehat P'\widehat\Delta=0\), the residual definition gives
\[
\widehat P'Y_t
=\widehat P'\widehat\mu_0
+\mathbf 1\{t>\widehat k_0\}\widehat P'\widehat\Delta
+\widehat P'\widehat\varepsilon_t
=\widehat P'\widehat\mu_0+\widehat P'\widehat\varepsilon_t.
\]
Invariance of the CUSUM operator to constant shifts therefore gives
\begin{equation}\label{eq:location_projection_residual}
\mathcal Q_T(z;\widehat P'Y_{1:T})
=\mathcal Q_T(z;\widehat P'\widehat\varepsilon_{1:T})
=\widehat P'\widehat{\mathbb U}_T(z).
\end{equation}
The feasible Euclidean null-space CUSUM statistic is therefore
\begin{equation}\label{eq:CBP2}
CB_P^{(2)}
=\sup_{z\in[0,1]}
\big\|\bigl(\widehat P'\widehat\Omega_\varepsilon\widehat P\bigr)^{-1/2}
\widehat P'\widehat{\mathbb U}_T(z)\big\|_2.
\end{equation}
As in Section \ref{Sec:null}, its value does not depend on the particular
orthonormal basis used.
Replacing the Euclidean norm by another norm, such as the supremum norm,
would in general make the statistic depend on the chosen null-space basis.
We therefore focus on the Euclidean norm for the projection-based approach.

A natural alternative is to apply the standardized CUSUM directly to the
common-break residuals\footnote{Note that \cite{JK23} consider a similar residual-based statistic, which however, assumes independent errors across dimensions}. This gives
\begin{equation}\label{eq:CBR2}
CB_R^{(2)}
=\sup_{z\in[0,1]}
\big\|\widehat\Omega_\varepsilon^{-1/2}
\widehat{\mathbb U}_T(z)\big\|_2.
\end{equation}
While \(CB_P^{(2)}\) removes the estimated common-break direction and uses
a \((d-1)\)-dimensional process, \(CB_R^{(2)}\) retains all \(d\) directions.
For the residual process, we also consider the supremum-norm statistic
\begin{equation}\label{eq:CBRinf}
CB_R^{(\infty)}
=\sup_{z\in[0,1]}
\big\|\widehat\Omega_\varepsilon^{-1/2}
\widehat{\mathbb U}_T(z)\big\|_\infty,
\end{equation}
where \(\|v\|_\infty=\max_{1\leq i\leq d}|v_i|\).
\(CB_R^{(\infty)}\) is based on the largest absolute coordinate of the standardized process, whereas \(CB_R^{(2)}\) combines deviations across all coordinates.

For $q\geq 1$, let $W_q$ be a $q$-variate standard Brownian motion and define
\begin{equation}\label{eq:segmented_bridge}
B_{q,z_0}^*(z)
=
\begin{cases}
W_q(z)-\dfrac{z}{z_0}W_q(z_0), & z\leq z_0,\\[1.2ex]
W_q(z)-W_q(z_0)
-\dfrac{z-z_0}{1-z_0}\bigl(W_q(1)-W_q(z_0)\bigr), & z>z_0.
\end{cases}
\end{equation}
The process $B_{q,z_0}^*$ is a centered Gaussian process tied down at
$0$, $z_0$, and $1$. It consists of independent Brownian bridges on
$[0,z_0]$ and $[z_0,1]$.

\begin{proposition}\label{prop:locationlimit}
Suppose Assumptions \ref{as:mixing}, \ref{as:location_breakest}, and
\ref{as:kernel} and the co-break hypothesis
\eqref{eq:cobreakhypothesis} hold. Then
$\widehat{\mathbb U}_T\Rightarrow\Omega_\varepsilon^{1/2}B_{d,z_0}^*$,
$\widehat\Delta\overset{p}{\longrightarrow}\Delta$, and
$\widehat\Omega_\varepsilon\overset{p}{\longrightarrow}\Omega_\varepsilon$.
Moreover,
\begin{align*}
CB_P^{(2)}\overset{d}{\longrightarrow}
\sup_{z\in[0,1]}\big\|B_{d-1,z_0}^*(z)\big\|_2, \quad
CB_R^{(2)}\overset{d}{\longrightarrow}
\sup_{z\in[0,1]}\big\|B_{d,z_0}^*(z)\big\|_2,\quad 
CB_R^{(\infty)}\overset{d}{\longrightarrow}
\sup_{z\in[0,1]}\big\|B_{d,z_0}^*(z)\big\|_\infty.
\end{align*}
\end{proposition}

Proposition \ref{prop:locationlimit} follows as a special case from Proposition
\ref{prop:location_local_limit} below, which considers the behavior of the tests under local alternatives, by setting the drift term to zero.
Estimating the regime means forces the residual partial sums to be zero
at the estimated break date, producing the additional tie-down at $z_0$
in the limit. The projected CUSUM satisfies the same restriction by
\eqref{eq:location_projection_residual}. Thus, estimating the common-break
direction changes its limiting process from $B_{d-1}$ in Section
\ref{Sec:null} to $B_{d-1,z_0}^*$. Under Assumption
\ref{as:location_breakest}, estimating the break date has no further
effect on these limits.

The limiting null distributions depend only on the process dimension,
the norm, and the break fraction $z_0$. In practice, we replace $z_0$
by its consistent estimator $\widehat z_0$ and obtain critical values
by simulating $B_{q,\widehat z_0}^*$, with $q=d-1$ for the projection
test and $q=d$ for the residual tests. Each test rejects when its
statistic exceeds the corresponding simulated $(1-\alpha)$-quantile. Thus, critical values can be tabulated and are provided in Appendix \ref{App:CVs} for dimension up to 100.

\subsection{Local power}\label{Sec:localpower}

We now study the power of the three tests against local alternatives to
the single common break. We first examine which alternatives the tests
can detect. We then compare their local
power under different patterns of mean change to assess when each test
is preferable.

Consider the model
\begin{equation}\label{eq:location_local_model}
Y_{t,T}
=\mu_0+\mathbf 1\{t>k_0\}\Delta
+\frac1{\sqrt T}g(t/T)+\varepsilon_t,
\qquad t=1,\ldots,T,
\end{equation}
where \(\mu_0\), \(\Delta\neq0\), and \(z_0\in(0,1)\) are fixed,
\(k_0=\lfloor Tz_0\rfloor\), and the innovation process is the same as
in Section \ref{Sec:setup}. The function
\(g:[0,1]\to\mathbb R^d\) is fixed, bounded, and piecewise
Lipschitz on a finite partition of $[0,1]$. Thus, the common break
remains fixed and nonzero, while the additional mean changes decrease at
rate \(T^{-1/2}\). This allows for additional breaks, temporary shifts,
and smooth changes. All estimators and test statistics are computed as
in Section \ref{Sec:feasible}.

\begin{assumption}\label{as:location_local_breakest}
Under the local model \eqref{eq:location_local_model}, the common break-date estimator
satisfies \(\widehat k_0-k_0=O_P(1)\).
\end{assumption}

This is the same rate as in Assumption \ref{as:location_breakest}, now
imposed under the local model. Lemma \ref{lem:cusum_break_rate}
in Appendix \ref{app:superconsistency}
establishes Assumption \ref{as:location_local_breakest} for the CUSUM
break-date estimator \(\widehat k_Q\) in
\eqref{eq:location_cusum_break_date}. The results below apply to any estimator satisfying
this rate.

Estimating the two segment means removes the average of \(g\) within
each regime. To describe the resulting drift, let
\[
G(z)=\int_0^z g(u)\,du,
\qquad
\bar g_1=\frac{G(z_0)}{z_0},
\qquad
\bar g_2=\frac{G(1)-G(z_0)}{1-z_0},
\]
and define
\begin{equation}\label{eq:location_local_drift}
G^*(z)=
\begin{cases}
G(z)-z\bar g_1,&0\leq z\leq z_0,\\[0.6em]
G(z)-G(z_0)-(z-z_0)\bar g_2,&z_0<z\leq1.
\end{cases}
\end{equation}
The function \(G^*\) is continuous and satisfies
\(G^*(0)=G^*(z_0)=G^*(1)=0\), even when \(g\) has jumps.
For any fixed orthonormal basis matrix \(P\) of
\(\operatorname{Null}(\Delta')\), let
\begin{equation}\label{eq:location_local_standardized_drifts}
h_P(z)=(P'\Omega_\varepsilon P)^{-1/2}P'G^*(z),
\qquad
h_R(z)=\Omega_\varepsilon^{-1/2}G^*(z).
\end{equation}
The following proposition extends Proposition
\ref{prop:locationlimit} to the local model.

\begin{proposition}\label{prop:location_local_limit}
Suppose \eqref{eq:location_local_model} holds with \(g\) as specified
above and Assumptions \ref{as:mixing}, \ref{as:kernel}, and
\ref{as:location_local_breakest} hold. Then
$\widehat{\mathbb U}_T\Rightarrow\Omega_\varepsilon^{1/2}B_{d,z_0}^*+G^*$,
$\widehat\Delta\overset{p}{\longrightarrow}\Delta$, and
$\widehat\Omega_\varepsilon\overset{p}{\longrightarrow}\Omega_\varepsilon$.
Moreover,
\begin{align}
CB_P^{(2)}&\overset{d}{\longrightarrow}
\sup_{z\in[0,1]}\big\|B_{d-1, z_0}^*(z)+h_P(z)\big\|_2,
\label{eq:location_local_limit_P}\\
CB_R^{(2)}&\overset{d}{\longrightarrow}
\sup_{z\in[0,1]}\big\|B_{d, z_0}^*(z)+h_R(z)\big\|_2,
\label{eq:location_local_limit_R2}\\
CB_R^{(\infty)}&\overset{d}{\longrightarrow}
\sup_{z\in[0,1]}\big\|B_{d, z_0}^*(z)+h_R(z)\big\|_\infty.
\label{eq:location_local_limit_Rinf}
\end{align}
\end{proposition}

The proof is given in Appendix \ref{app:location_local}.
Proposition \ref{prop:location_local_limit} shows that the additional mean
changes enter the limits through \(G^*\), while the residual-based long-run
covariance estimator remains consistent under the local model.

The projected Brownian process in
\eqref{eq:location_local_limit_P} can be written as
$(P'\Omega_\varepsilon P)^{-1/2}P'\Omega_\varepsilon^{1/2}
B_{d,z_0}^*$.
As in Section~\ref{Sec:null}, the Euclidean projection limit is invariant
to the choice of the orthonormal basis $P$. Indeed, replacing $P$ by
$\widetilde P=PR$, with $R$ orthogonal, rotates both the projected
Brownian process and the drift $h_P$ by the same orthogonal matrix.
Hence their Euclidean norm is unchanged.

The local power of each test is the probability that the corresponding
limiting statistic in Proposition \ref{prop:location_local_limit}
exceeds its null $(1-\alpha)$-quantile.
For $g=0$, Proposition \ref{prop:location_local_limit} reduces to the
null result in Proposition \ref{prop:locationlimit}, so that the limiting
rejection probability of all three tests is $\alpha$. More generally,
$G^*$ describes the part of the local mean change that remains after
estimating the two regime means. If $G^*(z)=0$ for all $z\in[0,1]$,
all three tests have no local power. This occurs when
$g$ is constant within each of the two regimes. Such changes only modify
the regime means and therefore still satisfy the common-break null hypothesis.

Whenever $G^*(z)\neq0$ for some $z\in[0,1]$, both residual tests have
nontrivial local power.
For the projection test, the relevant drift instead depends on $P'G^*$.
It vanishes if and only if $G^*(z)$ is proportional to $\Delta$ for
every $z$. The projection test therefore has limiting rejection
probability $\alpha$ against changes entirely in the common-break
direction, even when they violate the single-break null. This includes
an additional break at a different date with shift proportional to
$\Delta$ and smooth changes such as
$g(u)=a u\Delta$, with $a\neq0$. Both produce a nonzero $G^*$ in
$\operatorname{span}(\Delta)$, so both residual tests have nontrivial
local power.

The projection test can have higher power than the residual Euclidean
test because it reduces the dimension of the limiting Brownian process
from $d$ to $d-1$ and thus has a smaller critical value.
However, projection can also reduce the magnitude of the limiting drift.
The Euclidean norm of the residual drift is at least as large as that
of the projection drift at every $z$, since
\begin{equation}\label{eq:location_local_signal}
\|h_R(z)\|_2^2-\|h_P(z)\|_2^2
=
\frac{\big[\Delta'\Omega_\varepsilon^{-1}G^*(z)\big]^2}
{\Delta'\Omega_\varepsilon^{-1}\Delta}
\geq0.
\end{equation}
The right-hand side is the squared component of the standardized drift
$\Omega_\varepsilon^{-1/2}G^*(z)$ along the standardized common-break
direction $\Omega_\varepsilon^{-1/2}\Delta$. Projection removes this
component, which can reduce power. The relative power therefore depends
on the tradeoff between the smaller critical value and the loss of drift.

If $\Delta'\Omega_\varepsilon^{-1}G^*(z)=0$ for all $z$, projection
leaves the Euclidean norm of the drift unchanged, while the projection
test uses the smaller critical value.
Projection can therefore be preferable when the additional drift is
orthogonal or nearly orthogonal to the common-break direction in the
$\Omega_\varepsilon^{-1}$ metric. In the simulation below, where
$\Omega_\varepsilon=I_2$, this is ordinary orthogonality between
$G^*(z)$ and $\Delta$.
Conversely, when projection removes a substantial part of the drift,
the loss can outweigh the advantage of the smaller critical value,
giving the residual Euclidean test higher power. The relevant loss is
the full right-hand side of \eqref{eq:location_local_signal} relative
to $\|h_R(z)\|_2^2$. The resulting power ordering also depends on the
magnitude and time profile of the drift.
For the supremum-norm residual test, it also matters how the standardized
drift is distributed across the individual coordinates.

We now illustrate these effects by simulating local power under an
additional weak break. We set $d=2$, $z_0=1/2$, $\tau=3/4$,
$\Omega_\varepsilon=I_2$, and $\Delta=(1,1)'$, and take
\[
g_a(u)=a v\mathbf 1\{u>\tau\},\qquad
a\geq0,\qquad \|v\|_2=1.
\]
The parameter $a$ controls the magnitude of the additional break.
The four directions in Table \ref{tab:local_power_directions} vary the
share of squared drift after projection while keeping the time
profile and total drift magnitude fixed at each $a$.
By rotational invariance, $CB_R^{(2)}$ therefore has the same theoretical
power in all four cases.

\begin{table}[!htbp]
\centering
\caption{Directions of the additional mean changes}
\label{tab:local_power_directions}
\begin{tabular}{@{}clc@{}}
\toprule
Case & Direction \(v\) & Share of squared drift after projection \\
\midrule
A & \((1,-1)'/\sqrt2\) & $100\%$ \\
B & \((2,-1)'/\sqrt5\) & $90\%$ \\
C & \((0,1)'\) & $50\%$ \\
D & \((1,1)'/\sqrt2\) & $0\%$ \\
\bottomrule
\end{tabular}
\end{table}

\begin{figure}[!htbp]
\centering
\includegraphics[width=\linewidth]{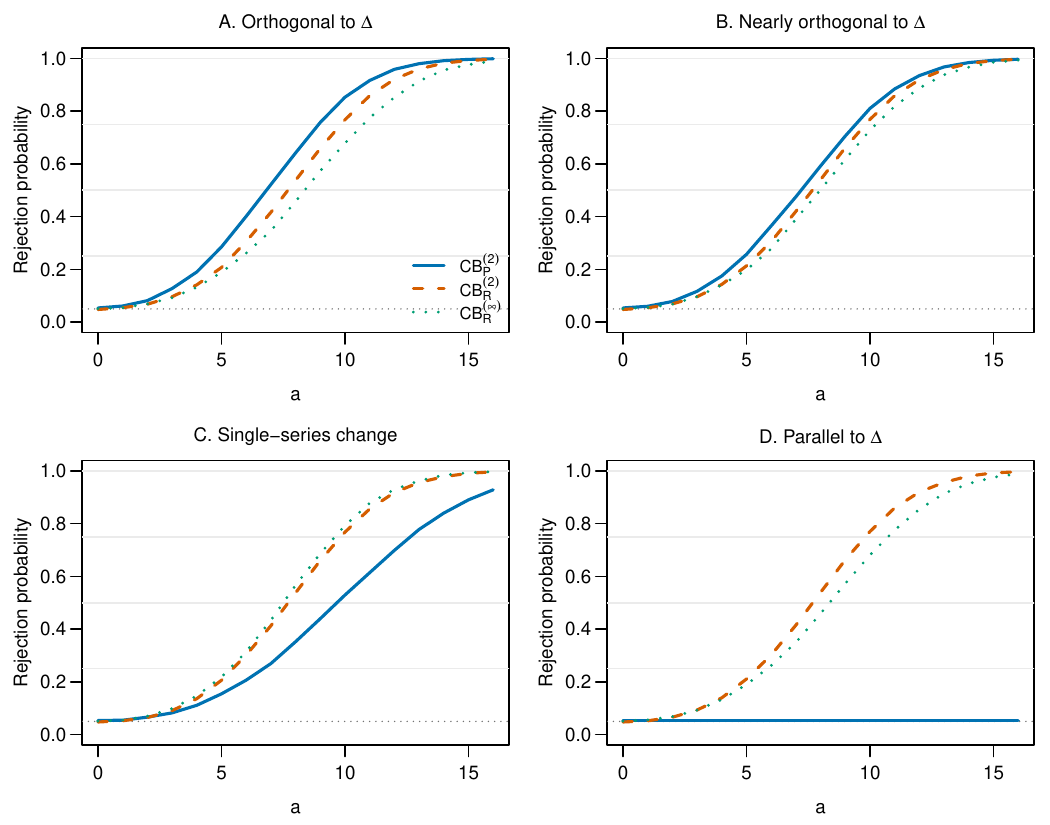}
\caption{Local power functions for \(d=2\).
Panels A--D use the directions in Table \ref{tab:local_power_directions}.
Here \(\Delta\) denotes the common-break direction.
The horizontal reference line marks the nominal \(5\%\) level.}
\label{fig:local_power_d2}
\end{figure}

Figure \ref{fig:local_power_d2} reports local power at the nominal
$5\%$ level.\footnote{We simulate the limits in Proposition
\ref{prop:location_local_limit}, using $20{,}000$ null draws for critical
values and an independent set of $10{,}000$ draws for power, on a grid
of $800$ intervals. The power calculations use the same Brownian paths
across tests, directions, and values of $a$.}
Cases A and B illustrate the power advantage of projection when little
or no drift is lost: the smaller critical value compensates for removing
at most $10\%$ of the squared drift. In case C, projection loses half
of the squared drift, and both residual tests have higher power. The
supremum-norm residual test has a small advantage here because the
change is concentrated in one coordinate.

Case D illustrates the consequence of removing the entire drift.
The projection test has limiting rejection probability $5\%$ for all
$a$, while the power of both residual tests increases with $a$.
Thus, the residual tests detect this additional common break, which
violates the single-break null.
Finite-sample performance with estimated break dates and long-run
covariance matrices is studied in Section \ref{Sec:MC}.

\FloatBarrier
\section{Co-break testing in regression models}\label{Sec:regression}

We now extend the co-break tests to multivariate regression models with
time-invariant slope coefficients and a given number \(m\geq1\) of
common intercept breaks.
Let \(0=z_{0,0}<z_{0,1}<\cdots<z_{0,m}<z_{0,m+1}=1\) be fixed,
set \(k_{0,j}=\lfloor Tz_{0,j}\rfloor\), and consider
\begin{equation}\label{eq:regmodel}
Y_t
=
c+\sum_{j=1}^m\mathbf 1\{t>k_{0,j}\}\Delta_j+X_t\theta+\varepsilon_t,
\qquad
t=1,\ldots,T,
\end{equation}
where \(Y_t,c,\Delta_j\in\mathbb R^d\), \(\Delta_j\neq0\),
\(X_t\in\mathbb R^{d\times p}\), and \(\theta\in\mathbb R^p\).
Write \(\boldsymbol k_0=(k_{0,1},\ldots,k_{0,m})'\),
\(\boldsymbol z_0=(z_{0,1},\ldots,z_{0,m})'\), and
\(D=(\Delta_1,\ldots,\Delta_m)\).
Under the regression co-break null, the intercepts are piecewise constant
with common break dates \(\boldsymbol k_0\), while the slope coefficients
are time invariant.
Some components of each \(\Delta_j\) may be zero, so a break need not
affect every series. Under the alternative, the intercepts do not admit
such a common \(m\)-break representation.

The matrix \(X_t\) may contain common regressors, equation-specific
regressors, lagged dependent variables, or cross-equation restrictions. The
notation follows the stacked multivariate regression framework used by
\cite{BaiLumsdaineStock1998} and \cite{QuPerron2007}, specialized here to
common breaks in the intercepts. If \(Z_t\) collects the potential
regressors and \(S\) imposes exclusion or equality restrictions, then
\eqref{eq:regmodel} is obtained by setting
$
X_t=(Z_t'\otimes I_d)S
$.
For \(p=0\), the model reduces to a location model with \(m\) common
breaks. For \(p=0\) and \(m=1\), the model reduces to the location
model of Section \ref{Sec:locationmodel}.

A useful special case is the equation-specific autoregressive model
\begin{equation}\label{eq:arreg}
Y_{it}
=
c_i+\sum_{j=1}^m\mathbf 1\{t>k_{0,j}\}\Delta_{ij}
+\phi_iY_{i,t-1}+\varepsilon_{it},
\qquad
i=1,\ldots,d,
\end{equation}
where \(\Delta_{ij}\) is the \(i\)-th component of \(\Delta_j\).
This corresponds to
$
X_t
=
\operatorname{diag}(Y_{1,t-1},\ldots,Y_{d,t-1})
$
and
$
\theta
=
(\phi_1,\ldots,\phi_d)'
$.
This specification allows common intercept shifts after accounting for
autoregressive dynamics. Explicitly modeling persistent autoregressive dynamics may also
improve the finite-sample behavior of the tests relative to relying solely
on long-run covariance estimation, particularly when the series are highly
persistent.

\subsection{Model assumptions}\label{sec:reg_assumptions}

Throughout, \(d\), \(p\), and \(m\) are fixed.
Define
$
U_t:=X_t-E(X_t)
$,
and let \(U_{it}'\) denote the \(i\)-th row of \(U_t\), so that
\(U_{it}\in\mathbb R^p\).

\begin{assumption}\label{ass:regression}
As \(T\to\infty\), the following conditions hold.
\begin{enumerate}
\item[(a)] There exist nonrandom matrices \(M_j\in\mathbb R^{d\times p}\),
\(j=1,\ldots,m+1\), and deterministic matrices \(r_{t,T}\) such that
\(E(X_t)=M_j+r_{t,T}\) for \(k_{0,j-1}<t\leq k_{0,j}\), with
\(\sup_T\sum_{t=1}^T\|r_{t,T}\|_F<\infty\).

\item[(b)] \(E(\varepsilon_t)=0\) and \(E(U_{it}\varepsilon_{it})=0\)
for each \(i=1,\ldots,d\). Moreover, with
$
\eta_t
=
(\varepsilon_t',\operatorname{vec}(U_t)')' ,
$
there exists \(r>2\) such that
\(\sup_{t\in\mathbb Z}E(\|\eta_t\|_2^r)<\infty\), and
\(\{\eta_t\}_{t\in\mathbb Z}\) is $\alpha$-mixing of size
\(-4r/(r-2)\).

\item[(c)] For \(j=1,\ldots,m+1\),
\(\frac1{k_{0,j}-k_{0,j-1}}\sum_{t=k_{0,j-1}+1}^{k_{0,j}}U_t'U_t
\overset{p}{\longrightarrow}Q_{U,j}\), where \(Q_{U,j}\) is positive definite.

\item[(d)] The long-run covariance matrix
$
\Omega_\varepsilon
=
\lim_{T\to\infty}
\operatorname{Var}
(
\frac1{\sqrt T}
\sum_{t=1}^T\varepsilon_t
)
$
exists and is positive definite. 
Moreover, the long-run covariance matrices of
\(\eta_t\) and
\(\xi_t=(\varepsilon_t',\varepsilon_t'U_t)'\)
exist.

\end{enumerate}
\end{assumption}

Assumption \ref{ass:regression}(a) allows the mean of the controls to differ
across regimes. The summable terms \(r_{t,T}\) account for gradual adjustment
in dynamic regressions. For example, consider the scalar version of
\eqref{eq:arreg} with \(|\phi|<1\) and \(E(Y_0)=c/(1-\phi)\).
For \(X_t=Y_{t-1}\), the regime means are
\(M_j=(c+\sum_{h=1}^{j-1}\Delta_h)/(1-\phi)\), and the transition terms are
\(r_{t,T}=-\sum_{h=1}^{j-1}\Delta_h\phi^{t-k_{0,h}-1}/(1-\phi)\)
in regime \(j\).
Thus \(\sum_{t=1}^T|r_{t,T}|
\leq\sum_{h=1}^m|\Delta_h|/(|1-\phi|(1-|\phi|))\),
which verifies Assumption \ref{ass:regression}(a).
The same argument extends to stable finite-order vector autoregressions
using the companion-form representation.

Assumption \ref{ass:regression}(b) is the regression analogue of the
weak-dependence condition in Assumption \ref{as:mixing}. The condition
\(E(U_{it}\varepsilon_{it})=0\), together with the full-rank condition
on the centered controls within each regime in part (c), identifies
\(\theta\) from within-regime variation. In dynamic specifications, it requires any
lagged dependent variables included in \(X_t\) to be uncorrelated with the
contemporaneous error. Assumption \ref{ass:regression}(d) ensures that
the relevant long-run covariance matrices are well defined.

When \(p=0\), all conditions involving the controls are vacuous, and
Assumption \ref{ass:regression} reduces to Assumption \ref{as:mixing}.

\subsection{Feasible regression co-break tests}\label{sec:reg_tests}

Let \(\mathcal K_T\) be the set of ordered integer partitions
\(\boldsymbol k=(k_1,\ldots,k_m)'\) with
\(0=k_0<k_1<\cdots<k_m<k_{m+1}=T\).
For a candidate \(\boldsymbol k\in\mathcal K_T\), let
$
(\widehat c(\boldsymbol k),\widehat D(\boldsymbol k),
\widehat\theta(\boldsymbol k))
$
denote a least-squares minimizer in \eqref{eq:regmodel} with
\(\boldsymbol k_0\) replaced by \(\boldsymbol k\).
Let \(\widehat{\boldsymbol k}=(\widehat k_1,\ldots,\widehat k_m)'
\in\mathcal K_T\) estimate the common partition and set
\(\widehat{\boldsymbol z}=\widehat{\boldsymbol k}/T\).
We first state the large-sample theory
for any estimator that is superconsistent in rescaled time.

\begin{assumption}\label{ass:breakest}
The common break-date estimators satisfy
$
\max_{1\leq j\leq m}|\widehat k_j-k_{0,j}|=O_P(1)
$.
Equivalently, in rescaled time,
$
\max_{1\leq j\leq m}|\widehat z_j-z_{0,j}|=O_P(T^{-1})
$.
\end{assumption}

Let
$
(\widehat c,\widehat D,\widehat\theta)
=
(
\widehat c(\widehat{\boldsymbol k}),
\widehat D(\widehat{\boldsymbol k}),
\widehat\theta(\widehat{\boldsymbol k})
)
$,
and define the common-break residuals by
\[
\widehat\varepsilon_t
=
Y_t-\widehat c
-\sum_{j=1}^m\mathbf 1\{t>\widehat k_j\}\widehat\Delta_j
-X_t\widehat\theta,
\qquad
t=1,\ldots,T.
\]
The associated residual partial-sum process is
\[
\widehat{\mathbb U}_T(z)
=
\frac1{\sqrt T}
\sum_{t=1}^{\lfloor Tz\rfloor}
\widehat\varepsilon_t,
\qquad
z\in[0,1].
\]
The residuals sum to zero within each fitted regime. For \(q\geq1\)
and a \(q\)-variate standard Brownian motion \(W_q\), define, for
\(z\in[z_{0,j-1},z_{0,j}]\),
\begin{equation}\label{eq:reg_segmented_bridge}
B_{q,\boldsymbol z_0}^*(z)
=W_q(z)-W_q(z_{0,j-1})
-\frac{z-z_{0,j-1}}{z_{0,j}-z_{0,j-1}}
[W_q(z_{0,j})-W_q(z_{0,j-1})].
\end{equation}
This process consists of independent Brownian bridges on the
\(m+1\) regimes and is zero at every \(z_{0,j}\).
For \(m=1\), it is the process in \eqref{eq:segmented_bridge}.

\begin{theorem}\label{thm:reg_fclt}
Suppose Assumptions \ref{ass:regression} and \ref{ass:breakest} hold. Then
\[
\widehat{\mathbb U}_T
\Rightarrow
\Omega_\varepsilon^{1/2}B_{d,\boldsymbol z_0}^*,
\qquad
\widehat D\overset{p}{\longrightarrow}D.
\]
\end{theorem}

The proof is given in Appendix \ref{app:regression_revised}.
For \(m=1\), the residual partial-sum process has the same limiting form
as in Proposition \ref{prop:locationlimit} for the location model.
For any fixed \(m\), including controls and estimating their coefficients
does not change the form of the limit. Estimating the regime-specific
intercepts produces a tie-down at each \(z_{0,j}\).

We estimate the long-run covariance matrix from the common-break residuals
\(\widehat\varepsilon_t\). For \(\tau=0,\ldots,T-1\), define
\[
\widehat\Gamma(\tau)
=
\frac1T
\sum_{t=1}^{T-\tau}
\widehat\varepsilon_t\widehat\varepsilon_{t+\tau}',
\qquad
\widehat\Gamma(-\tau)
=
\widehat\Gamma(\tau)'.
\]
The corresponding long-run covariance estimator is
\[
\widehat\Omega_\varepsilon
=
\sum_{\tau=-(T-1)}^{T-1}
\kappa(\tau/b_T)\widehat\Gamma(\tau),
\]
where the kernel and bandwidth satisfy Assumption \ref{as:kernel}.

For the projection version, we additionally require
\begin{equation}\label{eq:reg_projection_rank}
\operatorname{rank}(D)=m<d.
\end{equation}
Thus the break vectors are linearly independent and there remain
\(d-m\) directions that eliminate all intercept shifts.
Let \(\widehat P\) have orthonormal columns spanning
\(\operatorname{Null}(\widehat D')\). By Theorem \ref{thm:reg_fclt}
and condition \eqref{eq:reg_projection_rank},
\(P(\operatorname{rank}(\widehat D)=m)\to1\).
We define
\begin{equation}\label{eq:CBPreg}
CB_{P,\mathrm{reg}}^{(2)}
=
\sup_{z\in[0,1]}
\big\|
\bigl(\widehat P'\widehat\Omega_\varepsilon\widehat P\bigr)^{-1/2}
\widehat P'\widehat{\mathbb U}_T(z)
\big\|_2.
\end{equation}
As in Section \ref{Sec:null}, this statistic is invariant to the choice
of orthonormal basis. Changing the basis only rotates the coordinates of
the projected process and leaves its Euclidean norm unchanged.
Condition \eqref{eq:reg_projection_rank} is needed only for projection.
It excludes linearly dependent break vectors, including proportional
or exactly reversing shifts, and requires fewer breaks than series.

The residual-based regression co-break statistics do not require
\eqref{eq:reg_projection_rank}. They are
\begin{equation}\label{eq:CBRreg}
CB_{R,\mathrm{reg}}^{(2)}
=
\sup_{z\in[0,1]}
\big\|
\widehat\Omega_\varepsilon^{-1/2}
\widehat{\mathbb U}_T(z)
\big\|_2
\end{equation}
and
\begin{equation}\label{eq:CBRreginf}
CB_{R,\mathrm{reg}}^{(\infty)}
=
\sup_{z\in[0,1]}
\big\|
\widehat\Omega_\varepsilon^{-1/2}
\widehat{\mathbb U}_T(z)
\big\|_\infty.
\end{equation}

The following theorem establishes consistency of the long-run covariance
estimator and the asymptotic null distributions of the regression co-break
statistics.

\begin{theorem}\label{thm:reg_tests}
Suppose Assumptions \ref{ass:regression}, \ref{ass:breakest}, and
\ref{as:kernel} hold. Then
$
\widehat\Omega_\varepsilon
\overset{p}{\longrightarrow}
\Omega_\varepsilon
$.
Moreover,
\[
CB_{R,\mathrm{reg}}^{(2)}
\overset{d}{\longrightarrow}
\sup_{z\in[0,1]}
\big\|B_{d,\boldsymbol z_0}^*(z)\big\|_2,
\qquad
CB_{R,\mathrm{reg}}^{(\infty)}
\overset{d}{\longrightarrow}
\sup_{z\in[0,1]}
\big\|B_{d,\boldsymbol z_0}^*(z)\big\|_\infty.
\]
If, in addition, \eqref{eq:reg_projection_rank} holds, then
\[
CB_{P,\mathrm{reg}}^{(2)}
\overset{d}{\longrightarrow}
\sup_{z\in[0,1]}\big\|B_{d-m,\boldsymbol z_0}^*(z)\big\|_2.
\]
\end{theorem}

The proof is given in Appendix \ref{app:regression_tests}.

Critical values can be obtained by directly simulating the limiting
distribution in Theorem \ref{thm:reg_tests} at the estimated break fractions.
Alternatively, let
\(F_{q,\nu}(x)=P(\sup_{u\in[0,1]}\|B_q(u)\|_\nu\leq x)\),
where \(B_q\) is a standard \(q\)-variate Brownian bridge and the norm
index \(\nu\in\{2,\infty\}\) specifies the Euclidean or maximum norm,
respectively. Define the regime lengths
\(\lambda_j=z_{0,j}-z_{0,j-1}\) for \(j=1,\ldots,m+1\).
The supremum of \(\|B_{q,\boldsymbol z_0}^*\|_\nu\)
on regime \(j\) has the same distribution as
\(\sqrt{\lambda_j}\sup_{u\in[0,1]}\|B_q(u)\|_\nu\).
Independence across regimes therefore gives
\begin{equation}\label{eq:reg_critical_distribution}
P\bigg(\sup_{z\in[0,1]}\|B_{q,\boldsymbol z_0}^*(z)\|_\nu\leq x\bigg)
=\prod_{j=1}^{m+1}F_{q,\nu}\bigg(\frac{x}{\sqrt{\lambda_j}}\bigg).
\end{equation}
If a sufficiently detailed tabulation of \(F_{q,\nu}\) is available,
critical values can therefore be computed from
\eqref{eq:reg_critical_distribution} by replacing \(\lambda_j\) with
\(\widehat\lambda_j=(\widehat k_j-\widehat k_{j-1})/T\), with
\(\widehat k_0=0\) and \(\widehat k_{m+1}=T\), and solving for the
\((1-\alpha)\)-quantile. Here, \(q=d\) for the residual tests and
\(q=d-m\), \(\nu=2\), for the projection test. We note, however, that in practice it is probably much easier to tabulate the critical values directly than solving \eqref{eq:reg_critical_distribution}.

\subsection{Common break-date estimation}\label{sec:reg_breakest}

Our theory assumes the number of breaks to be known. In practice (and in the application below) one has to estimate $m$, for which we follow the sequential algorithm suggested by \cite{BaiPerron1998, BaiPerron2003}. Their approach controls the probability of type 1 errors and consistently estimates the number of breaks when $\alpha$ is allowed to go to zero at an appropriate rate. Alternatively, a binary segmentation algorithm as studied in, e.g., \cite{Fryzlewicz2014}, can be applied for consistently estimating $m$. Note that we are interested in situations with a limited number of common breaks (in contrast to a large number of breaks that are potentially idiosyncratic) and thus restrict the maximum number of breaks to a reasonable number such as three.
  
We estimate the common break dates using the quasi-likelihood procedure of
\cite{QuPerron2007}. For a fixed trimming constant
\(0<\pi<\min_{1\leq j\leq m+1}\lambda_j\), define
\[
\mathcal K_T(\pi)
=\big\{\boldsymbol k\in\mathcal K_T:
\min_{1\leq j\leq m+1}(k_j-k_{j-1})/T\geq\pi\big\}.
\]
Let \(\ell_T(\boldsymbol k)\) be the maximized Gaussian quasi-log-likelihood of
\eqref{eq:regmodel} with intercept breaks at \(\boldsymbol k\), stable slopes,
and a common, unrestricted positive definite contemporaneous error covariance
matrix \(\Sigma\). Specifically, writing
\[
e_t(\boldsymbol k;c,D,\theta)
=
Y_t-c-\sum_{j=1}^{m}1\{t>k_j\}\Delta_j-X_t\theta,
\]
we have, up to an additive constant,
\[
\ell_T(\boldsymbol k)
=
\max_{c,D,\theta,\Sigma\succ0}
\left\{
-\frac{T}{2}\log\det\Sigma
-\frac12\sum_{t=1}^{T}
e_t(\boldsymbol k;c,D,\theta)'
\Sigma^{-1}
e_t(\boldsymbol k;c,D,\theta)
\right\},
\]
where \(\Sigma\succ0\) means that \(\Sigma\) is symmetric positive definite.
The break-date estimator is
\[
\widehat{\boldsymbol k}_{\mathrm{LR}}
=
\operatorname*{argmax}_{\boldsymbol k\in\mathcal K_T(\pi)}
\ell_T(\boldsymbol k).
\]
We set \(\widehat{\boldsymbol k}=\widehat{\boldsymbol k}_{\mathrm{LR}}\)
and compute the least-squares residuals as in Section \ref{sec:reg_tests}.

For fixed nonzero break vectors and fixed \(m\), Lemma 1 of
\cite{QuPerron2007} establishes the rate in Assumption \ref{ass:breakest}
under their Assumptions A1--A9 for this restricted specification (see Appendix \ref{app:superconsistency} for the specialization).
These impose additional conditions on the regressors and the error process,
so we retain Assumption \ref{ass:breakest} separately from Assumption
\ref{ass:regression}. The preceding test theory also applies to
other break-date estimators satisfying Assumption \ref{ass:breakest}.

\section{Simulations}\label{Sec:MC}
The small sample properties of our tests are studied using Monte Carlo simulations for two sets of experiments. Section \ref{Sec:MC_basic} focuses on a basic mean-shift model in dimensions $d=2,5,10$ to compare the size and power of the proposed tests. The second set of results in Section \ref{Sec:MC_VAR} considers a three-dimensional VAR model, features a much larger set of alternatives, applies the tests both to raw data and VAR residuals and additionally compares our tests to the one by \cite{OP2018}.

Size and power are computed based on 10.000 Monte Carlo replications and all tests are performed at the 5\% significance level. Long-run covariance estimation was done based on a quadratic spectral kernel with automatic lag selection \citep{andrews1991}.
\subsection{Basic scenario}\label{Sec:MC_basic}\label{Sec:MC_AR}
The first scenario is a simple mean-shift model with one or two breaks and possibly dependent errors.
\begin{equation}\label{eq:MC1}
y_{it}=\mu_i+\sum_{j=1}^{m}\delta_{ij}\mathbf{1}\{t>k_{ij}\}+u_{it},
\qquad t=1,\ldots,T,\quad i=1,\ldots,d .
\end{equation}
The break locations are $k_{ij}=\lceil z_{ij}T\rceil$, and
$\Delta_j=[\delta_{1j},\ldots,\delta_{dj}]'$ is the vector of mean shifts at
break $j$. W.l.o.g. $\mu_i$ is set equal to 0 for all $i$.
Consider the innovations
$\bm\varepsilon_t=[\varepsilon_{1t},\ldots,\varepsilon_{dt}]'
\stackrel{\mathrm{iid}}{\sim}N(0,R)$
with the AR-correlation structure $R_{ij}=a^{|i-j|}$.
Thus, correlation decreases with the distance between the series.
We consider the following three different error processes:
\[
u_{it}=
\begin{cases}
\varepsilon_{it}, & \text{iid},\\
\phi u_{i,t-1}+\sqrt{1-\phi^2}\,\varepsilon_{it}, & \text{AR(1)},\\
\sqrt{h_{it}}\,\varepsilon_{it}, & \text{GARCH(1,1)}
\end{cases}
\]
for $t=2,\ldots,T,$ and with $h_{it}=\omega+\alpha u_{i,t-1}^{2}+\beta h_{i,t-1}$.
We set $\phi=0.4$ and $(\omega,\alpha,\beta)=(0.15,0.20,0.65)$, with
$u_{i1}=\varepsilon_{i1}$ and $h_{i1}=1$. The errors thus have an unconditional variance of one in all three cases.

\subsubsection{Size}
We set the sample size $T=250,500,1000,2000$ and the
correlation parameter $a=0,0.5$.
Under $H_0$ all break dates are common, with $z_{ij}=0.5$
for one break and $(z_{i1},z_{i2})=(0.30,0.70)$ for two breaks. We set
$\delta_{i1}=0.5$ for all $i$ in the one-break case. For two breaks each series shifts by \(0.5\) in absolute value. At the first break, series 1 and 2 rise, and the direction alternates after every two series. At the second break, odd-numbered series rise and even-numbered series fall. This results in linearly independent jump vectors. For example, for $d=2$ the jump vectors are
\[
\Delta_1=(0.5,\,0.5)',\qquad
\Delta_2=(0.5,\,-0.5)'.
\]
For $d=5$ they are
\[
\Delta_1=(0.5,\,0.5,\,-0.5,\,-0.5,\,0.5)',\qquad
\Delta_2=(0.5,\,-0.5,\,0.5,\,-0.5,\,0.5)'.
\]

We treat the number of breaks as known and estimate their locations.
For one break, we use the $L^2$ CUSUM estimator described above. For two
breaks, we follow the least-squares partitioning approach of
\citet{BaiPerron2003} and estimate both dates jointly, requiring each
regime to contain at least $0.10T$ observations. We weight the
least-squares criterion by the inverse of the full-sample covariance
matrix, using the same cross-series weighting as in the one-break
$L^2$ CUSUM. When the errors are AR(1), we additionally apply
the tests to the residuals from fitting
\begin{equation}\label{eq:MC3}
y_{it}=\alpha_i+\sum_{j=1}^{m}b_{ij}\mathbf{1}\{t>k_j\}
+\phi_i y_{i,t-1}+e_{it}, \qquad t=2,\ldots,T .
\end{equation}
The autoregressive parameter $\phi_i$ is allowed to differ across series
and is held constant across regimes. We choose common intercept break dates
by evaluating the Gaussian likelihood at the equation-wise OLS estimates,
with trimming of $15\%$ for one break and $10\%$ for two breaks. 
For all fits the long-run covariance is estimated from the fitted residuals
and critical values are evaluated at the estimated break fractions. For one
break we use the nearest grid point in the tabulation described in Appendix
\ref{App:CVs}. For two breaks we use $20{,}000$ draws from the limiting process
and interpolate critical values from a grid with step size $0.02$.

Table \ref{tab:mc_basic_size} shows the results.
The tests tend to be a bit undersized for smaller sample sizes, more so
when the innovations are autocorrelated and dimensions are larger.
With AR(1) errors at $d=10$ and $T=250$ size distortions are considerable being as low as 0.1\%.
Fitting the AR model increases these rates but the tests still tend to be undersized. With increasing sample sizes, however, the rejection frequencies approach the nominal level. Under GARCH errors the residual test based on the $\sup$ norm is close to nominal size with one break and is a bit oversized in the case of two breaks. Unreported results relying on the sample covariance in the case of iid errors or using VAR-HAC  estimation \citep{denHaanLevin1997} under dependence show better size properties and we conclude that size distortions mostly arise due to difficulty in estimating the long-run covariances.

\begin{table}[!p]
\centering
\singlespacing
\begin{threeparttable}
\caption{Size with one or two common breaks}
\label{tab:mc_basic_size}
\footnotesize
\setlength{\tabcolsep}{3pt}
\renewcommand{\arraystretch}{0.82}
\begin{tabular}{@{}rrr@{\hspace{12pt}}
    *{3}{w{r}{24.5pt}}@{\hspace{16pt}}
    *{3}{w{r}{24.5pt}}@{\hspace{16pt}}
    *{3}{w{r}{29.5pt}}@{\hspace{16pt}}
    *{3}{w{r}{24.5pt}}@{}}
\toprule
 & & & \multicolumn{3}{c}{} & \multicolumn{6}{c}{AR(1) errors} & \multicolumn{3}{c}{} \\
\cmidrule(lr){7-12}
 & & & \multicolumn{3}{c}{IID errors} & \multicolumn{3}{c}{Mean-shift fit}
     & \multicolumn{3}{c}{AR(1) fit} & \multicolumn{3}{c}{GARCH(1,1) errors} \\
\cmidrule(lr){4-6}\cmidrule(lr){7-9}\cmidrule(lr){10-12}\cmidrule(lr){13-15}
$a$ & $d$ & $T$
 & $CB_P^{(2)}$ & $CB_R^{(2)}$ & $CB_R^{(\infty)}$
 & $CB_P^{(2)}$ & $CB_R^{(2)}$ & $CB_R^{(\infty)}$
 & $CB_{P,\mathrm{reg}}^{(2)}$ & $CB_{R,\mathrm{reg}}^{(2)}$ & $CB_{R,\mathrm{reg}}^{(\infty)}$
 & $CB_P^{(2)}$ & $CB_R^{(2)}$ & $CB_R^{(\infty)}$ \\
\midrule
\multicolumn{15}{@{}l}{\textit{Panel A. One break at 0.50}} \\[1pt]
0 & 2 & 250 & 4.1 & 3.4 & 3.4 & 3.6 & 2.9 & 2.9 & 3.8 & 3.3 & 3.3 & 4.8 & 4.6 & 5.0 \\
  &   & 500 & 4.4 & 3.7 & 4.0 & 4.7 & 3.8 & 3.7 & 4.6 & 3.7 & 3.8 & 4.9 & 4.8 & 5.3 \\
  &   & 1000 & 4.9 & 4.6 & 4.7 & 5.2 & 5.0 & 5.0 & 5.0 & 4.6 & 4.5 & 5.3 & 5.3 & 5.4 \\
  &   & 2000 & 5.1 & 5.3 & 5.2 & 5.3 & 5.4 & 5.2 & 5.1 & 5.2 & 5.1 & 5.5 & 5.2 & 5.2 \\
\addlinespace[1.2pt]
  & 5 & 250 & 3.1 & 2.5 & 3.2 & 1.5 & 1.0 & 2.0 & 3.1 & 2.8 & 3.2 & 3.7 & 3.4 & 4.9 \\
  &   & 500 & 4.0 & 3.9 & 4.1 & 3.4 & 2.9 & 3.2 & 4.2 & 4.1 & 4.0 & 4.6 & 4.4 & 5.2 \\
  &   & 1000 & 4.3 & 4.3 & 4.6 & 4.5 & 4.1 & 4.6 & 4.3 & 4.5 & 4.6 & 4.8 & 4.7 & 5.4 \\
  &   & 2000 & 4.8 & 4.7 & 5.1 & 5.0 & 4.7 & 5.1 & 4.9 & 4.7 & 5.0 & 5.0 & 5.0 & 5.2 \\
\addlinespace[1.2pt]
  & 10 & 250 & 1.9 & 1.6 & 2.9 & 0.2 & 0.1 & 1.4 & 2.0 & 1.9 & 2.8 & 2.0 & 1.9 & 4.8 \\
  &   & 500 & 3.1 & 3.0 & 3.8 & 1.2 & 1.0 & 2.7 & 3.4 & 3.2 & 3.7 & 3.4 & 3.1 & 5.1 \\
  &   & 1000 & 4.2 & 4.2 & 4.6 & 3.1 & 2.8 & 4.1 & 4.2 & 4.2 & 4.7 & 4.6 & 4.4 & 5.4 \\
  &   & 2000 & 5.1 & 4.9 & 5.2 & 4.4 & 4.3 & 4.9 & 4.9 & 4.9 & 5.1 & 5.0 & 4.8 & 5.4 \\
\addlinespace[3pt]
0.5 & 2 & 250 & 3.8 & 3.3 & 3.5 & 3.4 & 2.7 & 2.9 & 3.6 & 3.1 & 3.2 & 4.6 & 4.8 & 5.2 \\
  &   & 500 & 4.4 & 3.7 & 3.8 & 4.5 & 3.6 & 3.7 & 4.5 & 3.5 & 3.9 & 4.9 & 4.7 & 4.9 \\
  &   & 1000 & 5.1 & 4.5 & 4.7 & 5.3 & 4.6 & 4.6 & 5.2 & 4.3 & 4.5 & 5.5 & 5.3 & 5.5 \\
  &   & 2000 & 5.1 & 5.3 & 5.1 & 5.4 & 5.4 & 5.3 & 5.3 & 5.2 & 5.0 & 5.2 & 5.4 & 5.2 \\
\addlinespace[1.2pt]
  & 5 & 250 & 3.0 & 2.5 & 3.1 & 1.4 & 1.0 & 2.0 & 2.9 & 2.4 & 2.8 & 3.8 & 3.5 & 4.9 \\
  &   & 500 & 4.1 & 4.1 & 4.2 & 3.4 & 2.7 & 3.4 & 4.2 & 3.9 & 3.7 & 4.8 & 4.7 & 5.3 \\
  &   & 1000 & 4.3 & 4.2 & 4.8 & 4.6 & 4.2 & 4.7 & 4.7 & 4.4 & 4.7 & 5.1 & 4.8 & 5.4 \\
  &   & 2000 & 4.7 & 4.5 & 4.9 & 5.1 & 4.8 & 5.1 & 5.0 & 4.8 & 4.9 & 5.0 & 4.9 & 5.3 \\
\addlinespace[1.2pt]
  & 10 & 250 & 1.9 & 1.6 & 2.9 & 0.2 & 0.1 & 1.3 & 2.0 & 1.8 & 2.7 & 2.3 & 2.1 & 5.2 \\
  &   & 500 & 3.1 & 3.0 & 3.7 & 1.3 & 1.1 & 2.8 & 3.3 & 3.3 & 3.9 & 3.6 & 3.4 & 5.5 \\
  &   & 1000 & 4.3 & 4.0 & 4.4 & 3.0 & 3.0 & 4.2 & 4.5 & 4.4 & 4.4 & 4.5 & 4.4 & 5.5 \\
  &   & 2000 & 5.0 & 4.9 & 5.1 & 4.4 & 4.4 & 4.9 & 4.9 & 4.8 & 5.2 & 5.0 & 5.0 & 5.5 \\
\midrule
\multicolumn{15}{@{}l}{\textit{Panel B. Two breaks at 0.30 and 0.70}} \\[1pt]
0 & 2 & 250 & -- & 3.1 & 3.2 & -- & 2.6 & 2.7 & -- & 2.6 & 2.6 & -- & 5.1 & 5.7 \\
  &   & 500 & -- & 3.8 & 3.9 & -- & 3.4 & 3.5 & -- & 3.5 & 3.4 & -- & 5.2 & 5.9 \\
  &   & 1000 & -- & 4.4 & 4.7 & -- & 4.4 & 4.8 & -- & 4.4 & 4.5 & -- & 5.3 & 5.5 \\
  &   & 2000 & -- & 4.9 & 5.0 & -- & 5.0 & 5.2 & -- & 4.8 & 4.9 & -- & 5.4 & 5.5 \\
\addlinespace[1.2pt]
  & 5 & 250 & 3.7 & 2.8 & 3.2 & 2.9 & 1.8 & 2.2 & 3.7 & 2.8 & 2.5 & 4.8 & 4.5 & 6.4 \\
  &   & 500 & 4.1 & 3.4 & 3.7 & 3.7 & 2.8 & 3.4 & 4.3 & 3.6 & 3.7 & 4.9 & 4.7 & 6.2 \\
  &   & 1000 & 4.9 & 4.3 & 4.3 & 4.7 & 4.2 & 4.3 & 5.1 & 4.3 & 4.4 & 5.6 & 5.2 & 6.0 \\
  &   & 2000 & 5.1 & 4.9 & 5.0 & 5.3 & 5.0 & 5.0 & 5.0 & 5.0 & 4.9 & 5.5 & 5.3 & 5.9 \\
\addlinespace[1.2pt]
  & 10 & 250 & 2.4 & 2.4 & 2.7 & 0.6 & 0.3 & 1.5 & 2.8 & 2.7 & 2.7 & 3.1 & 2.8 & 6.4 \\
  &   & 500 & 3.3 & 3.3 & 3.4 & 2.1 & 1.7 & 2.6 & 3.6 & 3.5 & 3.4 & 3.9 & 3.8 & 6.0 \\
  &   & 1000 & 4.0 & 4.1 & 4.3 & 3.4 & 3.3 & 4.1 & 4.3 & 4.3 & 4.4 & 4.6 & 4.2 & 6.2 \\
  &   & 2000 & 4.7 & 4.8 & 4.6 & 4.3 & 4.3 & 4.5 & 4.7 & 4.8 & 4.7 & 4.9 & 5.1 & 5.4 \\
\addlinespace[3pt]
0.5 & 2 & 250 & -- & 3.1 & 3.0 & -- & 2.7 & 2.7 & -- & 2.5 & 2.5 & -- & 5.3 & 5.6 \\
  &   & 500 & -- & 3.8 & 3.8 & -- & 3.3 & 3.4 & -- & 3.2 & 3.6 & -- & 5.1 & 6.0 \\
  &   & 1000 & -- & 4.6 & 4.6 & -- & 4.4 & 4.6 & -- & 4.3 & 4.4 & -- & 5.4 & 6.0 \\
  &   & 2000 & -- & 4.9 & 5.0 & -- & 5.0 & 5.1 & -- & 4.9 & 5.0 & -- & 5.6 & 5.4 \\
\addlinespace[1.2pt]
  & 5 & 250 & 3.6 & 2.9 & 3.5 & 3.0 & 1.8 & 2.7 & 4.2 & 3.5 & 3.6 & 5.1 & 4.4 & 6.7 \\
  &   & 500 & 4.0 & 3.6 & 3.8 & 3.9 & 2.8 & 3.5 & 4.2 & 3.6 & 3.8 & 5.3 & 5.0 & 6.4 \\
  &   & 1000 & 4.9 & 4.2 & 4.4 & 5.0 & 4.4 & 4.4 & 5.0 & 4.4 & 4.4 & 5.4 & 5.3 & 6.4 \\
  &   & 2000 & 4.9 & 5.0 & 5.0 & 5.3 & 5.2 & 5.3 & 5.0 & 5.1 & 5.2 & 5.4 & 5.3 & 6.0 \\
\addlinespace[1.2pt]
  & 10 & 250 & 2.3 & 2.3 & 2.7 & 0.6 & 0.3 & 1.3 & 2.9 & 2.7 & 2.7 & 2.8 & 2.8 & 6.8 \\
  &   & 500 & 3.6 & 3.3 & 3.4 & 2.2 & 1.6 & 2.6 & 3.9 & 3.6 & 3.6 & 4.2 & 3.8 & 6.5 \\
  &   & 1000 & 4.0 & 4.1 & 4.5 & 3.4 & 3.3 & 4.4 & 4.0 & 4.3 & 4.7 & 4.5 & 4.4 & 6.2 \\
  &   & 2000 & 4.6 & 4.8 & 4.8 & 4.3 & 4.3 & 4.8 & 4.7 & 4.9 & 4.8 & 4.9 & 5.1 & 6.0 \\
\bottomrule
\end{tabular}
\begin{tablenotes}
\footnotesize
\item \textit{Note:} Rejection percentages at the nominal $5\%$ level
from $10{,}000$ draws per design. $CB_P^{(2)}$, $CB_R^{(2)}$, and $CB_R^{(\infty)}$
denote the projection $L^2$, residual $L^2$, and residual $\sup$ tests,
respectively. The subscript $\mathrm{reg}$ denotes tests based on the
fitted AR(1) model.
All fits use quadratic spectral long-run covariance estimation. Note that $CB_P^{(2)}$ cannot be computed when $d=m=2$.
\end{tablenotes}
\end{threeparttable}
\end{table}

\FloatBarrier

\begin{figure}[!t]
\centering
\includegraphics[width=.94\linewidth]{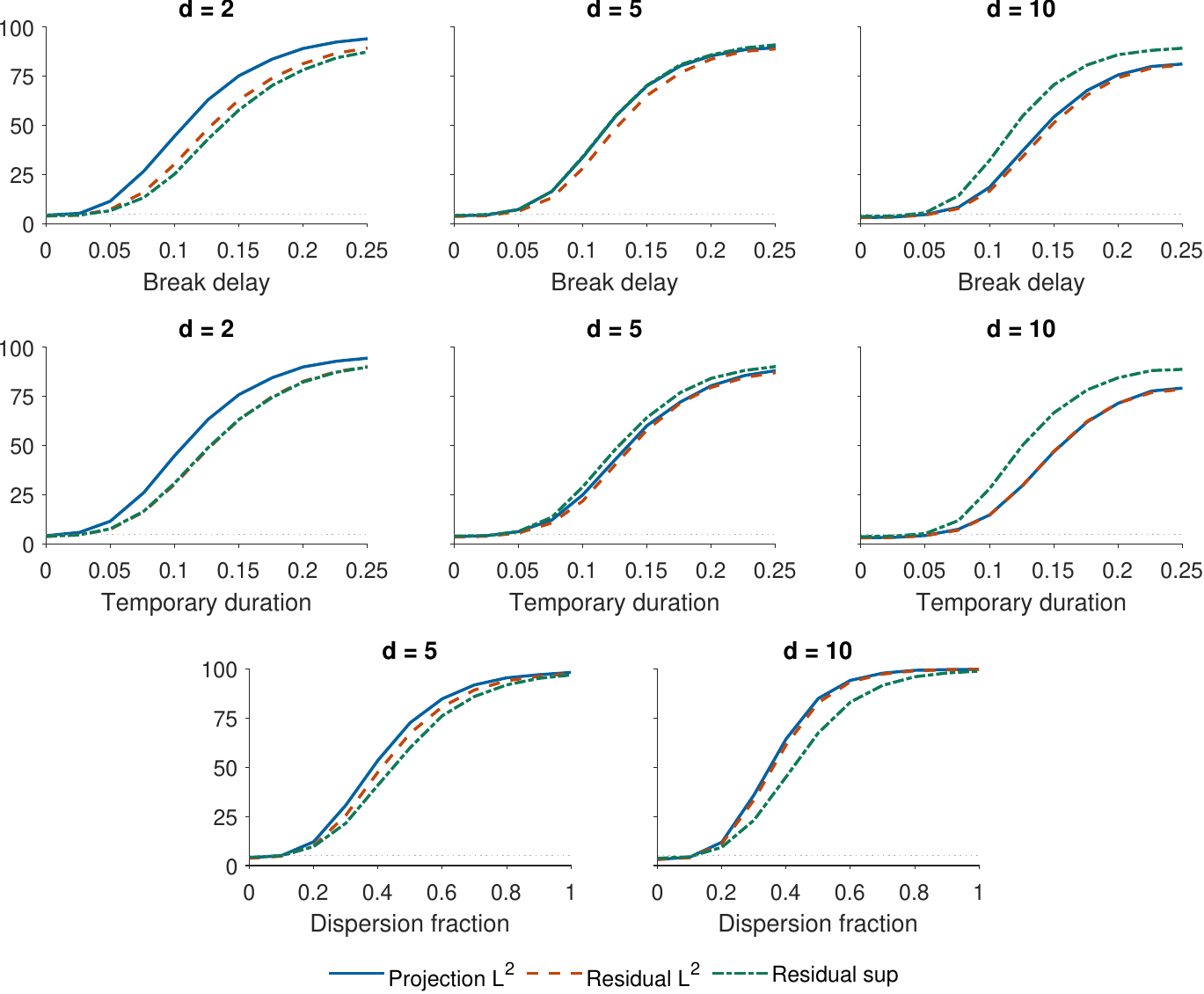}
\caption{Power in percent for the delayed-break alternative
$H_{1A}$ (top), the temporary-shift alternative $H_{1B}$ (middle), and the
dispersed-break alternative $H_{1C}$ (bottom). In $H_{1A}$ and $H_{1B}$,
$\tau$ is the delay or duration, respectively, as a fraction of $T$.
In $H_{1C}$, $\lambda$ is the fraction of the distance toward the target
break dates. }
\label{fig:mc_basic_power}
\end{figure}

\subsubsection{Power}
We compare the power of our proposed tests for $T=500$ and iid errors with $a=0.5$. We set
the size of the mean shift to $0.5$ and fit one common break throughout.
We consider three alternatives. Under $H_{1A}$, $z_i=0.5$ for $i=1,\ldots,d-1$ and the $d$-th series
breaks at $z_d=0.5+\tau$, where $z_i=z_{i1}$. Under $H_{1B}$, the
first $d-1$ series again break at $0.5$, whereas the $d$-th series has
a temporary shift, $y_{dt}=0.5\,\mathbf{1}\{\lceil 0.5T\rceil<t\le
\lceil(0.5+\tau)T\rceil\}+u_{dt}$. In both cases $\tau=0,0.025,\ldots,0.25$.
Under $H_{1C}$, $z_i=0.5+\lambda(s_i-0.5)$ for $\lambda=0,0.1,\ldots,1$,
where $s_i$ are equally spaced on $[0.30,0.70]$ for $d=5$ and
$[0.25,0.70]$ for $d=10$. To avoid different treatment of a particular position in this
non-exchangeable correlation structure,
the break assignments across series are randomly permuted
in each replication.

Figure \ref{fig:mc_basic_power} shows the results. For delayed and temporary
shifts, power tends to be higher for the projection-based test at $d=2$
and for the residual $\sup$ test at $d=10$ as expected from our local power results in Section \ref{Sec:localpower} and the sparse nature of the alternatives. For the ``dense'' type alternative $H_{1C}$ the tests based on the $L^2$ norm are preferable and for $d=5$ the projection test has slightly more power than the residual-based approach. 

\FloatBarrier

\subsection{VAR model and comparison to Oka-Perron}\label{Sec:MC_VAR}
The previous simulations indicated that the tests are well behaved, have reasonable power and no strong ranking between the three suggested tests emerges. Here we extend the simulations to cover more general data generating processes, namely a 3-dimensional VAR(1) model, a much larger set of alternatives, comparing tests for raw data against those for model-based residuals, and comparison to the test proposed by \cite{OP2018}. The data generating process is
\begin{equation}\label{eq:MC_VAR}
Y_t=\mu+\mathbf{1}\{t>k_0\}\Delta+g(t/T)+AY_{t-1}
+\varepsilon_t,
\qquad
\varepsilon_t\stackrel{\mathrm{iid}}{\sim}N(0,R),
\end{equation}
for $t=1,\ldots,T$, where $\mu=0$, $\Delta=[0.5\;0.5\;0.5]'$,
$k_0=\lfloor0.5T\rfloor$, and $R_{ij}=a^{|i-j|}$ with
$a=0,0.5$. The coefficient matrix is constant across regimes given by
\[
A=
\begin{pmatrix}
0.45 & 0.15 & 0.1\\
0.05 & 0.4 & 0.15\\
0.1 & 0.05 & 0.35
\end{pmatrix},
\]
implying moderate dependence. We consider $T=250,500$, discard 300 zero-intercept
burn-in observations, and use $10{,}000$ replications at the
nominal $5\%$ significance level.

Under $H_0$, $g(u)=0$, so all intercepts increase by $0.5$ at
the common break fraction $z_0=0.5$. Under the alternatives,
$g$ introduces different break dates, temporary shifts, additional
permanent changes, or gradual changes of fixed size. They affect only the intercepts and
the corresponding responses of the unconditional means depend on the VAR dynamics.

For a compact description, define
\[
I_z(u)=\mathbf{1}\{u>z\},
\qquad
p_{\ell,r}(u)=\mathbf{1}\{\ell<u\leq r\},
\qquad
r_{\ell,r}(u)=
\min\left\{1,\max\left\{0,\frac{u-\ell}{r-\ell}\right\}\right\}.
\]
Let $e_i$ denote the $i$th coordinate vector and set
\[
v=\frac{(1,1,-2)'}{\sqrt{6}},
\]
which has unit length and is orthogonal to $\Delta$.
The alternatives are given in Table \ref{tab:VAR_alternatives}.
The coordinates of $g$ are randomly permuted across equations in
each replication, keeping $A$ and $R$ fixed. Orthogonality here
refers to the intercept changes, not necessarily to their
long-run mean effects, which are transformed by $(I_3-A)^{-1}$.

\begin{table}[t]
\centering
\caption{Alternatives for the VAR simulations}
\label{tab:VAR_alternatives}
\small
\begin{tabularx}{\textwidth}{@{}l l X@{}}
\toprule
Alternative & $g(u)$ & Description \\
\midrule
Delayed break
& $-0.5e_3p_{0.5,0.75}(u)$
& The third component breaks later at $0.75$. \\

Staggered breaks
& $0.5e_1p_{0.3,0.5}(u)-0.5e_3p_{0.5,0.7}(u)$
& The components break at $0.3$, $0.5$, and $0.7$. \\

Temporary shift
& $-0.5e_3I_{0.75}(u)$
& The third component returns to its initial intercept at $0.75$. \\

Additional shift
& $0.5e_3I_{0.75}(u)$
& The third component experiences a further permanent increase at $0.75$. \\

Additional pulse
& $0.5e_3p_{0.6,0.8}(u)$
& The third component experiences a temporary additional increase between $0.6$ and $0.8$. \\

Orthogonal shift
& $0.5vI_{0.75}(u)$
& A permanent change at $0.75$ in a direction orthogonal to the common intercept change. \\

Orthogonal pulse
& $0.5vp_{0.6,0.8}(u)$
& A temporary change between $0.6$ and $0.8$ in the same orthogonal direction. \\

Smooth shift
& $0.75e_3r_{0.55,0.85}(u)$
& The third component's intercept increases linearly between $0.55$ and $0.85$ and then remains constant. \\

Smooth orthogonal shift
& $0.75vr_{0.55,0.85}(u)$
& A gradual permanent change over the same interval in the orthogonal direction. \\
\bottomrule
\end{tabularx}

\medskip
\begin{minipage}{\textwidth}
\footnotesize
Notes: The table reports the additional intercept term $g(u)$,
where $u=t/T$. Here, $e_i$ denotes the $i$th coordinate vector,
$v=(1,1,-2)'/\sqrt{6}$,
$I_z(u)=\mathbf{1}\{u>z\}$,
$p_{\ell,r}(u)=\mathbf{1}\{\ell<u\leq r\}$, and
$r_{\ell,r}(u)=\min\{1,\max\{0,(u-\ell)/(r-\ell)\}\}$.
The coordinates of $g$ are randomly permuted in each replication,
while the VAR coefficient matrix and innovation covariance remain fixed.
\end{minipage}
\end{table}

We compare eight tests. The tests $CB_P^{(2)}$,
$CB_R^{(2)}$, and $CB_R^{(\infty)}$ are applied directly to $Y_t$,
using the CUSUM common-break estimator and quadratic spectral
long-run covariance estimation as above. We additionally compute
$CB_{P,\mathrm{reg}}^{(2)}$, $CB_{R,\mathrm{reg}}^{(2)}$, and $CB_{R,\mathrm{reg}}^{(\infty)}$ from a fitted VAR(1) with a
common intercept break, following Section \ref{sec:reg_tests}.
The common date maximizes the Gaussian profile likelihood over a
$15\%$-trimmed grid, with all lag coefficients estimated and held
constant across regimes, as in Section \ref{sec:reg_breakest}.
The innovation covariance is estimated by the sample covariance
of the fitted residuals. 

We also consider the quasi-likelihood ratio test of \cite{OP2018}.
Let $\ell_T(k_1,k_2,k_3;\theta)$ denote the Gaussian
quasi-log-likelihood with equation-specific intercept-break dates,
and let $\ell_T(k;\theta)$ denote its counterpart under a common
break date $k$, where $\theta$ collects the remaining coefficients
and covariance parameters. Their statistic is
\[
\mathrm{OP}
=
2\left\{
\sup_{k_1,k_2,k_3,\theta}\ell_T(k_1,k_2,k_3;\theta)
-
\sup_{k,\theta}\ell_T(k;\theta)
\right\}.
\]
We implement it for a location model applied to the raw
observations and for the conditional VAR(1) model using a 
$15\%$ trimming. Critical values are
obtained for each sample from $1{,}000$ simulations of the asymptotic distribution derived in \cite{OP2018} with nuisance parameters estimated under the common-break
null. The test is applied to the raw data using robust long-run covariance estimation for inference,
whereas the test applied to the VAR model relies on standard residual covariances.

\begin{table}[h!]
\centering
\caption{Size and power for VAR model $T=250$}
\label{tab:VAR_regular_T250}
\begin{threeparttable}
\small
\setlength{\tabcolsep}{4pt}
\renewcommand{\arraystretch}{1.28}
\begin{tabular}{@{}lrrrr|rrrr@{}}
\toprule
& \multicolumn{4}{c}{Raw data} & \multicolumn{4}{c}{VAR model} \\
\cmidrule(lr){2-5}\cmidrule(lr){6-9}
Scenario & $CB_P^{(2)}$ & $CB_R^{(2)}$ & $CB_R^{(\infty)}$ & $OP$
& $CB_{P,\mathrm{reg}}^{(2)}$ & $CB_{R,\mathrm{reg}}^{(2)}$ & $CB_{R,\mathrm{reg}}^{(\infty)}$ & $\mathrm{OP}^{\mathrm{SA}}$ \\
\midrule
\multicolumn{9}{l}{\textit{Innovation correlation: $a=0$}} \\
$H_0$ & 2.9 & 2.3 & 2.8 & 5.6 & 3.6 & 3.1 & 3.4 & 6.5 \\
Delayed break & 36.1 & 31.4 & 35.0 & 47.8 & 38.5 & 33.9 & 34.1 & 43.8 \\
Staggered breaks & 52.7 & 48.9 & 52.5 & 70.0 & 58.7 & 55.7 & 55.2 & 69.3 \\
Temporary shift & 31.8 & 29.7 & 33.7 & 4.2 & 38.1 & 37.3 & 38.5 & 9.7 \\
Additional shift & 21.4 & 31.8 & 35.4 & 15.3 & 22.7 & 31.7 & 31.9 & 25.4 \\
Additional pulse & 6.9 & 8.5 & 9.5 & 7.0 & 9.2 & 12.8 & 12.7 & 6.9 \\
Orthogonal shift & 35.5 & 29.9 & 22.4 & 7.6 & 40.6 & 35.8 & 27.9 & 12.9 \\
Orthogonal pulse & 10.4 & 9.4 & 8.6 & 10.1 & 14.1 & 12.6 & 10.3 & 13.1 \\
Smooth shift & 20.0 & 35.0 & 38.7 & 19.1 & 20.4 & 33.0 & 32.9 & 26.3 \\
Smooth orthogonal shift & 35.7 & 32.9 & 26.0 & 10.0 & 40.2 & 38.6 & 30.5 & 23.9 \\
\noalign{\vskip 3pt}
\midrule
\multicolumn{9}{l}{\textit{Innovation correlation: $a=0.5$}} \\
$H_0$ & 2.6 & 1.7 & 2.0 & 3.3 & 3.5 & 3.1 & 3.3 & 5.5 \\
Delayed break & 48.0 & 42.5 & 42.4 & 52.8 & 54.2 & 49.3 & 46.1 & 56.7 \\
Staggered breaks & 66.8 & 59.1 & 59.2 & 76.0 & 76.3 & 70.5 & 67.7 & 83.9 \\
Temporary shift & 44.4 & 37.4 & 38.9 & 9.2 & 53.2 & 45.7 & 43.3 & 9.7 \\
Additional shift & 31.5 & 37.4 & 38.0 & 10.3 & 35.2 & 39.7 & 34.4 & 20.2 \\
Additional pulse & 9.0 & 10.9 & 11.8 & 7.0 & 12.9 & 17.7 & 19.4 & 11.6 \\
Orthogonal shift & 49.9 & 48.2 & 35.3 & 11.2 & 57.8 & 54.8 & 43.5 & 13.1 \\
Orthogonal pulse & 12.9 & 12.1 & 10.1 & 21.8 & 19.8 & 22.1 & 16.6 & 33.5 \\
Smooth shift & 25.4 & 37.0 & 37.3 & 10.1 & 25.5 & 34.6 & 30.1 & 15.1 \\
Smooth orthogonal shift & 37.2 & 42.7 & 33.3 & 16.0 & 40.5 & 44.5 & 35.6 & 27.5 \\
\bottomrule
\end{tabular}

\medskip
\begin{tablenotes}[flushleft]
\footnotesize
\item \textit{Note:} Data are generated from the three-variable VAR(1) in equation \eqref{eq:MC_VAR}.
Under $H_0$, all intercepts increase by $0.5$ at $z_i=0.5$;
the alternatives are described in the Table \ref{tab:VAR_alternatives}.
``Raw data'' refers to the tests applied directly to the data, whereas ``VAR model'' refers to model based tests. All powers are size adjusted.
\end{tablenotes}
\end{threeparttable}
\end{table}

\begin{table}[h!]
\centering
\caption{Size and power for VAR model $T=500$}
\label{tab:VAR_regular_T500}
\begin{threeparttable}
\small
\setlength{\tabcolsep}{4pt}
\renewcommand{\arraystretch}{1.28}
\begin{tabular}{@{}lrrrr|rrrr@{}}
\toprule
& \multicolumn{4}{c}{Raw data} & \multicolumn{4}{c}{VAR model} \\
\cmidrule(lr){2-5}\cmidrule(lr){6-9}
Scenario & $CB_P^{(2)}$ & $CB_R^{(2)}$ & $CB_R^{(\infty)}$ & $OP$
& $CB_{P,\mathrm{reg}}^{(2)}$ & $CB_{R,\mathrm{reg}}^{(2)}$ & $CB_{R,\mathrm{reg}}^{(\infty)}$ & $OP$ \\
\midrule
\multicolumn{9}{l}{\textit{Innovation correlation: $a=0$}} \\
$H_0$ & 3.7 & 4.0 & 4.2 & 4.9 & 4.5 & 4.5 & 4.3 & 5.8 \\
Delayed break & 75.4 & 74.0 & 78.1 & 75.0 & 74.9 & 73.3 & 78.2 & 84.2 \\
Staggered breaks & 88.2 & 89.1 & 92.1 & 94.0 & 90.0 & 90.4 & 93.3 & 98.3 \\
Temporary shift & 72.9 & 72.2 & 76.2 & 4.0 & 76.0 & 75.6 & 81.2 & 16.8 \\
Additional shift & 45.7 & 74.4 & 78.7 & 15.3 & 46.2 & 72.9 & 78.2 & 37.8 \\
Additional pulse & 13.0 & 19.7 & 21.7 & 9.0 & 15.7 & 25.9 & 29.8 & 9.6 \\
Orthogonal shift & 76.2 & 71.6 & 56.4 & 7.5 & 78.4 & 75.1 & 65.0 & 16.7 \\
Orthogonal pulse & 25.7 & 20.3 & 15.5 & 9.0 & 31.1 & 27.2 & 21.8 & 22.3 \\
Smooth shift & 41.7 & 78.7 & 82.7 & 25.4 & 41.1 & 75.1 & 79.7 & 44.3 \\
Smooth orthogonal shift & 75.4 & 77.7 & 63.9 & 11.6 & 75.9 & 80.1 & 71.1 & 43.9 \\
\noalign{\vskip 3pt}
\midrule
\multicolumn{9}{l}{\textit{Innovation correlation: $a=0.5$}} \\
$H_0$ & 3.2 & 2.8 & 3.3 & 2.7 & 4.1 & 3.9 & 4.0 & 5.0 \\
Delayed break & 91.4 & 88.0 & 87.3 & 77.9 & 92.8 & 90.4 & 89.5 & 92.8 \\
Staggered breaks & 98.4 & 96.8 & 96.4 & 94.7 & 99.2 & 98.2 & 98.2 & 99.6 \\
Temporary shift & 89.9 & 85.9 & 86.7 & 8.9 & 92.1 & 89.4 & 88.9 & 21.4 \\
Additional shift & 67.1 & 85.9 & 85.4 & 9.6 & 69.7 & 86.0 & 83.4 & 36.7 \\
Additional pulse & 21.4 & 28.5 & 30.9 & 6.5 & 31.4 & 45.5 & 48.0 & 12.6 \\
Orthogonal shift & 90.5 & 92.6 & 82.0 & 10.0 & 92.6 & 94.1 & 88.3 & 22.4 \\
Orthogonal pulse & 37.4 & 37.2 & 25.3 & 19.9 & 54.2 & 57.8 & 43.3 & 57.6 \\
Smooth shift & 53.5 & 80.5 & 80.1 & 12.9 & 51.8 & 77.6 & 72.4 & 29.0 \\
Smooth orthogonal shift & 73.5 & 85.0 & 74.9 & 19.8 & 74.8 & 85.4 & 74.5 & 59.7 \\
\bottomrule
\end{tabular}

\medskip
\begin{tablenotes}[flushleft]
\footnotesize
\item \textit{Note:} Data are generated from the three-variable VAR(1) in equation \eqref{eq:MC_VAR}.
Under $H_0$, all intercepts increase by $0.5$ at $z_i=0.5$;
the alternatives are described in the Table \ref{tab:VAR_alternatives}.
``Raw data'' refers to the tests applied directly to the data, whereas ``VAR model'' refers to model based tests. All powers are size adjusted.
\end{tablenotes}
\end{threeparttable}
\end{table}

The results can be found in Tables \ref{tab:VAR_regular_T250} and \ref{tab:VAR_regular_T500}. Concerning size we note that size is a bit lower when applying tests to the raw data, but still in an acceptable range considering that this depends on the long-run covariance estimation for which we use a standard bandwidth selection rule. For the VAR-based tests OP shows good size, while our tests are a bit undersized in this setting. 

The (size adjusted) power comparison allows for a number of conclusions. Comparing our  projection-based statistic $CB_P^{(2)}$ to the residual-based ones $CB_R^{(2)}$ and $CB_R^{(\infty)}$ confirms what we saw in the previous section that none of the tests clearly dominates the others. For the ``additional shift'', ``additional pulse'' and ``smooth shift'' alternatives the residual tests are always clearly preferable, but in several other scenarios $CB_P^{(2)}$ tends to perform a little better. Regarding the choice of the norm we compare $CB_R^{(2)}$ and $CB_R^{(\infty)}$ and note that power is often close and even within certain alternatives depends on the sample size and error correlation $a$. However, in all alternatives featuring an orthogonal direction to the original break the $L_2$ norm is clearly preferable. 

Comparing the raw data tests to the VAR model ones we observe that the tests based on the raw data perform surprisingly well and often have comparable or even higher power than the model based tests. The only clear power gains are in the two ``pulse'' and the ``temporary shift'' alternatives, where the VAR-based tests are preferable. 

Finally, comparing our proposed test to OP, the likelihood ratio test by \cite{OP2018}, we observe that for smaller sample sizes ($T=250$) OP has significantly more power against the alternatives ``delayed break'', ``staggered breaks'', and ``orthogonal pulse''. When $T=500$  our tests are competitive, in particular when applied to the raw data. For all other alternatives our tests have significantly more power. This can be explained by the construction of the test statistics. OP is constructed precisely for those alternatives for which it performs better, whereas our tests, being CUSUM-type statistics, are able to detect more general alternatives. 

Overall, the simulation results highlight the complementary strengths of the two approaches. The OP test is particularly effective against alternatives involving distinct break dates, whereas our CUSUM-based tests often have substantially higher power against more general deviations from a common-break specification. This makes the latter particularly attractive as specification tests for fitted common-break models, where the form of potential misspecification is generally unknown. Since no procedure dominates across all alternatives, we recommend applying them jointly when testing the common-break assumption.

\section{Application to CPI Subcomponents}\label{Sec:App}
We apply our tests to disaggregated US inflation data to assess whether common-break models provide an adequate description of the dynamics of related CPI components. We consider both single and multiple common breaks and compare our results to the test by \cite{OP2018}.
\subsection{BLS Inflation Data}
The Bureau of Labor Statistics (BLS) provides detailed monthly data on individual components that are aggregated into the consumer price index (CPI) from which inflation is computed. Historical data for a total 272 subcategories consisting of basic items and (intermediate) aggregates organized in a hierarchical tree were obtained.\footnote{Details and a visual representation of the hierarchy and aggregation of the items can be found at  \url{https://www.bls.gov/cpi/additional-resources/cpi-item-aggregation.htm}.} Furthermore, price indices for several special aggregates (such as Energy, Durables or Services) commonly reported can also be found. Data going back as far as 1913 is available for some categories, but due to changes in the composition of the basket of goods used to calculate the CPI, the coverage varies for the different items with the latest starting dates for the vast majority of items being December 1997. Seasonally adjusted data is also available for most series but has less temporal coverage.

We consider seasonally adjusted data of the 34 CPI series through level 2 and use their direct subcomponents, including level 3 components, for the co-break tests. Monthly log differences of the indexes from January 1998 to May 2025 give 328 inflation observations per series. For three level-2 and eleven level-3 series, the seasonally adjusted indexes start later. We use unadjusted monthly changes until two consecutive adjusted index values are available, in line with the BLS practice of using unadjusted components to construct seasonally adjusted aggregates. Two series have gaps within the sample: ``Fees for lessons or instructions'' in April 2020 and ``Educational books and supplies'' in June–September 2024. We carry the last observed index forward, so inflation is zero in the missing months and the cumulative change is recorded when observations resume.

Plots of the ACF and PACF (not reported) suggest weak to medium autocorrelation mostly consistent with an AR(1) model and first order autocorrelation of less than 0.6, often much lower.

\subsection{Results}

\begin{table}[t!]\centering
\begin{threeparttable}
\caption{Break estimates of CPI components and their subcomponents}\label{tab:app_breaks}
\footnotesize
\setlength{\tabcolsep}{4pt}
\renewcommand{\arraystretch}{0.95}
\begin{tabular}{>{\raggedright\arraybackslash}p{0.45\linewidth} l ll|ll}
\toprule
 &  & \multicolumn{2}{c}{CUSUM} & \multicolumn{2}{c}{AR(1) intercept} \\
\cmidrule(lr){3-4}\cmidrule(lr){5-6}
Component (\#subcomponents) & Code & Component & Subcomp. & Component & Subcomp. \\
\midrule
All items (8) & SA0 & 2020-06\textsuperscript{*} & 2010-10\textsuperscript{**} & 2020-05\textsuperscript{**} & 2021-02\textsuperscript{***} \\
\hspace*{1.2em}Food and beverages (2) & SAF & 2020-01 & 2009-12\textsuperscript{**} & 2021-04\textsuperscript{***} & 2021-04\textsuperscript{***} \\
\hspace*{1.2em}\hspace*{1.2em}Food (2) & SAF1 & 2020-01 & 2020-06\textsuperscript{**} & 2021-04\textsuperscript{***} & 2021-04\textsuperscript{***} \\
\hspace*{1.2em}\hspace*{1.2em}Alcoholic beverages (2) & SAF116 & 2009-01\textsuperscript{**} & 2009-02\textsuperscript{*} & 2009-01\textsuperscript{*} & 2009-01\textsuperscript{*} \\
\hspace*{1.2em}Housing (3) & SAH & 2021-02\textsuperscript{**} & 2017-12\textsuperscript{**} & 2021-02\textsuperscript{***} & 2021-03\textsuperscript{***} \\
\hspace*{1.2em}\hspace*{1.2em}Shelter (3) & SAH1 & 2021-03\textsuperscript{*} & 2017-06 & 2021-03\textsuperscript{***} & 2021-04\textsuperscript{***} \\
\hspace*{1.2em}\hspace*{1.2em}Fuels and utilities (2) & SAH2 & 2008-08 & 2003-03\textsuperscript{*} & 2008-08 & 2003-03\textsuperscript{***} \\
\hspace*{1.2em}\hspace*{1.2em}Household furnishings and operations (6) & SAH3 & 2018-01\textsuperscript{***} & 2017-12\textsuperscript{**} & 2020-04\textsuperscript{***} & 2020-03\textsuperscript{***} \\
\hspace*{1.2em}Apparel (5) & SAA & 2020-06\textsuperscript{*} & 2006-04 & 2020-06\textsuperscript{**} & 2020-06 \\
\hspace*{1.2em}\hspace*{1.2em}Men's and boys' apparel (2) & SAA1 & 2020-06\textsuperscript{*} & 2007-02 & 2020-06\textsuperscript{**} & 2020-06\textsuperscript{*} \\
\hspace*{1.2em}\hspace*{1.2em}Women's and girls' apparel (2) & SAA2 & 2020-06 & 2020-06 & 2020-06 & 2020-06 \\
\hspace*{1.2em}\hspace*{1.2em}Footwear (3) & SEAE & 2004-08 & 2007-08 & 2003-05 & 2003-05 \\
\hspace*{1.2em}\hspace*{1.2em}Infants' and toddlers' apparel (0) & SEAF & 2020-06 & - & 2021-04 & - \\
\hspace*{1.2em}\hspace*{1.2em}Jewelry and watches (2) & SEAG & 2006-04\textsuperscript{*} & 2006-04 & 2005-08\textsuperscript{*} & 2005-08 \\
\hspace*{1.2em}Transportation (2) & SAT & 2020-06 & 2016-03 & 2020-05 & 2020-05 \\
\hspace*{1.2em}\hspace*{1.2em}Private transportation (5) & SAT1 & 2020-06 & 2020-06\textsuperscript{***} & 2020-05 & 2020-06\textsuperscript{***} \\
\hspace*{1.2em}\hspace*{1.2em}Public transportation (2) & SETG & 2013-04 & 2013-09 & 2013-04 & 2004-02 \\
\hspace*{1.2em}Medical care (2) & SAM & 2008-02\textsuperscript{***} & 2012-08\textsuperscript{***} & 2008-02\textsuperscript{***} & 2012-08\textsuperscript{***} \\
\hspace*{1.2em}\hspace*{1.2em}Medical care commodities (1) & SAM1 & 2016-10\textsuperscript{**} & - & 2016-10\textsuperscript{**} & - \\
\hspace*{1.2em}\hspace*{1.2em}Medical care services (2) & SAM2 & 2008-02\textsuperscript{**} & 2010-10\textsuperscript{***} & 2008-02\textsuperscript{***} & 2010-10\textsuperscript{***} \\
\hspace*{1.2em}Recreation (7) & SAR & 2020-08\textsuperscript{***} & 2019-08\textsuperscript{**} & 2021-02\textsuperscript{***} & 2021-02\textsuperscript{***} \\
\hspace*{1.2em}\hspace*{1.2em}Video and audio (4) & SERA & 2015-09\textsuperscript{***} & 2013-11\textsuperscript{***} & 2015-09\textsuperscript{***} & 2013-11\textsuperscript{***} \\
\hspace*{1.2em}\hspace*{1.2em}Pets, pet products and services (2) & SERB & 2020-11 & 2021-08 & 2021-04\textsuperscript{**} & 2021-05\textsuperscript{***} \\
\hspace*{1.2em}\hspace*{1.2em}Sporting goods (2) & SERC & 2018-11 & 2020-06 & 2018-11 & 2020-06 \\
\hspace*{1.2em}\hspace*{1.2em}Photography (1) & SERD & 2016-05\textsuperscript{***} & - & 2020-01\textsuperscript{***} & - \\
\hspace*{1.2em}\hspace*{1.2em}Other recreational goods (3) & SERE & 2020-07\textsuperscript{***} & 2019-05\textsuperscript{***} & 2020-07\textsuperscript{***} & 2021-02\textsuperscript{***} \\
\hspace*{1.2em}\hspace*{1.2em}Other recreation services (3) & SERF & 2021-02 & 2021-02 & 2021-02 & 2021-02 \\
\hspace*{1.2em}\hspace*{1.2em}Recreational reading materials (0) & SERG & 2017-11 & - & 2018-03 & - \\
\hspace*{1.2em}Education and communication (2) & SAE & 2013-04\textsuperscript{***} & 2010-07\textsuperscript{***} & 2013-04\textsuperscript{***} & 2010-05\textsuperscript{***} \\
\hspace*{1.2em}\hspace*{1.2em}Education (2) & SAE1 & 2010-07\textsuperscript{***} & 2010-05\textsuperscript{***} & 2010-05\textsuperscript{***} & 2010-05\textsuperscript{***} \\
\hspace*{1.2em}\hspace*{1.2em}Communication (2) & SAE2 & 2005-09 & 2005-09 & 2005-09 & 2005-09 \\
\hspace*{1.2em}Other goods and services (2) & SAG & 2001-10\textsuperscript{*} & 2021-07\textsuperscript{***} & 2002-07\textsuperscript{**} & 2021-03\textsuperscript{***} \\
\hspace*{1.2em}\hspace*{1.2em}Tobacco and smoking products (1) & SEGA & 2002-10 & - & 2002-10\textsuperscript{**} & - \\
\hspace*{1.2em}\hspace*{1.2em}Personal care (2) & SAG1 & 2021-07\textsuperscript{***} & 2021-02\textsuperscript{***} & 2021-03\textsuperscript{***} & 2021-02\textsuperscript{***} \\
\bottomrule
\end{tabular}
\begin{tablenotes}[flushleft]
\footnotesize
\item \emph{Note:} Estimated single break dates for each CPI component and for the set of its direct subcomponents. CUSUM refers to multivariate CUSUM-based break tests with an $L^2$ norm applied to the data directly. AR(1) intercept refers to sup LR common-break tests based on AR(1) models with intercept shifts. Asterisks indicate statistical significance of the corresponding break test: $^{*}$ $p\leq0.10$, $^{**}$ $p\leq0.05$, $^{***}$ $p\leq0.01$.
\end{tablenotes}
\end{threeparttable}
\end{table}
We start by testing for and dating breakpoints for each component. We do so using the following two approaches: Standard CUSUM tests on the raw data and tests based on the following autoregressive model allowing for a single intercept shift (the same model as was used in the simulations in Section \ref{Sec:MC_AR}):
\begin{equation}\label{eq:ar}
y_{it}
= \alpha_i 
+ \delta_i \,\mathbf{1}\{ t> k_i \}
+ \phi_i\, y_{it-1}
+ \varepsilon_{it},
\qquad  t = 2,\ldots,T.
\end{equation}
For this model the sup LR test by \cite{QuPerron2007} is applied for each series. Furthermore, (multivariate analogues of) the same tests are applied jointly to all direct subcomponents of the series of interest assuming a common break. Note that for components on level 2 this requires the level 3 subcomponents. The results can be found in Table \ref{tab:app_breaks}, giving the name of the series along with the number of direct subcomponents in the hierarchy and their BLS code. Indentation represents the tree level of each series. Estimated break dates are shown along with asterisks indicating statistical significance. Note that whenever there are less than two subcomponents the multivariate test is not available. We observe that mostly the CUSUM and AR-based tests deliver very similar break estimates with the latter often giving higher statistical significance. The break dates of the individual items and their direct descendants tend to be close to each other, although they also differ notably in several cases. Most significant break dates are around the Covid-19 outbreak 2020/21, but a several earlier breaks are also found.


\begin{table}[t]\centering
\begin{threeparttable}
\caption{Co-break tests for CPI subcomponents}\label{tab:app_cobreak}
\footnotesize
\setlength{\tabcolsep}{3pt}
\renewcommand{\arraystretch}{0.95}
\begin{tabular}{>{\raggedright\arraybackslash}p{0.34\linewidth} rrrr|rrrr}
\toprule
 & \multicolumn{4}{c}{CUSUM} & \multicolumn{4}{c}{AR(1) intercept} \\
\cmidrule(lr){2-5}\cmidrule(lr){6-9}
Component (\#subcomponents) & $CB_{P}^{(2)}$ & $CB_{R}^{(2)}$ & $CB_{R}^{(\infty)}$ & OP & $CB_{P,\mathrm{reg}}^{(2)}$ & $CB_{R,\mathrm{reg}}^{(2)}$ & $CB_{R,\mathrm{reg}}^{(\infty)}$ & OP \\
\midrule
All items (8) & 0.034 & 0.043 & 0.275 & 0.054 & 0.001 & 0.001 & 0.036 & 0.001 \\
\hspace*{1.2em}Food and beverages (2) & 0.037 & 0.033 & 0.165 & 0.894 & 0.004 & 0.004 & 0.002 & 0.740 \\
\hspace*{1.2em}\hspace*{1.2em}Food (2) & 0.536 & 0.758 & 0.764 & 1.000 & 0.221 & 0.214 & 0.353 & 1.000 \\
\hspace*{1.2em}\hspace*{1.2em}Alcoholic beverages (2) & 0.455 & 0.003 & 0.010 & 0.122 & 0.632 & 0.001 & 0.010 & 0.230 \\
\hspace*{1.2em}Housing (3) & 0.203 & 0.186 & 0.353 & 0.273 & 0.099 & 0.006 & 0.026 & 0.108 \\
\hspace*{1.2em}\hspace*{1.2em}Shelter (3) & 0.708 & 0.395 & 0.249 & 0.818 & 0.931 & 0.409 & 0.792 & 0.985 \\
\hspace*{1.2em}\hspace*{1.2em}Fuels and utilities (2) & 0.289 & 0.000 & 0.000 & 0.380 & 0.158 & 0.000 & 0.000 & 0.174 \\
\hspace*{1.2em}\hspace*{1.2em}Household furn. and oper. (6) & 0.277 & 0.329 & 0.234 & 0.099 & 0.691 & 0.282 & 0.423 & 0.139 \\
\hspace*{1.2em}Apparel (5) & 0.666 & 0.526 & 0.378 & 0.878 & 0.962 & 0.766 & 0.571 & 0.961 \\
\hspace*{1.2em}\hspace*{1.2em}Men's and boys' apparel (2) & 0.682 & 0.344 & 0.387 & 0.531 & 0.869 & 0.643 & 0.607 & 0.689 \\
\hspace*{1.2em}\hspace*{1.2em}Women's and girls' apparel (2) & 0.711 & 0.410 & 0.298 & 0.843 & 0.798 & 0.470 & 0.353 & 0.890 \\
\hspace*{1.2em}\hspace*{1.2em}Footwear (3) & 0.910 & 0.989 & 0.929 & 0.366 & 0.999 & 1.000 & 0.998 & 0.687 \\
\hspace*{1.2em}\hspace*{1.2em}Jewelry and watches (2) & 0.123 & 0.084 & 0.089 & 0.627 & 0.175 & 0.139 & 0.169 & 0.708 \\
\hspace*{1.2em}Transportation (2) & 0.727 & 0.846 & 0.742 & 0.908 & 0.708 & 0.742 & 0.822 & 0.947 \\
\hspace*{1.2em}\hspace*{1.2em}Private transportation (5) & 0.087 & 0.146 & 0.147 & 0.283 & 0.377 & 0.149 & 0.169 & 0.176 \\
\hspace*{1.2em}\hspace*{1.2em}Public transportation (2) & 0.932 & 0.857 & 0.764 & 0.806 & 0.833 & 0.950 & 0.966 & 0.829 \\
\hspace*{1.2em}Medical care (2) & 0.484 & 0.645 & 0.640 & 0.184 & 0.383 & 0.460 & 0.447 & 0.149 \\
\hspace*{1.2em}\hspace*{1.2em}Medical care services (2) & 0.690 & 0.707 & 0.567 & 0.920 & 0.732 & 0.761 & 0.653 & 0.943 \\
\hspace*{1.2em}Recreation (7) & 0.048 & 0.080 & 0.102 & 0.173 & 0.023 & 0.013 & 0.014 & 0.296 \\
\hspace*{1.2em}\hspace*{1.2em}Video and audio (4) & 0.013 & 0.021 & 0.048 & 0.014 & 0.000 & 0.001 & 0.001 & 0.001 \\
\hspace*{1.2em}\hspace*{1.2em}Pets, pet prod. and services (2) & 0.172 & 0.001 & 0.002 & 0.878 & 0.131 & 0.000 & 0.001 & 0.876 \\
\hspace*{1.2em}\hspace*{1.2em}Sporting goods (2) & 0.561 & 0.239 & 0.497 & 0.868 & 0.538 & 0.255 & 0.536 & 0.890 \\
\hspace*{1.2em}\hspace*{1.2em}Other recreational goods (3) & 0.673 & 0.606 & 0.389 & 0.585 & 0.718 & 0.868 & 0.783 & 0.562 \\
\hspace*{1.2em}\hspace*{1.2em}Other recreation services (3) & 0.773 & 0.128 & 0.356 & 0.786 & 0.784 & 0.139 & 0.390 & 0.756 \\
\hspace*{1.2em}Education and communication (2) & 0.195 & 0.005 & 0.002 & 0.146 & 0.148 & 0.005 & 0.002 & 0.131 \\
\hspace*{1.2em}\hspace*{1.2em}Education (2) & 0.235 & 0.002 & 0.012 & 0.035 & 0.296 & 0.003 & 0.012 & 0.057 \\
\hspace*{1.2em}\hspace*{1.2em}Communication (2) & 0.999 & 0.882 & 0.866 & 0.905 & 0.999 & 0.848 & 0.855 & 0.934 \\
\hspace*{1.2em}Other goods and services (2) & 0.079 & 0.000 & 0.001 & 0.013 & 0.059 & 0.000 & 0.001 & 0.029 \\
\hspace*{1.2em}\hspace*{1.2em}Personal care (2) & 0.279 & 0.103 & 0.063 & 0.148 & 0.234 & 0.136 & 0.084 & 0.105 \\
\bottomrule
\end{tabular}
\begin{tablenotes}[flushleft]
\footnotesize
\item \emph{Note:} P-values for co-break tests for subcomponents of the given CPI components. The CUSUM block reports tests applied to the data directly. The three AR(1) co-break statistics use equation-wise OLS residuals at the SUR-estimated common break date. Columns report p-values for the respective tests. 
\end{tablenotes}
\end{threeparttable}
\end{table}


Next, we consider testing whether these breaks are indeed co-breaks or whether we have mostly estimated dominant breaks that are not common to all components. In fact, the heterogeneity of the estimated break dates suggests that indeed breaks are not common for all components.
Table \ref{tab:app_cobreak} presents the results of the co-break tests for all subcomponents.\footnote{Note that this is only possible when at least two subcomponents exist.} P-values of our tests were computed based on 100.000 simulations of the limiting distribution. We applied the tests both directly based on the CUSUM common break estimates and using the AR(1) residuals accounting for its common breaks. Both the residual and projection tests are applied in both cases. We additionally applied the \cite{OP2018} test both to the raw data and the AR(1) model using 10.000 simulated values from its limiting distribution. The OP test rejects the null in only four cases, ``All Items'', ``Video and audio'', ``Education'', and ``Other goods and services'', whereas our CUSUM-based tests reject for a considerably larger number of components. This difference should be interpreted in light of the alternatives against which the tests are designed to have power. While the OP test primarily targets differences in break dates across equations, our CUSUM-based procedures are sensitive to a broader range of departures from the common-break specification. As demonstrated by the simulations in Section \ref{Sec:MC_VAR}, the OP test can have considerably lower power against some alternatives, while being preferable when breaks occur at different dates. Since our main objective is to assess the adequacy of common-break models as a specification for inflation dynamics, rather than exclusively testing the equality of break dates, we place greater emphasis on the results of our CUSUM-based tests. The more frequent rejections suggest that a single common break may provide an inadequate description of the joint dynamics of several inflation components.

\begin{figure}[!t]
    \centering
    \caption{AR-based residual co-break CUSUM process for ``All items'' subcomponents}
    \label{fig:CB_CUSUM}
    \includegraphics[width=0.9\textwidth]{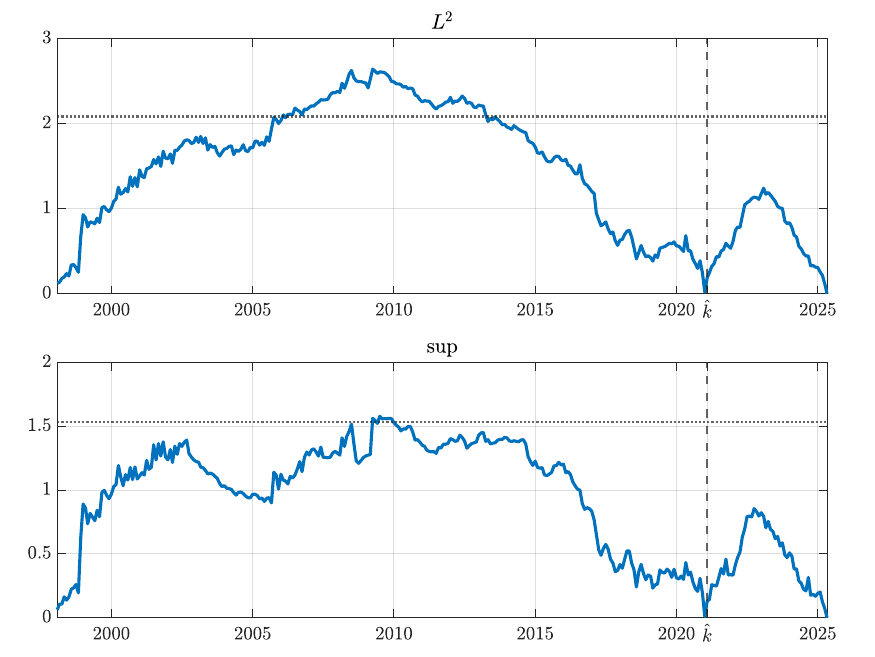}
\end{figure}

The results show that the direct and AR-based approaches basically give the same results with the exception of housing where only the latter approach lead to rejection. The residual-based tests reject more often and we see several components for which they reject, whereas the projection test does not. In total, co-breaks are clearly rejected in 11 cases based on the AR(1)-tests and there are some additional borderline rejections based on some statistics. Hence, we can conclude that over a third of the aggregates do not have cobreaking subcomponents with a single common break. Perhaps most importantly, co-breaks are rejected for the ``All Items'' subcomponents with 5 out of 6 statistics rejecting. This appears sensible as the estimated breaks for its subcomponents ``Medical care'', ``Education and communication'', and ``other goods and services'' are earlier than the estimated break of the other subcomponents, which break around the Covid-19 outbreak 2020/21. To illustrate this, consider the plots of the co-break CUSUM process in Figure \ref{fig:CB_CUSUM} based on the AR(1) residuals along with the critical values as the dotted horizontal line and common break estimate $\hat{k}$.\footnote{The plot looks very similar for the projection test.} The processes obtain their maximum just before 2010, likely driven by the distinct breaks of those components.
\FloatBarrier

\begin{sidewaystable}[!htbp]
\centering
\makebox[\linewidth][c]{%
\begin{minipage}{1.06\linewidth}
\centering
\begin{threeparttable}
\caption{Multiple co-break tests for CPI subcomponents}
\label{tab:app_cobreak_mult}
\footnotesize
\setlength{\tabcolsep}{2pt}
\renewcommand{\arraystretch}{1.10}

\begin{tabularx}{\linewidth}{@{}
  >{\hsize=1.2\hsize\linewidth=\hsize\raggedright\arraybackslash}X
  >{\hsize=0.9\hsize\linewidth=\hsize\raggedright\arraybackslash}X
  rrrr
  >{\hsize=0.9\hsize\linewidth=\hsize\raggedright\arraybackslash}X
  rrrr
  @{}}
\toprule
& \multicolumn{5}{c}{CUSUM}
& \multicolumn{5}{c}{AR(1) intercept} \\
\cmidrule(lr){2-6}\cmidrule(lr){7-11}
Component (\#subcomponents)
& Subcomponent breaks
& $CB_{P}^{(2)}$
& $CB_{R}^{(2)}$
& $CB_{R}^{(\infty)}$
& OP
& Subcomponent breaks
& $CB_{P,\mathrm{reg}}^{(2)}$
& $CB_{R,\mathrm{reg}}^{(2)}$
& $CB_{R,\mathrm{reg}}^{(\infty)}$
& OP \\
\midrule

All items (8)
& - & - & - & - & -
& 2008-08, 2012-10, 2021-03 & 0.138 & 0.113 & 0.076 & 0.815 \\

\hspace*{1.2em}Food and beverages (2)
& - & - & - & - & -
& 2003-08, 2009-01, 2020-01 & - & 0.040 & 0.061 & 0.741 \\

\hspace*{1.2em}\hspace*{1.2em}Food (2)
& - & - & - & - & -
& 2003-10, 2008-11, 2021-04 & - & 0.003 & 0.022 & 0.982 \\

\hspace*{1.2em}\hspace*{1.2em}Alcoholic beverages (2)
& - & - & - & - & -
& 2003-09, 2009-01, 2019-12 & - & 0.289 & 0.404 & 0.714 \\

\hspace*{1.2em}Housing (3)
& - & - & - & - & -
& 2008-08, 2012-09, 2021-03 & - & 0.002 & 0.006 & 0.906 \\

\hspace*{1.2em}\hspace*{1.2em}Shelter (3)
& - & - & - & - & -
& 2008-12, 2013-01, 2021-05 & - & 0.154 & 0.418 & 0.989 \\

\hspace*{2.4em}Fuels and utilities (2)
& 2003-03, 2012-09, 2021-06 & - & 0.068 & 0.051 & 0.690
& 2003-03, 2012-09 & - & 0.011 & 0.014 & 0.025 \\

\hspace*{2.4em}Private transportation (5)
& 2008-11, 2020-06 & 0.036 & 0.020 & 0.004 & 0.678
& 2004-06, 2012-02, 2020-06 & 0.006 & 0.003 & 0.002 & 0.666 \\

\hspace*{1.2em}Medical care (2)
& 2008-02, 2016-10 & - & 0.126 & 0.068 & 0.520
& 2008-02, 2016-10, 2021-03 & - & 0.738 & 0.705 & 0.878 \\

\hspace*{1.2em}\hspace*{1.2em}Medical care services (2)
& - & - & - & - & -
& 2010-10, 2016-09, 2021-01 & - & 0.760 & 0.640 & 0.994 \\

\hspace*{1.2em}Recreation (7)
& 2009-03, 2021-02 & 0.095 & 0.205 & 0.138 & 0.308
& 2003-11, 2009-03, 2021-02 & 0.069 & 0.220 & 0.406 & 0.706 \\

\hspace*{2.4em}Video and audio (4)
& 2001-09, 2006-05, 2013-11 & 0.249 & 0.005 & 0.019 & 0.488
& 2006-04, 2013-11 & 0.150 & 0.003 & 0.004 & 0.025 \\

\hspace*{2.4em}Pets, pet products and services (2)
& - & - & - & - & -
& 2005-04, 2009-05, 2021-05 & - & 0.041 & 0.097 & 0.972 \\

\hspace*{1.2em}\hspace*{1.2em}Other recreation services (3)
& - & - & - & - & -
& 2007-07, 2021-02 & 0.492 & 0.769 & 0.777 & 0.945 \\

\hspace*{1.2em}Education and communication (2)
& - & - & - & - & -
& 2009-09, 2015-10 & - & 0.059 & 0.044 & 0.256 \\

\hspace*{2.4em}Education (2)
& 2009-01, 2015-10 & - & 0.024 & 0.012 & 0.703
& 2002-05, 2009-01, 2015-10 & - & 0.040 & 0.040 & 0.838 \\

\hspace*{1.2em}Other goods and services (2)
& 2009-05, 2020-12 & - & 0.187 & 0.135 & 0.158
& 2009-05, 2021-03 & - & 0.250 & 0.176 & 0.115 \\

\hspace*{2.4em}Personal care (2)
& 2008-10, 2021-02 & - & 0.430 & 0.337 & 0.095
& - & - & - & - & - \\

\bottomrule
\end{tabularx}

\begin{tablenotes}[flushleft]
\footnotesize
\item \emph{Note:} A panel is included when at least two breaks are selected by either approach.
For each approach, dates and test results are shown only when at least two breaks are selected.
The reported break dates were obtained by sequential
testing at the 5\% significance level.
The three AR(1) co-break statistics use equation-wise OLS residuals
at the SUR-estimated common break dates.
The projection approach can only be applied when
\#subcomponents $>$ \#breaks.
\end{tablenotes}

\end{threeparttable}
\end{minipage}%
}
\end{sidewaystable}

The co-break tests were performed assuming a single common break. However, a rejection may also result from the presence of additional common breaks. Therefore, we additionally consider the situation of allowing for multiple breaks and testing for co-breaks based on this. For testing and dating multiple breaks we follow the sequential approach proposed in \cite{BaiPerron1998, BaiPerron2003} with significance level $\alpha=0.05$. A maximum of three breaks was allowed and the results can be found in Table \ref{tab:app_cobreak_mult}. The subsequent co-break tests treat the estimated number of breaks as given, and the asymptotic theory does not account for uncertainty arising from its estimation. 

For 18 out of the 29 sets of CPI subcomponents more than one break is found and more breaks are found using the AR(1) based break tests. This occurs for 8 panels with CUSUM dating and for 17 with AR(1) dating. Allowing for multiple breaks often leads to higher p-values, but there are still several rejections of co-breaking. Among multiple-break fits, at 5\% our tests reject for 3 of 8 CUSUM panels and 9 of 17 AR(1) panels. OP rejects only for ``Fuels and utilities'' and ``Video and Audio'' in the AR(1) model. There are, however, instances where allowing for multiple breaks leads to non-rejection of co-breaking. For example, the subcomponents of ``All Items'' multiple co-breaks are not rejected while single co-breaks had been rejected and the same can be observed for ``Recreation''. Nevertheless, co-breaking is still rejected for several CPI components, suggesting that allowing for additional common breaks does not always provide an adequate specification. The OP test again rejects less frequently, consistent with its lower power against more general alternatives observed in the simulations. Our results thus suggest that some inflation components exhibit more complex patterns of structural change that cannot be captured by a small number of common breaks. 

Overall, we find mixed evidence for co-breaking across CPI components. While allowing for multiple breaks strengthens the evidence for co-breaking in some cases, common-break specifications are still rejected for several groups. This suggests that models assuming a small number of common, discrete shifts may be too restrictive for describing inflation dynamics. Our application thus illustrates the usefulness of the proposed tests for assessing the adequacy of common-break models, beyond simply testing the equality of break dates.

\section{Conclusion}\label{Sec:Conc}
Testing for changepoints of the (conditional) mean in multivariate data typically assumes a common break in all components. The approach developed in this paper allows researchers to test this assumption against a broad range of alternatives. It is applicable to raw data or regression models with single or multiple breaks. The tests are easy to implement, computationally fast even in larger dimensions and inference can be done using tabulated critical values. We develop the underlying asymptotic theory and show that the tests perform well in finite samples. No single statistic we propose dominates the others and their ranking depends on the specific data generating process. We therefore recommend using all three statistics together. 

Our approach is an alternative to the test by \cite{OP2018}, which, however, mostly has power against the specific alternative of distinct break dates, whereas our CUSUM-type statistics also have good power against more general alternatives. It must, however, be noted that \cite{OP2018} allow testing for common breakpoints in all model parameters of multivariate regression, whereas our approach is limited to intercept shifts. Generalizing of our approach to this setting is beyond the scope of this paper and will be addressed in future research.  In terms of applications, the tests can be viewed as specification tests in multivariate regressions with common intercept shifts. Our application to disaggregated US inflation illustrates the usefulness of this specification-testing approach, as common-break models are rejected for several CPI groups even when allowing for multiple breaks.

Several avenues for future research can be thought of. First, testing for co-breaks of more general model parameters could be studied. Regression coefficients are the most interesting and relevant example, but testing for co-breaks in volatility and correlations would also be interesting, both methodologically and in terms of potential applications to financial time series. Second, one could think of developing a clustering algorithm based on proposed statistics that allows researchers to group series that are co-breaking. Third, extensions to high-dimensional changepoint problems could also be considered and these are likely to present interesting theoretical challenges.

\clearpage
\appendix
\setcounter{table}{0}

\renewcommand{\thetable}{A\arabic{table}}
\section{Critical values}\label{App:CVs}
Tables \ref{tab:CVL2} and \ref{tab:CVsup} show the 5\% critical values of the limiting distributions $\sup_{z\in[0,1]}\big\|B_{d,z_0}^*(z)\big\|_2$ and $\sup_{z\in[0,1]}
\big\|B_{d,z_0}^*(z)\big\|_\infty$ for the co-break tests based on the $L^2$ and $\sup$ norm, respectively. They are given for break fractions $z_0=0.1,\ldots,0.5$ and dimensions $d$ up to 100. The underlying Brownian motions were simulated over a grid of 1,000 values. For $d=1$ to $30$ the limiting process was simulated 1,000,000 times, whereas for $d>30$ we used 100,000 simulations. Note that the distribution is symmetrical around $z_0=0.5$ so for $z_0>0.5$ the values based on $1-z_0$ can be used. Critical values over a finer grid for $z_0$ in steps of $0.01$ were tabulated and are available from the authors upon request. 

\begin{table}
\centering
\caption{Simulated 5\% critical values from $\sup_{z\in[0,1]}\big\|B_{d,z_0}^*(z)\big\|_2$}
\label{tab:CVL2}
\begin{tabular}{lrrrrrrrrr}
\toprule
$d/z_0$ &   0.1 &  0.15 &   0.2 &  0.25 &   0.3 &  0.35 &   0.4 &  0.45 &   0.5 \\

\midrule
1   &  1.27 &  1.23 &  1.20 &  1.16 &  1.12 &  1.08 &  1.05 &  1.03 &  1.03 \\
2   &  1.48 &  1.44 &  1.40 &  1.35 &  1.31 &  1.26 &  1.22 &  1.19 &  1.18 \\
3   &  1.64 &  1.59 &  1.54 &  1.50 &  1.44 &  1.39 &  1.34 &  1.31 &  1.30 \\
4   &  1.77 &  1.72 &  1.67 &  1.61 &  1.55 &  1.50 &  1.45 &  1.41 &  1.39 \\
5   &  1.88 &  1.82 &  1.77 &  1.71 &  1.65 &  1.60 &  1.54 &  1.49 &  1.47 \\
6   &  1.98 &  1.92 &  1.86 &  1.81 &  1.74 &  1.68 &  1.62 &  1.57 &  1.55 \\
7   &  2.07 &  2.01 &  1.95 &  1.89 &  1.82 &  1.76 &  1.69 &  1.64 &  1.62 \\
8   &  2.16 &  2.10 &  2.03 &  1.97 &  1.90 &  1.83 &  1.76 &  1.70 &  1.68 \\
9   &  2.24 &  2.17 &  2.11 &  2.04 &  1.97 &  1.90 &  1.83 &  1.76 &  1.74 \\
10  &  2.31 &  2.25 &  2.18 &  2.11 &  2.04 &  1.96 &  1.89 &  1.82 &  1.80 \\
11  &  2.39 &  2.32 &  2.25 &  2.18 &  2.10 &  2.02 &  1.95 &  1.88 &  1.85 \\
12  &  2.45 &  2.38 &  2.31 &  2.24 &  2.16 &  2.08 &  2.00 &  1.93 &  1.90 \\
13  &  2.52 &  2.45 &  2.38 &  2.30 &  2.22 &  2.14 &  2.06 &  1.98 &  1.95 \\
14  &  2.58 &  2.51 &  2.43 &  2.36 &  2.27 &  2.19 &  2.11 &  2.03 &  2.00 \\
15  &  2.65 &  2.57 &  2.49 &  2.41 &  2.33 &  2.25 &  2.16 &  2.08 &  2.04 \\
16  &  2.70 &  2.63 &  2.55 &  2.47 &  2.38 &  2.30 &  2.20 &  2.12 &  2.09 \\
17  &  2.76 &  2.68 &  2.60 &  2.52 &  2.43 &  2.35 &  2.25 &  2.17 &  2.13 \\
18  &  2.82 &  2.74 &  2.65 &  2.57 &  2.48 &  2.39 &  2.30 &  2.21 &  2.17 \\
19  &  2.87 &  2.79 &  2.71 &  2.62 &  2.53 &  2.44 &  2.34 &  2.25 &  2.21 \\
20  &  2.93 &  2.84 &  2.76 &  2.67 &  2.58 &  2.48 &  2.39 &  2.29 &  2.25 \\
21  &  2.98 &  2.89 &  2.80 &  2.72 &  2.62 &  2.53 &  2.43 &  2.33 &  2.29 \\
22  &  3.03 &  2.94 &  2.85 &  2.76 &  2.66 &  2.57 &  2.47 &  2.37 &  2.33 \\
23  &  3.08 &  2.99 &  2.90 &  2.81 &  2.71 &  2.61 &  2.51 &  2.41 &  2.36 \\
24  &  3.12 &  3.03 &  2.94 &  2.85 &  2.75 &  2.65 &  2.55 &  2.45 &  2.40 \\
25  & 3.17 &  3.08 &  2.99 &  2.89 &  2.79 &  2.69 &  2.59 &  2.48 &  2.43 \\
26  & 3.22 &  3.13 &  3.03 &  2.94 &  2.83 &  2.73 &  2.62 &  2.52 &  2.47 \\
27  & 3.26 & 3.17 &  3.08 &  2.98 &  2.87 &  2.77 &  2.66 &  2.55 &  2.50 \\
28  & 3.31 & 3.21 &  3.12 &  3.02 &  2.91 &  2.81 &  2.70 &  2.59 &  2.54 \\
29  & 3.35 & 3.25 &  3.16 &  3.06 &  2.95 &  2.85 &  2.73 &  2.62 &  2.57 \\
30  & 3.39 & 3.30 & 3.20 &  3.10 &  2.99 &  2.88 &  2.77 &  2.65 &  2.60 \\
35  & 3.60 & 3.49 & 3.40 & 3.29 & 3.17 &  3.06 &  2.94 &  2.81 &  2.76 \\
40  & 3.79 & 3.68 & 3.57 & 3.46 & 3.34 & 3.22 &  3.09 &  2.96 &  2.89 \\
45  & 3.97 & 3.85 & 3.74 & 3.62 & 3.50 & 3.37 & 3.24 &  3.10 &  3.03 \\
50  & 4.14 & 4.02 & 3.90 & 3.78 & 3.65 & 3.51 & 3.38 & 3.23 &  3.16 \\
55  & 4.30 & 4.18 & 4.06 & 3.93 & 3.79 & 3.66 & 3.51 & 3.36 & 3.28 \\
60  & 4.46 & 4.33 & 4.20 & 4.07 & 3.92 & 3.78 & 3.63 & 3.48 & 3.39 \\
65  & 4.61 & 4.48 & 4.34 & 4.20 & 4.06 & 3.91 & 3.75 & 3.59 & 3.50 \\
70  & 4.75 & 4.61 & 4.48 & 4.33 & 4.19 & 4.04 & 3.88 & 3.71 & 3.61 \\
75  & 4.89 & 4.74 & 4.61 & 4.46 & 4.30 & 4.15 & 3.99 & 3.81 & 3.71 \\
80  & 5.02 & 4.87 & 4.73 & 4.58 & 4.42 & 4.26 & 4.10 & 3.92 & 3.81 \\
85  & 5.15 & 5.00 & 4.86 & 4.70 & 4.54 & 4.37 & 4.20 & 4.02 & 3.91 \\
90  & 5.27 & 5.12 & 4.97 & 4.81 & 4.65 & 4.48 & 4.30 & 4.12 & 4.00 \\
95  & 5.39 & 5.24 & 5.08 & 4.92 & 4.75 & 4.59 & 4.40 & 4.21 & 4.09 \\
100 & 5.51 & 5.35 & 5.20 & 5.03 & 4.86 & 4.68 & 4.50 & 4.30 & 4.18 \\
\bottomrule
\end{tabular}
\end{table}

\begin{table}
\centering
\caption{Simulated 5\% critical values from $\sup_{z\in[0,1]}\big\|B_{d,z_0}^*(z)\big\|_\infty$}
\label{tab:CVsup}
\begin{tabular}{lrrrrrrrrr}
\toprule
$d/z_0$ &  0.1 &  0.15 &  0.2 &  0.25 &  0.3 &  0.35 &  0.4 &  0.45 &  0.5 \\
\midrule
1   & 1.27 &  1.23 & 1.20 &  1.16 & 1.12 &  1.08 & 1.05 &  1.03 & 1.03 \\
2   & 1.38 &  1.34 & 1.30 &  1.26 & 1.22 &  1.18 & 1.14 &  1.11 & 1.11 \\
3   & 1.45 &  1.40 & 1.36 &  1.32 & 1.27 &  1.23 & 1.19 &  1.16 & 1.15 \\
4   & 1.49 &  1.45 & 1.40 &  1.36 & 1.31 &  1.26 & 1.22 &  1.19 & 1.18 \\
5   & 1.52 &  1.48 & 1.43 &  1.39 & 1.34 &  1.29 & 1.25 &  1.21 & 1.20 \\
6   & 1.55 &  1.50 & 1.46 &  1.41 & 1.36 &  1.31 & 1.27 &  1.23 & 1.22 \\
7   & 1.57 &  1.52 & 1.48 &  1.43 & 1.38 &  1.33 & 1.29 &  1.25 & 1.24 \\
8   & 1.59 &  1.54 & 1.50 &  1.45 & 1.40 &  1.35 & 1.30 &  1.26 & 1.25 \\
9   & 1.60 &  1.56 & 1.51 &  1.46 & 1.41 &  1.36 & 1.31 &  1.28 & 1.26 \\
10  & 1.62 &  1.57 & 1.53 &  1.48 & 1.43 &  1.37 & 1.32 &  1.29 & 1.27 \\
11  & 1.63 &  1.59 & 1.54 &  1.49 & 1.44 &  1.39 & 1.34 &  1.30 & 1.28 \\
12  & 1.64 &  1.60 & 1.55 &  1.50 & 1.45 &  1.39 & 1.34 &  1.30 & 1.29 \\
13  & 1.66 &  1.61 & 1.56 &  1.51 & 1.46 &  1.41 & 1.35 &  1.31 & 1.30 \\
14  & 1.67 &  1.62 & 1.57 &  1.52 & 1.47 &  1.41 & 1.36 &  1.32 & 1.30 \\
15  & 1.68 &  1.63 & 1.58 &  1.53 & 1.47 &  1.42 & 1.37 &  1.33 & 1.31 \\
16  & 1.68 &  1.63 & 1.59 &  1.54 & 1.48 &  1.43 & 1.38 &  1.33 & 1.32 \\
17  & 1.69 &  1.64 & 1.59 &  1.54 & 1.49 &  1.44 & 1.38 &  1.34 & 1.32 \\
18  & 1.70 &  1.65 & 1.60 &  1.55 & 1.50 &  1.44 & 1.39 &  1.34 & 1.33 \\
19  & 1.71 &  1.66 & 1.61 &  1.56 & 1.50 &  1.45 & 1.39 &  1.35 & 1.33 \\
20  & 1.71 &  1.66 & 1.61 &  1.56 & 1.51 &  1.45 & 1.40 &  1.35 & 1.34 \\
21  & 1.72 &  1.67 & 1.62 &  1.57 & 1.51 &  1.46 & 1.40 &  1.36 & 1.34 \\
22  & 1.73 &  1.68 & 1.63 &  1.57 & 1.52 &  1.46 & 1.41 &  1.36 & 1.35 \\
23  & 1.73 &  1.68 & 1.63 &  1.58 & 1.52 &  1.47 & 1.41 &  1.37 & 1.35 \\
24  & 1.74 &  1.69 & 1.64 &  1.58 & 1.53 &  1.47 & 1.42 &  1.37 & 1.35 \\
25  & 1.74 &  1.69 & 1.64 &  1.59 & 1.53 &  1.48 & 1.42 &  1.38 & 1.36 \\
26  & 1.75 &  1.70 & 1.65 &  1.59 & 1.54 &  1.48 & 1.43 &  1.38 & 1.36 \\
27  & 1.75 &  1.70 & 1.65 &  1.60 & 1.54 &  1.49 & 1.43 &  1.38 & 1.36 \\
28  & 1.76 &  1.71 & 1.65 &  1.60 & 1.55 &  1.49 & 1.43 &  1.39 & 1.37 \\
29  & 1.76 &  1.71 & 1.66 &  1.61 & 1.55 &  1.49 & 1.44 &  1.39 & 1.37 \\
30  & 1.76 &  1.71 & 1.66 &  1.61 & 1.55 &  1.50 & 1.44 &  1.39 & 1.37 \\
35  & 1.79 &  1.73 & 1.68 &  1.63 & 1.57 &  1.51 & 1.46 &  1.41 & 1.39 \\
40  & 1.80 &  1.75 & 1.70 &  1.64 & 1.58 &  1.53 & 1.47 &  1.42 & 1.40 \\
45  & 1.82 &  1.76 & 1.71 &  1.65 & 1.60 &  1.54 & 1.48 &  1.43 & 1.41 \\
50  & 1.83 &  1.78 & 1.72 &  1.67 & 1.61 &  1.55 & 1.49 &  1.44 & 1.42 \\
55  & 1.84 &  1.79 & 1.74 &  1.68 & 1.62 &  1.56 & 1.50 &  1.45 & 1.43 \\
60  & 1.85 &  1.80 & 1.74 &  1.69 & 1.63 &  1.57 & 1.51 &  1.46 & 1.44 \\
65  & 1.86 &  1.81 & 1.75 &  1.70 & 1.64 &  1.58 & 1.52 &  1.46 & 1.44 \\
70  & 1.87 &  1.81 & 1.76 &  1.70 & 1.64 &  1.59 & 1.53 &  1.47 & 1.45 \\
75  & 1.88 &  1.82 & 1.77 &  1.71 & 1.65 &  1.59 & 1.53 &  1.48 & 1.45 \\
80  & 1.88 &  1.83 & 1.78 &  1.72 & 1.66 &  1.60 & 1.54 &  1.48 & 1.46 \\
85  & 1.89 &  1.84 & 1.79 &  1.72 & 1.67 &  1.60 & 1.54 &  1.49 & 1.46 \\
90  & 1.90 &  1.84 & 1.79 &  1.73 & 1.67 &  1.61 & 1.55 &  1.49 & 1.47 \\
95  & 1.91 &  1.85 & 1.79 &  1.74 & 1.68 &  1.61 & 1.55 &  1.50 & 1.47 \\
100 & 1.91 &  1.86 & 1.80 &  1.74 & 1.68 &  1.62 & 1.56 &  1.50 & 1.48 \\
\bottomrule
\end{tabular}
\end{table}

\newpage
\section{Proof of Theorem \ref{thm:reg_fclt}}
\label{app:regression_revised}

We first collect some general probability results and then establish
bounds for candidate break dates in a fixed neighborhood of \(\boldsymbol k_0\).
These bounds allow us to replace the residual partial-sum process by the
partial-sum process of errors demeaned at the true break dates.

\newtheorem{regprooflemma}{Lemma}[section]

\subsection{Auxiliary results}\label{sec:auxiliary}

For a random vector \(Z\), write
\(\|Z\|_{L_p}=[E(\|Z\|_2^p)]^{1/p}\), where \(p\geq1\).
Given an increasing filtration \((\mathcal F_t)_{t\in\mathbb Z}\),
\((\eta_t,\mathcal F_t)_{t\in\mathbb Z}\) is an \(L_p\)-mixingale
if there exist nonnegative constants \(c_t\) and \(\zeta_h\), with
\(\zeta_h\to0\), such that
\begin{equation}\label{eq:mixingale}
\|E(\eta_t\mid\mathcal F_{t-h})\|_{L_p}\leq c_t\zeta_h,
\qquad
\|\eta_t-E(\eta_t\mid\mathcal F_{t+h})\|_{L_p}
\leq c_t\zeta_{h+1}
\end{equation}
for all \(t\in\mathbb Z\) and \(h\geq0\)
\citep[see][Definition~17.1]{davidson2021}.
If \(\eta_t\) is \(\mathcal F_t\)-measurable, then it is also
\(\mathcal F_{t+h}\)-measurable for \(h\geq0\), and hence
\(E(\eta_t\mid\mathcal F_{t+h})=\eta_t\) almost surely.
The second inequality is then automatic.

For a process \((u_t)_{t\in\mathbb Z}\), let
\(\mathcal F_a^b=\sigma(u_t:a\leq t\leq b)\), where
\(a=-\infty\) and \(b=\infty\) are also permitted.
Its strong mixing coefficients are
\[
\alpha(h)=\sup_{s\in\mathbb Z}
\sup_{\substack{A\in\mathcal F_{-\infty}^s\\
B\in\mathcal F_{s+h}^{\infty}}}
\big|P(A\cap B)-P(A)P(B)\big|.
\]
The process is \(\alpha\)-mixing if \(\alpha(h)\to0\), and is of
size \(-\varphi_0\) if \(\alpha(h)=O(h^{-\varphi})\) for some
\(\varphi>\varphi_0\).

We use the following H\'ajek--R\'enyi inequality.

\begin{lemma}[{\citealt[Lemma~A.6]{BaiPerron1998}}]\label{lem:BaiPerronHR}
Let \((\eta_t,\mathcal F_t)_{t\in\mathbb Z}\) be an
\(L_2\)-mixingale satisfying \eqref{eq:mixingale}, with
\(\sup_t c_t<\infty\) and
\(\sum_{h=1}^{\infty}h^{1+\kappa}\zeta_h<\infty\) for some
\(\kappa>0\). There exists \(L<\infty\) such that, for every
integer \(m\geq1\) and \(\lambda>0\),
\[
P\bigg(\sup_{k\geq m}\frac1k
\bigg\|\sum_{t=1}^k\eta_t\bigg\|_2\geq\lambda\bigg)
\leq\frac{L}{\lambda^2m}.
\]
\end{lemma}

\begin{lemma}\label{lem:mixingHR}
Let \((u_t)_{t\in\mathbb Z}\) be a centered vector process with
\(\sup_t E(\|u_t\|_2^r)<\infty\) for some \(r>2\), and suppose
it is \(\alpha\)-mixing of size \(-4r/(r-2)\). The inequality in
Lemma \ref{lem:BaiPerronHR} holds for both
\(\eta_t=u_{s+t}\) and \(\eta_t=u_{s-t+1}\), with a constant
\(L\) independent of \(s\in\mathbb Z\). In particular,
\begin{equation}\label{eq:aux_maximal}
\max_{0\leq n\leq T}
\bigg\|\sum_{t=1}^n u_t\bigg\|_2=O_P(\sqrt T).
\end{equation}
\end{lemma}

\begin{proof}
For either choice of \(\eta_t\), let
\(\mathcal F_t=\sigma(\eta_j:j\leq t)\).
Since \(\eta_t\) is \(\mathcal F_t\)-measurable, the second
inequality in \eqref{eq:mixingale} holds with zero on the left.
Time shifts and time reversal preserve the uniform moment bound and
do not increase the mixing coefficients. Theorem 15.2 of
\cite{davidson2021}, applied coordinatewise with \(p=2\), gives
\(\|E(\eta_t\mid\mathcal F_{t-h})\|_{L_2}
\leq C\alpha(h)^{(r-2)/(2r)}\).
Thus \((\eta_t,\mathcal F_t)\) is an \(L_2\)-mixingale with
\(c_t=1\) and
\(\zeta_h=C\alpha(h)^{(r-2)/(2r)}\) for \(h\geq1\), and
\(\zeta_0=\sup_{t\in\mathbb Z}\|u_t\|_{L_2}<\infty\). Choose
\(\varphi>4r/(r-2)\) such that \(\alpha(h)=O(h^{-\varphi})\),
and then \(0<\kappa<\varphi(r-2)/(2r)-2\). We obtain
\[
\sum_{h=1}^{\infty}h^{1+\kappa}\zeta_h
\leq C\sum_{h=1}^{\infty}
h^{1+\kappa-\varphi(r-2)/(2r)}<\infty.
\]
Lemma \ref{lem:BaiPerronHR} proves both inequalities, uniformly in
\(s\).

For \eqref{eq:aux_maximal}, put
\(S_n=\sum_{t=1}^n u_t\),
\(R_n=\sum_{t=T-n+1}^T u_t\), and \(m=\lceil T/2\rceil\).
The forward inequality with \(\lambda=a/\sqrt T\) gives
\[
P\bigg(\max_{m\leq n\leq T}\|S_n\|_2>a\sqrt T\bigg)
\leq\frac{LT}{a^2m}\leq\frac{2L}{a^2},
\]
and the reverse inequality gives the same bound for \(R_n\).
Consequently,
\[
\max_{m\leq n\leq T}\|S_n\|_2=O_P(\sqrt T),
\qquad
\max_{m\leq k\leq T}\|R_k\|_2=O_P(\sqrt T).
\]
We distinguish two cases. For \(m\leq n\leq T\), the required
bound follows directly from the forward inequality. In particular,
\(\|S_T\|_2=O_P(\sqrt T)\).
For \(0\leq n<m\), write
\(S_n=S_T-R_{T-n}\). Since \(T-n\geq m\), the remaining tail
is covered by the reverse inequality. Hence
\[
\max_{0\leq n<m}\|S_n\|_2
\leq\|S_T\|_2+\max_{0\leq n<m}\|R_{T-n}\|_2
\leq\|S_T\|_2+\max_{m\leq k\leq T}\|R_k\|_2
=O_P(\sqrt T).
\]
The maximum over each range is therefore \(O_P(\sqrt T)\).
Taking the larger of these two maxima proves \eqref{eq:aux_maximal}.
\end{proof}

\begin{lemma}[{\citealt[Theorem~7.30]{white2001}}]\label{lem:FCLT}
Let \((u_t)_{t\in\mathbb Z}\) be a centered vector process.
Suppose that \(\sup_t E(\|u_t\|_2^r)<\infty\) for some \(r>2\)
and that the process is \(\alpha\)-mixing of size \(-r/(r-2)\). If
\(\Omega=\lim_{T\to\infty}\operatorname{Var}
(T^{-1/2}\sum_{t=1}^T u_t)\)
exists and is positive definite, then
\[
\frac1{\sqrt T}\sum_{t=1}^{\lfloor Tz\rfloor}u_t
\Rightarrow\Omega^{1/2}W_d(z),\qquad z\in[0,1],
\]
where \(d\) is the dimension of \(u_t\) and \(W_d\) is standard
\(d\)-variate Brownian motion.
\end{lemma}

\subsection{Bounds near the true break dates}

For a candidate date vector \(\boldsymbol k\in\mathcal K_T\), set
\(k_0=0\), \(k_{m+1}=T\), and let
\(I_j(\boldsymbol k)=\{k_{j-1}+1,\ldots,k_j\}\) and
\(n_j(\boldsymbol k)=k_j-k_{j-1}\), for \(j=1,\ldots,m+1\).
For a vector- or matrix-valued sequence \(A_t\), write
\[
\bar A_j(\boldsymbol k)=\frac1{n_j(\boldsymbol k)}
\sum_{t\in I_j(\boldsymbol k)}A_t,
\qquad
\dot A_t(\boldsymbol k)=A_t-\bar A_j(\boldsymbol k),
\quad t\in I_j(\boldsymbol k).
\]
We refer to subtracting the respective segment mean as segment demeaning
and call \(\dot A_t(\boldsymbol k)\) the segment-demeaned observations.
Throughout this subsection, the observations follow
\eqref{eq:regmodel},
\(m_t=c+\sum_{j=1}^m\mathbf 1\{t>k_{0,j}\}\Delta_j\), and
\[
\mathcal K_M
=\big\{\boldsymbol k\in\mathcal K_T:
\max_{1\leq j\leq m}|k_j-k_{0,j}|\leq M\big\}
\]
for a fixed positive integer \(M\).

For fixed \(\boldsymbol k\), the normal equations are
\[
\sum_{t=1}^T\widehat\varepsilon_t(\boldsymbol k)=0,
\qquad
\sum_{t=k_j+1}^T\widehat\varepsilon_t(\boldsymbol k)=0
\quad(j=1,\ldots,m),
\qquad
\sum_{t=1}^T X_t'\widehat\varepsilon_t(\boldsymbol k)=0.
\]
This implies zero mean residuals in each segment.
Thus the fitted intercept in segment \(j\) satisfies
\(\widehat c(\boldsymbol k)+\sum_{h=1}^{j-1}\widehat\Delta_h(\boldsymbol k)
=\bar Y_j(\boldsymbol k)-\bar X_j(\boldsymbol k)\widehat\theta(\boldsymbol k)\).
Taking differences of adjacent
fitted intercepts yields, for \(j=1,\ldots,m\),
\begin{equation}\label{eq:regrev_mean_identities}
\widehat\Delta_j(\boldsymbol k)
=\bar Y_{j+1}(\boldsymbol k)-\bar Y_j(\boldsymbol k)
-(\bar X_{j+1}(\boldsymbol k)-\bar X_j(\boldsymbol k))
\widehat\theta(\boldsymbol k).
\end{equation}
Substituting the fitted intercepts into the residuals gives
\(\widehat\varepsilon_t(\boldsymbol k)
=\dot Y_t(\boldsymbol k)-\dot X_t(\boldsymbol k)
\widehat\theta(\boldsymbol k)\).
Since demeaning the model gives
\(\dot Y_t(\boldsymbol k)=\dot m_t(\boldsymbol k)
+\dot X_t(\boldsymbol k)\theta+\dot\varepsilon_t(\boldsymbol k)\),
we obtain
\begin{equation}\label{eq:regrev_residual_identity}
\widehat\varepsilon_t(\boldsymbol k)
=\dot\varepsilon_t(\boldsymbol k)+\dot m_t(\boldsymbol k)
-\dot X_t(\boldsymbol k)(\widehat\theta(\boldsymbol k)-\theta).
\end{equation}

For \(p>0\), the fact that
\(\sum_{t\in I_j(\boldsymbol k)}\widehat\varepsilon_t(\boldsymbol k)=0\)
for \(j=1,\ldots,m+1\) allows us to write the slope normal equation as
\(\sum_{t=1}^T\dot X_t(\boldsymbol k)'
\widehat\varepsilon_t(\boldsymbol k)=0\).
Substituting \eqref{eq:regrev_residual_identity} and rearranging gives
\[
\bigg(\sum_{t=1}^T\dot X_t(\boldsymbol k)'\dot X_t(\boldsymbol k)\bigg)
(\widehat\theta(\boldsymbol k)-\theta)
=\sum_{t=1}^T\dot X_t(\boldsymbol k)'
(\dot\varepsilon_t(\boldsymbol k)+\dot m_t(\boldsymbol k)).
\]
Using \(\sum_{t\in I_j(\boldsymbol k)}\dot X_t(\boldsymbol k)=0\)
and premultiplying by
\((\sum_{t=1}^T\dot X_t(\boldsymbol k)'
\dot X_t(\boldsymbol k))^{-1}\) gives
\begin{equation}\label{eq:regrev_slope_identity}
\widehat\theta(\boldsymbol k)-\theta
=\bigg(\sum_{t=1}^T\dot X_t(\boldsymbol k)'\dot X_t(\boldsymbol k)\bigg)^{-1}
\sum_{t=1}^T\dot X_t(\boldsymbol k)'
(\varepsilon_t+\dot m_t(\boldsymbol k)).
\end{equation}

\begin{regprooflemma}\label{lem:regrev_B}
Suppose Assumption \ref{ass:regression} holds. Let
\(A_t=X_t\) or \(A_t=\varepsilon_t\). The norm is Frobenius for
\(A_t=X_t\) and Euclidean for \(A_t=\varepsilon_t\).
For every fixed \(M\),
\begin{enumerate}
\renewcommand{\labelenumi}{(\alph{enumi})}
\renewcommand{\theenumi}{\alph{enumi}}
\item\label{part:regrev_mean_stability}
\(
\max_{\boldsymbol k\in\mathcal K_M}\max_{1\leq j\leq m+1}
\|\bar A_j(\boldsymbol k)-\bar A_j(\boldsymbol k_0)\|
=O_P(T^{-1}).
\)
\item\label{part:regrev_demeaning_bounds}
\(
\max_{\boldsymbol k\in\mathcal K_M}\sum_{t=1}^T
[\|\dot A_t(\boldsymbol k)-\dot A_t(\boldsymbol k_0)\|
+\|\dot A_t(\boldsymbol k)-\dot A_t(\boldsymbol k_0)\|^2]
=O_P(1).
\)
\item\label{part:regrev_mismatch_bounds}
\(
\max_{\boldsymbol k\in\mathcal K_M}\sum_{t=1}^T\|\dot m_t(\boldsymbol k)\|_2=O(1).
\)
\end{enumerate}
\end{regprooflemma}

\begin{proof}
We first establish some preliminary bounds.
Lemma \ref{lem:mixingHR}, applied to \(\varepsilon_t\) and
\(\operatorname{vec}(U_t)\), gives
\begin{equation}\label{eq:regrev_maximal_bounds}
\max_{n\leq T}\bigg\|\sum_{t=1}^n\varepsilon_t\bigg\|_2
=O_P(\sqrt T),\qquad
\max_{n\leq T}\bigg\|\sum_{t=1}^n U_t\bigg\|_F
=O_P(\sqrt T).
\end{equation}
Since \(n_j(\boldsymbol k_0)/T\to\lambda_j>0\),
\eqref{eq:regrev_maximal_bounds} and
Assumption \ref{ass:regression}(a) give, for \(j=1,\ldots,m+1\),
\begin{equation}\label{eq:regrev_true_segment_bounds}
\bar U_j(\boldsymbol k_0)=O_P(T^{-1/2}),\qquad
\bar\varepsilon_j(\boldsymbol k_0)=O_P(T^{-1/2}),\qquad
\bar X_j(\boldsymbol k_0)=O_P(1).
\end{equation}
Assumption \ref{ass:regression}(a),(b) also gives
\(\sup_t E(\|X_t\|_F^r)<\infty\) and
\(\sup_t E(\|\varepsilon_t\|_2^r)<\infty\).
Let \(N_M=\{t\in\{1,\ldots,T\}:\min_{1\leq j\leq m}
|t-k_{0,j}|\leq M\}\). Since \(|N_M|\leq m(2M+1)\),
for every fixed \(M\),
\begin{equation}\label{eq:regrev_neighborhood_bounds}
\max_{t\in N_M}\|X_t\|_F=O_P(1),
\qquad
\max_{t\in N_M}\|\varepsilon_t\|_2=O_P(1).
\end{equation}

We now prove part (\ref{part:regrev_mean_stability}).
For a segment \(j\), let
\(E_j^+=I_j(\boldsymbol k)\setminus I_j(\boldsymbol k_0)\) and
\(E_j^-=I_j(\boldsymbol k_0)\setminus I_j(\boldsymbol k)\)
be the sets of indices entering and leaving segment \(j\), respectively,
when replacing \(\boldsymbol k_0\) by \(\boldsymbol k\).
Adding and subtracting the corresponding observations gives
\[
n_j(\boldsymbol k)[\bar A_j(\boldsymbol k)-\bar A_j(\boldsymbol k_0)]
=\sum_{t\in E_j^+}[A_t-\bar A_j(\boldsymbol k_0)]
-\sum_{t\in E_j^-}[A_t-\bar A_j(\boldsymbol k_0)].
\]
For \(\boldsymbol k\in\mathcal K_M\), the two sums contain at most
\(2M\) observations in total, all in \(N_M\), and
\(n_j(\boldsymbol k)\geq n_j(\boldsymbol k_0)-2M\).
Hence \eqref{eq:regrev_true_segment_bounds} and
\eqref{eq:regrev_neighborhood_bounds} imply
\[
\max_{\boldsymbol k\in\mathcal K_M}
\|\bar A_j(\boldsymbol k)-\bar A_j(\boldsymbol k_0)\|
\leq\frac{2M}{n_j(\boldsymbol k_0)-2M}
\bigg(\max_{t\in N_M}\|A_t\|+\|\bar A_j(\boldsymbol k_0)\|\bigg)
=O_P(T^{-1}).
\]
Since \(m\) is fixed, this proves part
(\ref{part:regrev_mean_stability}). Together with
\eqref{eq:regrev_true_segment_bounds}, this also gives
\begin{equation}\label{eq:regrev_segment_bounds}
\max_{\boldsymbol k\in\mathcal K_M}\|\bar X_j(\boldsymbol k)\|_F=O_P(1),\qquad
\max_{\boldsymbol k\in\mathcal K_M}\|\bar\varepsilon_j(\boldsymbol k)\|_2
=O_P(T^{-1/2}),\qquad j=1,\ldots,m+1.
\end{equation}

We next prove part (\ref{part:regrev_demeaning_bounds}).
For any \(\boldsymbol k\in\mathcal K_M\), let \(B_{\boldsymbol k}\)
denote the set of indices assigned to different segments under
\(\boldsymbol k\) and \(\boldsymbol k_0\).
Their number is at most \(\sum_{j=1}^m|k_j-k_{0,j}|\leq mM\).
For \(t\notin B_{\boldsymbol k}\), the observation belongs to the same
segment \(j\) under both partitions, so
\(\dot A_t(\boldsymbol k)-\dot A_t(\boldsymbol k_0)=\bar A_j(\boldsymbol k_0)-\bar A_j(\boldsymbol k)\).
Part (\ref{part:regrev_mean_stability}) therefore gives
\(\max_{\boldsymbol k\in\mathcal K_M,\ 1\leq t\leq T,\ t\notin B_{\boldsymbol k}}
\|\dot A_t(\boldsymbol k)-\dot A_t(\boldsymbol k_0)\|
=O_P(T^{-1})\).
For \(t\in B_{\boldsymbol k}\), the difference instead involves the means of
different segments, both of which are \(O_P(1)\) by \eqref{eq:regrev_segment_bounds}.
Together with the preceding bound, this gives
\[
\max_{\boldsymbol k\in\mathcal K_M}\max_{1\leq t\leq T}
\|\dot A_t(\boldsymbol k)-\dot A_t(\boldsymbol k_0)\|
=O_P(1).
\]
Since \(|B_{\boldsymbol k}|\leq mM\), summing gives
\begin{align*}
\max_{\boldsymbol k\in\mathcal K_M}\sum_{t=1}^T\|\dot A_t(\boldsymbol k)-\dot A_t(\boldsymbol k_0)\|
&\leq T\,O_P(T^{-1})+mM\,O_P(1)=O_P(1),\\
\max_{\boldsymbol k\in\mathcal K_M}\sum_{t=1}^T\|\dot A_t(\boldsymbol k)-\dot A_t(\boldsymbol k_0)\|^2
&\leq T\,O_P(T^{-2})+mM\,O_P(1)=O_P(1).
\end{align*}
This proves part (\ref{part:regrev_demeaning_bounds}).

It remains to prove part (\ref{part:regrev_mismatch_bounds}).
For the candidate break dates \(\boldsymbol k\), define
\[
m_t^{(\boldsymbol k)}=c+\sum_{j=1}^m\mathbf 1\{t>k_j\}\Delta_j.
\]
Here \(m_t^{(\boldsymbol k)}\) uses the candidate break dates, whereas
\(\dot m_t(\boldsymbol k)\) is the true sequence \(m_t\) demeaned
within the candidate segments. Set
\(a_t(\boldsymbol k)=m_t-m_t^{(\boldsymbol k)}\).
Since \(m_t^{(\boldsymbol k)}\) is constant within each candidate segment,
for \(t\in I_j(\boldsymbol k)\),
\[
\dot m_t(\boldsymbol k)
=m_t-\bar m_j(\boldsymbol k)
=[a_t(\boldsymbol k)+m_t^{(\boldsymbol k)}]
-[\bar a_j(\boldsymbol k)+m_t^{(\boldsymbol k)}]
=a_t(\boldsymbol k)-\bar a_j(\boldsymbol k).
\]
The triangle inequality and
\(n_j(\boldsymbol k)\|\bar a_j(\boldsymbol k)\|_2
\leq\sum_{t\in I_j(\boldsymbol k)}\|a_t(\boldsymbol k)\|_2\)
give
\begin{equation}\label{eq:regrev_mismatch_sum}
\sum_{t=1}^T\|\dot m_t(\boldsymbol k)\|_2
\leq2\sum_{t=1}^T\|a_t(\boldsymbol k)\|_2
\leq2\sum_{j=1}^m\|\Delta_j\|_2\,|k_j-k_{0,j}|.
\end{equation}
The last inequality follows because the indicators
\(\mathbf 1\{t>k_j\}\) and \(\mathbf 1\{t>k_{0,j}\}\)
differ at exactly \(|k_j-k_{0,j}|\) observations.
The right-hand side is bounded by
\(2M\sum_{j=1}^m\|\Delta_j\|_2\) on \(\mathcal K_M\), proving
part (\ref{part:regrev_mismatch_bounds}).
\end{proof}

\begin{regprooflemma}
\label{lem:regrev_C}
Suppose Assumption \ref{ass:regression} holds. Define the candidate
residual process and the partial-sum process of errors demeaned at the
true break dates by
\(\widehat{\mathbb U}_T(z;\boldsymbol k)
=\frac1{\sqrt T}\sum_{t=1}^{\lfloor Tz\rfloor}
\widehat\varepsilon_t(\boldsymbol k)\) and
\(\mathbb V_T(z)
=\frac1{\sqrt T}\sum_{t=1}^{\lfloor Tz\rfloor}
\dot\varepsilon_t(\boldsymbol k_0)\).
Also define
\(H_T(\boldsymbol k)=\frac1T\sum_{t=1}^T\dot X_t(\boldsymbol k)'\dot X_t(\boldsymbol k)\) and
\(Q_X=\sum_{j=1}^{m+1}\lambda_j Q_{U,j}\). For every fixed \(M\),
\begin{enumerate}
\renewcommand{\labelenumi}{(\alph{enumi})}
\renewcommand{\theenumi}{\alph{enumi}}
\item\label{part:regrev_design_bounds}
\(
\max_{\boldsymbol k\in\mathcal K_M}\|H_T(\boldsymbol k)-Q_X\|_F=o_P(1).
\)
\item\label{part:regrev_slope_bounds}
\(
\max_{\boldsymbol k\in\mathcal K_M}\|\widehat\theta(\boldsymbol k)-\theta\|_2
=O_P(T^{-1/2}).
\)
\item\label{part:regrev_uniform_process}
\(
\max_{\boldsymbol k\in\mathcal K_M}\sup_{z\in[0,1]}
\|\widehat{\mathbb U}_T(z;\boldsymbol k)-\mathbb V_T(z)\|_2
=o_P(1).
\)
\item\label{part:regrev_uniform_delta}
\(
\max_{\boldsymbol k\in\mathcal K_M}\|\widehat D(\boldsymbol k)-D\|_F
=o_P(1).
\)
\end{enumerate}
\end{regprooflemma}

\begin{proof}
Parts (\ref{part:regrev_design_bounds}) and
(\ref{part:regrev_slope_bounds}) hold trivially for \(p=0\).
For \(p>0\), we first prove part (\ref{part:regrev_design_bounds}).
At the true break dates, Assumption \ref{ass:regression}(a) gives
\(\dot X_t(\boldsymbol k_0)=\dot U_t(\boldsymbol k_0)
+\dot r_{t,T}(\boldsymbol k_0)\).
The bound in Assumption \ref{ass:regression}(a) implies
\begin{equation}\label{eq:regrev_transition_bounds}
\sum_{t=1}^T\|\dot r_{t,T}(\boldsymbol k_0)\|_F
\leq2\sum_{t=1}^T\|r_{t,T}\|_F=O(1),
\qquad \sum_{t=1}^T\|\dot r_{t,T}(\boldsymbol k_0)\|_F^2=O(1).
\end{equation}
By Assumption \ref{ass:regression}(b) and segment demeaning,
$
\sum_{t=1}^T\|\dot U_t(\boldsymbol k_0)\|_F^2
\leq\sum_{t=1}^T\|U_t\|_F^2=O_P(T)
$.
Substituting \(\dot X_t(\boldsymbol k_0)=\dot U_t(\boldsymbol k_0)
+\dot r_{t,T}(\boldsymbol k_0)\) into \(H_T(\boldsymbol k_0)\)
and applying Cauchy--Schwarz gives
\begin{align*}
\bigg\|H_T(\boldsymbol k_0)-\frac1T\sum_{t=1}^T\dot U_t(\boldsymbol k_0)'\dot U_t(\boldsymbol k_0)\bigg\|_F
&\leq\frac2T
\bigg(\sum_{t=1}^T\|\dot U_t(\boldsymbol k_0)\|_F^2\bigg)^{1/2}
\bigg(\sum_{t=1}^T\|\dot r_{t,T}(\boldsymbol k_0)\|_F^2\bigg)^{1/2}\\
&\quad+\frac1T\sum_{t=1}^T\|\dot r_{t,T}(\boldsymbol k_0)\|_F^2
=O_P(T^{-1/2}).
\end{align*}
The exact demeaning identity is
\[
\frac1T\sum_{t=1}^T\dot U_t(\boldsymbol k_0)'\dot U_t(\boldsymbol k_0)
=\frac1T\sum_{t=1}^T U_t'U_t
-\sum_{j=1}^{m+1}\frac{n_j(\boldsymbol k_0)}T
\bar U_j(\boldsymbol k_0)'\bar U_j(\boldsymbol k_0).
\]
The second term is \(O_P(T^{-1})\) by
\eqref{eq:regrev_true_segment_bounds}. Assumption
\ref{ass:regression}(c) and
\(n_j(\boldsymbol k_0)/T\to\lambda_j\) give
\[
\frac1T\sum_{t=1}^T U_t'U_t
=\sum_{j=1}^{m+1}\frac{n_j(\boldsymbol k_0)}T
\bigg(\frac1{n_j(\boldsymbol k_0)}
\sum_{t\in I_j(\boldsymbol k_0)}U_t'U_t\bigg)
\overset{p}{\longrightarrow}\sum_{j=1}^{m+1}\lambda_j Q_{U,j}=Q_X.
\]
Hence \(H_T(\boldsymbol k_0)\overset{p}{\longrightarrow}Q_X\).

We extend this convergence to \(\boldsymbol k\in\mathcal K_M\).
With \(C_t(\boldsymbol k)=\dot X_t(\boldsymbol k)-\dot X_t(\boldsymbol k_0)\),
\begin{align*}
\|H_T(\boldsymbol k)-H_T(\boldsymbol k_0)\|_F
\leq\frac2T
\bigg(\sum_{t=1}^T\|\dot X_t(\boldsymbol k_0)\|_F^2\bigg)^{1/2}
\bigg(\sum_{t=1}^T\|C_t(\boldsymbol k)\|_F^2\bigg)^{1/2}+\frac1T\sum_{t=1}^T\|C_t(\boldsymbol k)\|_F^2.
\end{align*}
Here \(\sum_{t=1}^T\|\dot X_t(\boldsymbol k_0)\|_F^2=O_P(T)\), and
Lemma \ref{lem:regrev_B}(\ref{part:regrev_demeaning_bounds}) gives
\(\max_{\boldsymbol k\in\mathcal K_M}\sum_{t=1}^T\|C_t(\boldsymbol k)\|_F^2=O_P(1)\).
The bound is therefore uniformly \(O_P(T^{-1/2})=o_P(1)\),
proving part (\ref{part:regrev_design_bounds}).

For part (\ref{part:regrev_slope_bounds}),
\eqref{eq:regrev_slope_identity} gives
\begin{equation}\label{eq:regrev_slope_decomposition}
\widehat\theta(\boldsymbol k)-\theta
=\frac1T H_T(\boldsymbol k)^{-1}
\bigg(\sum_{t=1}^T\dot X_t(\boldsymbol k)'\varepsilon_t
+\sum_{t=1}^T\dot X_t(\boldsymbol k)'\dot m_t(\boldsymbol k)\bigg).
\end{equation}
It suffices to bound the inverse uniformly by \(O_P(1)\) and
each sum uniformly by \(O_P(\sqrt T)\).
Since \(Q_X\) is nonsingular, part (\ref{part:regrev_design_bounds})
and continuity of matrix inversion imply that all \(H_T(\boldsymbol k)\),
\(\boldsymbol k\in\mathcal K_M\), are nonsingular with probability tending to one and
\(\max_{\boldsymbol k\in\mathcal K_M}\|H_T(\boldsymbol k)^{-1}\|_F=O_P(1)\).

For the first sum in \eqref{eq:regrev_slope_decomposition},
Assumption \ref{ass:regression}(b),(d) implies that
\(T^{-1/2}\sum_{t=1}^T U_t'\varepsilon_t\) has mean zero and bounded
second moment, and is therefore \(O_P(1)\). Also,
\[
\sum_{t=1}^T\dot U_t(\boldsymbol k_0)'\varepsilon_t
=\sum_{t=1}^T U_t'\varepsilon_t
-\sum_{j=1}^{m+1}\bar U_j(\boldsymbol k_0)'
\sum_{t\in I_j(\boldsymbol k_0)}\varepsilon_t
=O_P(\sqrt T),
\]
since \(\|\sum_{j=1}^{m+1}\bar U_j(\boldsymbol k_0)'
\sum_{t\in I_j(\boldsymbol k_0)}\varepsilon_t\|_2=O_P(1)\) by
\eqref{eq:regrev_maximal_bounds} and
\eqref{eq:regrev_true_segment_bounds}. Write
\(\dot X_t(\boldsymbol k)=\dot U_t(\boldsymbol k_0)+\dot r_{t,T}(\boldsymbol k_0)+C_t(\boldsymbol k)\).
Equation \eqref{eq:regrev_transition_bounds} and
Lemma \ref{lem:regrev_B}(\ref{part:regrev_demeaning_bounds}) give
\[
\sum_{t=1}^T\|\dot r_{t,T}(\boldsymbol k_0)\|_F^2=O(1),\qquad
\max_{\boldsymbol k\in\mathcal K_M}\sum_{t=1}^T\|C_t(\boldsymbol k)\|_F^2=O_P(1).
\]
Together with \(\sum_{t=1}^T\|\varepsilon_t\|_2^2=O_P(T)\),
Cauchy--Schwarz gives
\[
\max_{\boldsymbol k\in\mathcal K_M}
\bigg\|\sum_{t=1}^T\dot X_t(\boldsymbol k)'\varepsilon_t\bigg\|_2
=O_P(\sqrt T).
\]
For the second sum in \eqref{eq:regrev_slope_decomposition},
Lemma \ref{lem:regrev_B}(\ref{part:regrev_mismatch_bounds}) and
part (\ref{part:regrev_design_bounds}) give
\[
\max_{\boldsymbol k\in\mathcal K_M}\sum_{t=1}^T\|\dot m_t(\boldsymbol k)\|_2^2=O(1),
\qquad
\max_{\boldsymbol k\in\mathcal K_M}\sum_{t=1}^T\|\dot X_t(\boldsymbol k)\|_F^2=O_P(T).
\]
Another application of Cauchy--Schwarz yields
\[
\max_{\boldsymbol k\in\mathcal K_M}
\bigg\|\sum_{t=1}^T\dot X_t(\boldsymbol k)'\dot m_t(\boldsymbol k)\bigg\|_2
=O_P(\sqrt T).
\]
Substituting the three bounds into \eqref{eq:regrev_slope_decomposition} gives
\[
\max_{\boldsymbol k\in\mathcal K_M}\|\widehat\theta(\boldsymbol k)-\theta\|_2
=T^{-1}O_P(1)O_P(\sqrt T)=O_P(T^{-1/2}),
\]
proving part (\ref{part:regrev_slope_bounds}).

We next prove part (\ref{part:regrev_uniform_process}).
Put
\[
C_T=\max_{\boldsymbol k\in\mathcal K_M}\max_{0\leq n\leq T}
\bigg\|\frac1{\sqrt T}\sum_{t=1}^n\dot X_t(\boldsymbol k)\bigg\|_F.
\]
The residual identity \eqref{eq:regrev_residual_identity} gives
\begin{align*}
\max_{\boldsymbol k\in\mathcal K_M}\sup_{z\in[0,1]}
\|\widehat{\mathbb U}_T(z;\boldsymbol k)-\mathbb V_T(z)\|_2
&\leq\frac1{\sqrt T}\max_{\boldsymbol k\in\mathcal K_M}\sum_{t=1}^T
\big[\|\dot\varepsilon_t(\boldsymbol k)-\dot\varepsilon_t(\boldsymbol k_0)\|_2
+\|\dot m_t(\boldsymbol k)\|_2\big]\\
&\quad+C_T\max_{\boldsymbol k\in\mathcal K_M}\|\widehat\theta(\boldsymbol k)-\theta\|_2.
\end{align*}
The first term on the right is \(O_P(T^{-1/2})\) by
Lemma \ref{lem:regrev_B}(\ref{part:regrev_demeaning_bounds}),
(\ref{part:regrev_mismatch_bounds}).
For the second term, use
\(\dot X_t(\boldsymbol k)=\dot U_t(\boldsymbol k_0)+\dot r_{t,T}(\boldsymbol k_0)+C_t(\boldsymbol k)\) to obtain
\[
C_T\leq\frac1{\sqrt T}\bigg[
\max_{0\leq n\leq T}\bigg\|\sum_{t=1}^n\dot U_t(\boldsymbol k_0)\bigg\|_F
+\sum_{t=1}^T\|\dot r_{t,T}(\boldsymbol k_0)\|_F
+\max_{\boldsymbol k\in\mathcal K_M}\sum_{t=1}^T\|C_t(\boldsymbol k)\|_F\bigg]
=O_P(1).
\]
The three terms in brackets are \(O_P(\sqrt T)\), \(O(1)\),
and \(O_P(1)\), respectively, by
\eqref{eq:regrev_maximal_bounds}--\eqref{eq:regrev_true_segment_bounds},
\eqref{eq:regrev_transition_bounds}, and
Lemma \ref{lem:regrev_B}(\ref{part:regrev_demeaning_bounds}).
Part (\ref{part:regrev_slope_bounds}) now gives
\[
C_T\max_{\boldsymbol k\in\mathcal K_M}\|\widehat\theta(\boldsymbol k)-\theta\|_2
=O_P(1)O_P(T^{-1/2})=O_P(T^{-1/2}).
\]
Both terms in the residual-process bound are therefore \(o_P(1)\),
proving part (\ref{part:regrev_uniform_process}).

For part (\ref{part:regrev_uniform_delta}),
substituting \(\bar Y_j(\boldsymbol k)=\bar m_j(\boldsymbol k)
+\bar X_j(\boldsymbol k)\theta+\bar\varepsilon_j(\boldsymbol k)\)
into \eqref{eq:regrev_mean_identities} gives, for \(j=1,\ldots,m\),
\begin{equation}\label{eq:regrev_delta_decomposition}
\begin{aligned}
\widehat\Delta_j(\boldsymbol k)-\Delta_j
&=\bar m_{j+1}(\boldsymbol k)-\bar m_j(\boldsymbol k)-\Delta_j
+\bar\varepsilon_{j+1}(\boldsymbol k)-\bar\varepsilon_j(\boldsymbol k)\\
&\quad-(\bar X_{j+1}(\boldsymbol k)-\bar X_j(\boldsymbol k))
(\widehat\theta(\boldsymbol k)-\theta).
\end{aligned}
\end{equation}
Use \(a_t(\boldsymbol k)=m_t-m_t^{(\boldsymbol k)}\) from the proof
of Lemma \ref{lem:regrev_B}(\ref{part:regrev_mismatch_bounds}).
Since adjacent segment means of \(m_t^{(\boldsymbol k)}\) differ
by \(\Delta_j\),
\(\bar m_{j+1}(\boldsymbol k)-\bar m_j(\boldsymbol k)-\Delta_j
=\bar a_{j+1}(\boldsymbol k)-\bar a_j(\boldsymbol k)\).

For \(\boldsymbol k\in\mathcal K_M\),
\(\sum_{t=1}^T\|a_t(\boldsymbol k)\|_2
\leq M\sum_{h=1}^m\|\Delta_h\|_2\) by \eqref{eq:regrev_mismatch_sum}.
Also, \(n_j(\boldsymbol k)\geq n_j(\boldsymbol k_0)-2M\),
since each segment endpoint differs from its true value by at most \(M\).
The triangle inequality therefore gives
\begin{equation}\label{eq:regrev_mismatch_means}
\begin{aligned}
\max_{\boldsymbol k\in\mathcal K_M}\max_{1\leq j\leq m+1}
\|\bar a_j(\boldsymbol k)\|_2
&\leq\max_{\boldsymbol k\in\mathcal K_M}\max_{1\leq j\leq m+1}
\frac{\sum_{t\in I_j(\boldsymbol k)}\|a_t(\boldsymbol k)\|_2}
{n_j(\boldsymbol k)}\\
&\leq\frac{M\sum_{h=1}^m\|\Delta_h\|_2}
{\min_{1\leq j\leq m+1}n_j(\boldsymbol k_0)-2M}
=O(T^{-1}),
\end{aligned}
\end{equation}
where the last equality follows from
\(n_j(\boldsymbol k_0)/T\to\lambda_j>0\) for \(j=1,\ldots,m+1\).

We apply the triangle inequality to \eqref{eq:regrev_delta_decomposition}
and bound each difference of adjacent segment means by twice the largest
segment norm to obtain, for \(\boldsymbol k\in\mathcal K_M\),
\begin{equation}\label{eq:regrev_delta_vector_bound}
\begin{aligned}
\max_{1\leq j\leq m}\|\widehat\Delta_j(\boldsymbol k)-\Delta_j\|_2
&\leq2\max_{1\leq h\leq m+1}\|\bar a_h(\boldsymbol k)\|_2
+2\max_{1\leq h\leq m+1}\|\bar\varepsilon_h(\boldsymbol k)\|_2\\
&\quad+2\max_{1\leq h\leq m+1}\|\bar X_h(\boldsymbol k)\|_F
\|\widehat\theta(\boldsymbol k)-\theta\|_2.
\end{aligned}
\end{equation}
After taking the maximum over \(\boldsymbol k\in\mathcal K_M\),
\eqref{eq:regrev_mismatch_means} and \eqref{eq:regrev_segment_bounds}
bound the first two terms in \eqref{eq:regrev_delta_vector_bound}
by \(O(T^{-1})\) and \(O_P(T^{-1/2})\), respectively.
The maximum of the final product is bounded by the product of the maxima,
which is \(O_P(1)O_P(T^{-1/2})\) by \eqref{eq:regrev_segment_bounds}
and part (\ref{part:regrev_slope_bounds}).
Since \(\|\widehat D(\boldsymbol k)-D\|_F^2
=\sum_{j=1}^m\|\widehat\Delta_j(\boldsymbol k)-\Delta_j\|_2^2\)
and \(m\) is fixed,
\[
\max_{\boldsymbol k\in\mathcal K_M}\|\widehat D(\boldsymbol k)-D\|_F
\leq\sqrt m\,\max_{\boldsymbol k\in\mathcal K_M}\max_{1\leq j\leq m}
\|\widehat\Delta_j(\boldsymbol k)-\Delta_j\|_2
=O_P(T^{-1/2}).
\]
This proves part (\ref{part:regrev_uniform_delta}).
For \(p=0\), parts
(\ref{part:regrev_uniform_process}) and
(\ref{part:regrev_uniform_delta}) follow from the same identities
with the slope terms omitted.
\end{proof}

\subsection{Proof of Theorem \ref{thm:reg_fclt}}

\begin{proof}
We first derive the limit of
\(\mathbb V_T(z)=T^{-1/2}\sum_{t=1}^{\lfloor Tz\rfloor}
\dot\varepsilon_t(\boldsymbol k_0)\), defined in Lemma \ref{lem:regrev_C}.
Under Assumption \ref{ass:regression}(b),(d), the process
\(S_T(z)=T^{-1/2}\sum_{t=1}^{\lfloor Tz\rfloor}\varepsilon_t\)
satisfies \(S_T\Rightarrow\Omega_\varepsilon^{1/2}W_d\) by Lemma \ref{lem:FCLT}.

Segment demeaning implies
\(\sum_{t\in I_h(\boldsymbol k_0)}\dot\varepsilon_t(\boldsymbol k_0)=0\)
for \(h=1,\ldots,m+1\).
For any \(z\in[0,1]\), choose \(j\) such that
\(z\in[z_{0,j-1},z_{0,j}]\).
Since \(\sum_{t=1}^{k_{0,j-1}}\dot\varepsilon_t(\boldsymbol k_0)=0\),
the partial sum starts at \(k_{0,j-1}+1\).
Using \(\bar\varepsilon_j(\boldsymbol k_0)
=\sqrt T[S_T(z_{0,j})-S_T(z_{0,j-1})]/n_j(\boldsymbol k_0)\),
we obtain
\begin{equation}\label{eq:regrev_oracle_identity}
\begin{aligned}
\mathbb V_T(z)
&=\frac1{\sqrt T}\sum_{t=k_{0,j-1}+1}^{\lfloor Tz\rfloor}
[\varepsilon_t-\bar\varepsilon_j(\boldsymbol k_0)]\\
&=S_T(z)-S_T(z_{0,j-1})
-\frac{\lfloor Tz\rfloor-k_{0,j-1}}{n_j(\boldsymbol k_0)}
[S_T(z_{0,j})-S_T(z_{0,j-1})].
\end{aligned}
\end{equation}
Since \(n_j(\boldsymbol k_0)/T=\lambda_j+O(T^{-1})\),
\(\lambda_j>0\), and
\(\sup_{z\in[0,1]}|\lfloor Tz\rfloor/T-z|\leq T^{-1}\),
\[
\max_{1\leq j\leq m+1}
\sup_{z\in[z_{0,j-1},z_{0,j}]}
\bigg|
\frac{\lfloor Tz\rfloor-k_{0,j-1}}{n_j(\boldsymbol k_0)}
-\frac{z-z_{0,j-1}}{\lambda_j}
\bigg|
=O(T^{-1}).
\]
The continuous mapping theorem applied to
\eqref{eq:regrev_oracle_identity}, together with the definition of
\(B_{d,\boldsymbol z_0}^*\) in \eqref{eq:reg_segmented_bridge},
therefore yields
\begin{equation}\label{eq:regrev_true_split_limit}
\mathbb V_T\Rightarrow
\Omega_\varepsilon^{1/2}B_{d,\boldsymbol z_0}^*.
\end{equation}

We next replace \(\boldsymbol k_0\) by \(\widehat{\boldsymbol k}\).
Define
\[
Z_T(\boldsymbol k)=\sup_{z\in[0,1]}
\|\widehat{\mathbb U}_T(z;\boldsymbol k)-\mathbb V_T(z)\|_2
+\|\widehat D(\boldsymbol k)-D\|_F.
\]
Lemma \ref{lem:regrev_C}(\ref{part:regrev_uniform_process}),
(\ref{part:regrev_uniform_delta}) gives
\(\max_{\boldsymbol k\in\mathcal K_M}Z_T(\boldsymbol k)=o_P(1)\)
for every fixed \(M\).
For any \(\delta>0\), Assumption \ref{ass:breakest} allows us to
choose \(M\) such that
\(\limsup_{T\to\infty}
P(\max_{1\leq j\leq m}|\widehat k_j-k_{0,j}|>M)<\delta\).
For every \(a>0\),
\[
P(Z_T(\widehat{\boldsymbol k})>a)
\leq P\bigg(\max_{1\leq j\leq m}|\widehat k_j-k_{0,j}|>M\bigg)
+P\bigg(\max_{\boldsymbol k\in\mathcal K_M}Z_T(\boldsymbol k)>a\bigg).
\]
The second probability tends to zero, so
\(\limsup_{T\to\infty}
P(Z_T(\widehat{\boldsymbol k})>a)\leq\delta\).
Since \(\delta>0\) is arbitrary,
\(Z_T(\widehat{\boldsymbol k})=o_P(1)\).
Using
\(\widehat{\mathbb U}_T
=\widehat{\mathbb U}_T(\cdot;\widehat{\boldsymbol k})\)
and \(\widehat D=\widehat D(\widehat{\boldsymbol k})\), we obtain
\[
\sup_{z\in[0,1]}
\|\widehat{\mathbb U}_T(z)-\mathbb V_T(z)\|_2=o_P(1),
\qquad \widehat D\overset{p}{\longrightarrow}D.
\]
The residual-process limit follows from
\eqref{eq:regrev_true_split_limit} and Slutsky's theorem.
\end{proof}
\clearpage
\section{Proof of Theorem \ref{thm:reg_tests}}
\label{app:regression_tests}

We first state a result for covariance estimation from the errors and
then bound the effect of replacing them by fitted residuals. These
bounds and Theorem \ref{thm:reg_fclt} give the limits of the test statistics.

\subsection{Auxiliary results}

The following sufficient condition for long-run covariance consistency
follows from Theorem 2.1 of \cite{deJongDavidson2000}.

\begin{regprooflemma}\label{lem:regtests_covariance}
Let \((u_t)_{t\in\mathbb Z}\) be a centered \(d\)-variate process with
\(\sup_{t\in\mathbb Z}E(\|u_t\|_2^r)<\infty\) for some \(r>2\).
Suppose it is \(\alpha\)-mixing of size \(-r/(r-2)\) and
\(\Omega=\lim_{T\to\infty}\operatorname{Var}(T^{-1/2}\sum_{t=1}^T u_t)\)
exists and is positive definite. For \(\tau=0,\ldots,T-1\), define
\(\widetilde\Gamma_u(\tau)=T^{-1}\sum_{t=1}^{T-\tau}u_tu_{t+\tau}'\)
and \(\widetilde\Gamma_u(-\tau)=\widetilde\Gamma_u(\tau)'\).
If the kernel and bandwidth satisfy Assumption \ref{as:kernel}, then
\begin{equation}\label{eq:regtests_error_covariance}
\widetilde\Omega_u
=\sum_{\tau=-(T-1)}^{T-1}\kappa(\tau/b_T)\widetilde\Gamma_u(\tau)
\overset{p}{\longrightarrow}\Omega.
\end{equation}
\end{regprooflemma}

\begin{proof}
We apply Theorem 2.1 of \cite{deJongDavidson2000} with
\(X_{Tt}=T^{-1/2}u_t\) and underlying mixing process
\(V_{Tt}=u_t\), in their notation. Since
\(E[X_{Tt}\mid u_{t-m},\ldots,u_{t+m}]=X_{Tt}\) for every \(m\geq0\),
the near-epoch dependence approximation error is zero.
Their Assumption 2 therefore holds with \(d_{Tt}=0\) and
\(c_{Tt}=T^{-1/2}\), by the moment and mixing conditions and
\(\sum_{t=1}^T c_{Tt}^2=1\).
Assumption \ref{as:kernel} gives their Assumption 1 and
\(b_T^{-1}+b_T\max_{1\leq t\leq T}c_{Tt}^2
=b_T^{-1}+b_T/T\longrightarrow0\),
which verifies their Assumption 3. Their Theorem 2.1 yields
\(\widetilde\Omega_u
-\operatorname{Var}(T^{-1/2}\sum_{t=1}^T u_t)
\overset{p}{\longrightarrow}0\), and
\eqref{eq:regtests_error_covariance} follows.
\end{proof}
\subsection{Residual and covariance approximations}

\begin{regprooflemma}\label{lem:regtests_approximation}
Suppose Assumptions \ref{ass:regression}, \ref{ass:breakest}, and
\ref{as:kernel} hold. Let \(\widetilde\Omega_\varepsilon\) be the
estimator in \eqref{eq:regtests_error_covariance} with
\(u_t=\varepsilon_t\). Then
\begin{enumerate}
\renewcommand{\labelenumi}{(\alph{enumi})}
\renewcommand{\theenumi}{\alph{enumi}}
\item\label{part:regtests_residual_squares}
\(\sum_{t=1}^T\|\widehat\varepsilon_t-\varepsilon_t\|_2^2=O_P(1)\).
\item\label{part:regtests_covariance_difference}
\(\|\widehat\Omega_\varepsilon-\widetilde\Omega_\varepsilon\|_F
=O_P(b_T/\sqrt T)=o_P(1)\).
\end{enumerate}
\end{regprooflemma}

\begin{proof}
We first prove part (\ref{part:regtests_residual_squares}).
For \(t\in I_j(\boldsymbol k)\), \eqref{eq:regrev_residual_identity} gives
\[
\widehat\varepsilon_t(\boldsymbol k)-\varepsilon_t
=-\bar\varepsilon_j(\boldsymbol k)+\dot m_t(\boldsymbol k)
-\dot X_t(\boldsymbol k)(\widehat\theta(\boldsymbol k)-\theta).
\]
For every fixed \(M\), the three components satisfy, uniformly over
\(\boldsymbol k\in\mathcal K_M\),
\begin{gather*}
\sum_{j=1}^{m+1} n_j(\boldsymbol k)\|\bar\varepsilon_j(\boldsymbol k)\|_2^2
=O_P(1),\\
\sum_{t=1}^T\|\dot m_t(\boldsymbol k)\|_2^2
\leq\bigg(\sum_{t=1}^T\|\dot m_t(\boldsymbol k)\|_2\bigg)^2=O(1),\\
\sum_{t=1}^T\|\dot X_t(\boldsymbol k)(\widehat\theta(\boldsymbol k)-\theta)\|_2^2
\leq\|\widehat\theta(\boldsymbol k)-\theta\|_2^2
\sum_{t=1}^T\|\dot X_t(\boldsymbol k)\|_F^2=O_P(T^{-1})O_P(T)=O_P(1).
\end{gather*}
The first bound follows from \eqref{eq:regrev_segment_bounds}, since
\(n_j(\boldsymbol k)\leq T\) and \(m\) is fixed,
the second from Lemma \ref{lem:regrev_B}(\ref{part:regrev_mismatch_bounds}),
and the third from Lemma \ref{lem:regrev_C}(\ref{part:regrev_design_bounds}),
(\ref{part:regrev_slope_bounds}), using
\(\sum_{t=1}^T\|\dot X_t(\boldsymbol k)\|_F^2=T\operatorname{tr}(H_T(\boldsymbol k))\).
The inequality \(\|a+b+c\|_2^2\leq3(\|a\|_2^2+\|b\|_2^2+\|c\|_2^2)\)
therefore gives
\begin{equation}\label{eq:regtests_uniform_residual_squares}
\max_{\boldsymbol k\in\mathcal K_M}\sum_{t=1}^T
\|\widehat\varepsilon_t(\boldsymbol k)-\varepsilon_t\|_2^2=O_P(1).
\end{equation}
For any \(\delta>0\), Assumption \ref{ass:breakest} allows us to choose
\(M\) such that
\(\limsup_{T\to\infty}P(\max_{1\leq j\leq m}|\widehat k_j-k_{0,j}|>M)<\delta\).
For every \(C>0\),
\[
\begin{aligned}
P\bigg(\sum_{t=1}^T\|\widehat\varepsilon_t-\varepsilon_t\|_2^2>C\bigg)
&\leq P\bigg(\max_{1\leq j\leq m}|\widehat k_j-k_{0,j}|>M\bigg)\\
&\quad+P\bigg(\max_{\boldsymbol k\in\mathcal K_M}\sum_{t=1}^T
\|\widehat\varepsilon_t(\boldsymbol k)-\varepsilon_t\|_2^2>C\bigg).
\end{aligned}
\]
For this fixed \(M\), \eqref{eq:regtests_uniform_residual_squares}
makes the second probability arbitrarily small for sufficiently large
\(C\), uniformly for large \(T\). This proves
part (\ref{part:regtests_residual_squares}).

We next prove part (\ref{part:regtests_covariance_difference}).
For \(0\leq\tau\leq T-1\), expanding the residual products gives
\[
\widehat\Gamma(\tau)-\widetilde\Gamma_\varepsilon(\tau)
=\frac1T\sum_{t=1}^{T-\tau}
\big(a_t\varepsilon_{t+\tau}'+\varepsilon_ta_{t+\tau}'+a_ta_{t+\tau}'\big).
\]
Here \(a_t=\widehat\varepsilon_t-\varepsilon_t\). Put
\(A_T=\sum_{t=1}^T\|a_t\|_2^2\) and
\(E_T=\sum_{t=1}^T\|\varepsilon_t\|_2^2\).
Part (\ref{part:regtests_residual_squares}) gives \(A_T=O_P(1)\),
and Assumption \ref{ass:regression}(b) gives \(E_T=O_P(T)\).
Cauchy--Schwarz bounds the Frobenius norm of each cross-product sum
by \(\sqrt{A_TE_T}\) and that of the last sum by \(A_T\), uniformly
in \(\tau\). The same
bound applies to negative lags by transposition. Consequently,
\begin{equation}\label{eq:regtests_covariance_bound}
\|\widehat\Omega_\varepsilon-\widetilde\Omega_\varepsilon\|_F
\leq\frac{2\sqrt{A_TE_T}+A_T}{T}
\sum_{\tau=-(T-1)}^{T-1}|\kappa(\tau/b_T)|
=O_P(b_T/\sqrt T)=o_P(1),
\end{equation}
where Assumption \ref{as:kernel} gives the weight sum \(O(b_T)\)
and \(b_T=o(T^{1/2})\).
\end{proof}
\subsection{Proof of Theorem \ref{thm:reg_tests}}

\begin{proof}
We first prove \(\widehat\Omega_\varepsilon\overset{p}{\longrightarrow}
\Omega_\varepsilon\). Assumption \ref{ass:regression}(b) gives
the moment and mixing conditions of Lemma \ref{lem:regtests_covariance}
for \(u_t=\varepsilon_t\), since \(r>2\) and
\(4r/(r-2)>r/(r-2)\).
Assumption \ref{ass:regression}(d) supplies the covariance limit.
Lemma \ref{lem:regtests_covariance} and
Lemma \ref{lem:regtests_approximation}(\ref{part:regtests_covariance_difference})
therefore give
\begin{equation}\label{eq:regtests_covariance_consistency}
\widehat\Omega_\varepsilon
=\widetilde\Omega_\varepsilon+o_P(1)
\overset{p}{\longrightarrow}\Omega_\varepsilon.
\end{equation}

For the residual statistics, \eqref{eq:regtests_covariance_consistency}
and positive definiteness of \(\Omega_\varepsilon\) imply that
\(\widehat\Omega_\varepsilon\) is positive definite with probability
tending to one. Continuity of the symmetric inverse square root,
Theorem \ref{thm:reg_fclt}, and Slutsky's theorem yield
\[
\widehat\Omega_\varepsilon^{-1/2}\widehat{\mathbb U}_T
\Rightarrow B_{d,\boldsymbol z_0}^*.
\]
Applying the continuous mapping theorem to the supremum of the
Euclidean or maximum norm proves the limits of
\(CB_{R,\mathrm{reg}}^{(2)}\) and \(CB_{R,\mathrm{reg}}^{(\infty)}\)
in \eqref{eq:CBRreg} and \eqref{eq:CBRreginf}.

For the projection statistic, suppose \(\operatorname{rank}(D)=m<d\).
The argument in Section \ref{Sec:null}, with \(\Delta\) replaced by
\(D\), gives
\[
CB_{P,\mathrm{reg}}^{(2)}
=\sup_{z\in[0,1]}
\sup_{\substack{\alpha'\widehat D=0\\
\alpha'\widehat\Omega_\varepsilon\alpha=1}}
\big|\alpha'\widehat{\mathbb U}_T(z)\big|.
\]
For full-column-rank \(D\) and positive definite \(\Omega_\varepsilon\),
the constraint set is compact and varies continuously with
\((D,\Omega_\varepsilon)\). In particular, the orthogonal projector
\(I_d-D(D'D)^{-1}D'\) onto \(\operatorname{Null}(D')\)
is continuous at every full-column-rank \(D\).
Theorem \ref{thm:reg_fclt}, \eqref{eq:regtests_covariance_consistency},
and the continuous mapping theorem therefore yield
\[
CB_{P,\mathrm{reg}}^{(2)}
\overset{d}{\longrightarrow}
\sup_{z\in[0,1]}
\sup_{\substack{\alpha'D=0\\
\alpha'\Omega_\varepsilon\alpha=1}}
\big|\alpha'\Omega_\varepsilon^{1/2}B_{d,\boldsymbol z_0}^*(z)\big|.
\]
To identify this distribution, let \(P\) be any fixed orthonormal
basis matrix of \(\operatorname{Null}(D')\) and put
\(A=(P'\Omega_\varepsilon P)^{-1/2}P'\Omega_\varepsilon^{1/2}\).
The same maximization argument gives
\[
\sup_{z\in[0,1]}
\sup_{\substack{\alpha'D=0\\
\alpha'\Omega_\varepsilon\alpha=1}}
\big|\alpha'\Omega_\varepsilon^{1/2}B_{d,\boldsymbol z_0}^*(z)\big|
=\sup_{z\in[0,1]}\|AB_{d,\boldsymbol z_0}^*(z)\|_2.
\]
Since \(AA'=I_{d-m}\), \(AW_d\) is standard \((d-m)\)-variate
Brownian motion. The segmentwise demeaning in
\eqref{eq:reg_segmented_bridge} therefore gives
\(AB_{d,\boldsymbol z_0}^*\overset{d}{=}B_{d-m,\boldsymbol z_0}^*\) as processes.
Taking the supremum of the Euclidean norm proves the assertion.
\end{proof}
\clearpage
\section{Proof of Proposition \ref{prop:location_local_limit}}
\label{app:location_local}

We use the uniform bounds in Appendices \ref{app:regression_revised}
and \ref{app:regression_tests} with \(p=0\) and \(m=1\) for the
common-break component of the local model. We identify
\(\boldsymbol k=(k)\), \(\boldsymbol k_0=(k_0)\), and \(D=\Delta\).
The additional steps concern the deterministic terms involving \(g\).

\subsection{Approximations under local alternatives}

\begin{regprooflemma}\label{lem:location_local_approximation}
Suppose Assumption \ref{as:mixing} holds and the observations follow
\eqref{eq:location_local_model}, with \(g\) as specified in
Section \ref{Sec:localpower}. Use the segment notation and
\(\mathcal K_M\) from Appendix \ref{app:regression_revised}.
For each candidate date \(k\), the least-squares residuals and their
partial-sum process for \(p=0\) are
\(\widehat\varepsilon_t(k)=\dot Y_{t,T}(k)\) and
\(\widehat{\mathbb U}_T(z;k)=T^{-1/2}\sum_{t=1}^{\lfloor Tz\rfloor}
\widehat\varepsilon_t(k)\).
The break-size estimate is
\(\widehat\Delta(k)=\bar Y_2(k)-\bar Y_1(k)\), where
\(\bar Y_j(k)\) is the mean of \(Y_{t,T}\) over \(I_j(k)\).
With \(\mathbb V_T\) as in Lemma
\ref{lem:regrev_C}, for every fixed \(M\),
\begin{enumerate}
\renewcommand{\labelenumi}{(\alph{enumi})}
\renewcommand{\theenumi}{\alph{enumi}}
\item\label{part:localrev_process}
\(\max_{k\in\mathcal K_M}\sup_{z\in[0,1]}
\|\widehat{\mathbb U}_T(z;k)-\mathbb V_T(z)-G^*(z)\|_2=o_P(1)\).
\item\label{part:localrev_delta}
\(\max_{k\in\mathcal K_M}\|\widehat\Delta(k)-\Delta\|_2=o_P(1)\).
\item\label{part:localrev_energy}
\(\max_{k\in\mathcal K_M}\sum_{t=1}^T
\|\widehat\varepsilon_t(k)-\varepsilon_t\|_2^2=O_P(1)\).
\end{enumerate}
\end{regprooflemma}

\begin{proof}
Consider the auxiliary observations
\(Y_t^{(0)}=Y_{t,T}-T^{-1/2}g(t/T)
=\mu_0+\mathbf 1\{t>k_0\}\Delta+\varepsilon_t\).
They satisfy Assumption \ref{ass:regression} with \(p=0\) and \(m=1\).
For each candidate date \(k\), let
\(\widehat\Delta^{(0)}(k)\), \(\widehat\varepsilon_t^{(0)}(k)\), and
\(\widehat{\mathbb U}_T^{(0)}(z;k)\) denote the break-size estimate,
residuals, and residual partial-sum process computed from \(Y_t^{(0)}\)
instead of \(Y_{t,T}\).
Put \(g_{t,T}=g(t/T)\),
\(C_g=\sup_{u\in[0,1]}\|g(u)\|_2<\infty\), and
\(G_T^*(z;k)=T^{-1}\sum_{t=1}^{\lfloor Tz\rfloor}\dot g_{t,T}(k)\).
Linearity of segment demeaning gives
\begin{equation}\label{eq:localrev_exact_corrections}
\begin{aligned}
\widehat{\mathbb U}_T(z;k)
&=\widehat{\mathbb U}_T^{(0)}(z;k)+G_T^*(z;k),\\
\widehat\Delta(k)
&=\widehat\Delta^{(0)}(k)
+T^{-1/2}[\bar g_{2,T}(k)-\bar g_{1,T}(k)],\\
\widehat\varepsilon_t(k)
&=\widehat\varepsilon_t^{(0)}(k)+T^{-1/2}\dot g_{t,T}(k).
\end{aligned}
\end{equation}

We first prove part (\ref{part:localrev_process}). Define
\(G_T(z)=T^{-1}\sum_{t=1}^{\lfloor Tz\rfloor}g(t/T)\).
Since \(g\) is bounded and piecewise Lipschitz on a finite partition,
the Riemann sums satisfy
\(\sup_{z\in[0,1]}\|G_T(z)-G(z)\|_2=O(T^{-1})\).
The segment-demeaning calculation underlying
\eqref{eq:regrev_oracle_identity}, here with \(m=1\), gives
\[
G_T^*(z;k)
=G_T(z)-\frac{\min(\lfloor Tz\rfloor,k)}kG_T(k/T)
-\frac{(\lfloor Tz\rfloor-k)_+}{T-k}[G_T(1)-G_T(k/T)].
\]
Here \(\max_{k\in\mathcal K_M}|k/T-z_0|\leq(M+1)/T\),
\(|\lfloor Tz\rfloor/T-z|\leq T^{-1}\), and
\(\|G(x)-G(y)\|_2\leq C_g|x-y|\).
Since \(z_0\in(0,1)\), replacing \(G_T\) by \(G\),
\(k/T\) by \(z_0\), and \(\lfloor Tz\rfloor/T\) by \(z\)
changes this expression uniformly by \(O(T^{-1})\). The resulting
expression is
\[
G(z)-\frac{\min(z,z_0)}{z_0}G(z_0)
-\frac{(z-z_0)_+}{1-z_0}[G(1)-G(z_0)].
\]
For \(z\leq z_0\), this equals \(G(z)-z\bar g_1\), while for
\(z>z_0\), it equals \(G(z)-G(z_0)-(z-z_0)\bar g_2\).
These are the two cases defining \(G^*(z)\) in
\eqref{eq:location_local_drift}. Hence
\begin{equation}\label{eq:localrev_drift_approximation}
\max_{k\in\mathcal K_M}\sup_{z\in[0,1]}
\|G_T^*(z;k)-G^*(z)\|_2=O(T^{-1}).
\end{equation}
Part (\ref{part:localrev_process}) follows from
\eqref{eq:localrev_exact_corrections},
\eqref{eq:localrev_drift_approximation}, and Lemma
\ref{lem:regrev_C}(\ref{part:regrev_uniform_process}),
applied to \(Y_t^{(0)}\) with \(p=0\).

For part (\ref{part:localrev_delta}),
\(\|\bar g_{2,T}(k)-\bar g_{1,T}(k)\|_2\leq2C_g\) for every \(k\).
Hence \eqref{eq:localrev_exact_corrections} and Lemma
\ref{lem:regrev_C}(\ref{part:regrev_uniform_delta}), applied to
\(Y_t^{(0)}\), give the assertion.

For part (\ref{part:localrev_energy}), the uniform bound
\eqref{eq:regtests_uniform_residual_squares} applies to the residuals
from \(Y_t^{(0)}\) with \(p=0\). Its derivation uses neither a
break-date estimator assumption nor the kernel conditions.
Moreover, segment demeaning gives
\(T^{-1}\sum_{t=1}^T\|\dot g_{t,T}(k)\|_2^2
\leq T^{-1}\sum_{t=1}^T\|g_{t,T}\|_2^2\leq C_g^2\) for every \(k\).
Thus \eqref{eq:localrev_exact_corrections} yields
\[
\max_{k\in\mathcal K_M}\sum_{t=1}^T
\|\widehat\varepsilon_t(k)-\varepsilon_t\|_2^2
\leq2\max_{k\in\mathcal K_M}\sum_{t=1}^T
\|\widehat\varepsilon_t^{(0)}(k)-\varepsilon_t\|_2^2+2C_g^2
=O_P(1).
\]
\end{proof}
\subsection{Proof of Proposition \ref{prop:location_local_limit}}
\label{Sec:location_local_proof}

\begin{proof}
Assumption \ref{as:location_local_breakest} gives
\(\widehat k_0-k_0=O_P(1)\) under the local model.
As in the proofs of Theorem \ref{thm:reg_fclt} and Lemma
\ref{lem:regtests_approximation}(\ref{part:regtests_residual_squares}),
the event \(|\widehat k_0-k_0|\leq M\) has arbitrarily high
asymptotic probability for sufficiently large fixed \(M\).
The uniform bounds in Lemma
\ref{lem:location_local_approximation}(\ref{part:localrev_process})--(\ref{part:localrev_energy})
therefore apply at \(k=\widehat k_0\) and give
\begin{equation}\label{eq:localrev_feasible_approximation}
\sup_{z\in[0,1]}
\|\widehat{\mathbb U}_T(z)-\mathbb V_T(z)-G^*(z)\|_2=o_P(1),
\qquad \widehat\Delta\overset{p}{\longrightarrow}\Delta,
\qquad
\sum_{t=1}^T\|\widehat\varepsilon_t-\varepsilon_t\|_2^2=O_P(1).
\end{equation}
Since \(\mathbb V_T\) depends only on the errors \(\varepsilon_t\),
whose assumptions are unchanged under the local model,
its limit in \eqref{eq:regrev_true_split_limit} remains valid.
Together with \eqref{eq:localrev_feasible_approximation}, it yields
\begin{equation}\label{eq:localrev_process_limit}
\widehat{\mathbb U}_T
\Rightarrow U:=\Omega_\varepsilon^{1/2}B_{d,z_0}^*+G^*.
\end{equation}

We next show covariance consistency. Lemma
\ref{lem:regtests_covariance} applies to \(u_t=\varepsilon_t\)
under Assumptions \ref{as:mixing} and \ref{as:kernel}, so
\(\widetilde\Omega_\varepsilon\overset{p}{\longrightarrow}
\Omega_\varepsilon\).
The inequality in \eqref{eq:regtests_covariance_bound} is algebraic
and applies to the residuals from the local model
\eqref{eq:location_local_model}. Combining it with
\eqref{eq:localrev_feasible_approximation}, the bound
\(\sum_{t=1}^T\|\varepsilon_t\|_2^2=O_P(T)\) from Assumption
\ref{as:mixing}, and Assumption \ref{as:kernel} gives
\[
\|\widehat\Omega_\varepsilon-\widetilde\Omega_\varepsilon\|_F
=O_P(b_T/\sqrt T)=o_P(1).
\]
Thus \(\widehat\Omega_\varepsilon\overset{p}{\longrightarrow}
\Omega_\varepsilon\).

For the residual statistics, the same continuous mapping as in the
proof of Theorem \ref{thm:reg_tests}, applied to
\eqref{eq:localrev_process_limit}, gives
\(\widehat\Omega_\varepsilon^{-1/2}\widehat{\mathbb U}_T
\Rightarrow B_{d,z_0}^*+h_R\).
Taking the supremum of the Euclidean or maximum norm proves
\eqref{eq:location_local_limit_R2} and
\eqref{eq:location_local_limit_Rinf}.

For the projection statistic,
\eqref{eq:location_projection_residual} remains an exact identity
under the local model. The basis-free mapping in the proof of
Theorem \ref{thm:reg_tests} therefore gives
\[
CB_P^{(2)}\overset{d}{\longrightarrow}
\sup_{z\in[0,1]}
\sup_{\substack{\alpha'\Delta=0\\
\alpha'\Omega_\varepsilon\alpha=1}}|\alpha'U(z)|
=\sup_{z\in[0,1]}
\big\|(P'\Omega_\varepsilon P)^{-1/2}P'U(z)\big\|_2,
\]
where \(P\) is any fixed orthonormal basis matrix of
\(\operatorname{Null}(\Delta')\). Put
\(A=(P'\Omega_\varepsilon P)^{-1/2}P'\Omega_\varepsilon^{1/2}\).
Since \(AA'=I_{d-1}\), the process inside the norm has the
distribution of \(B_{d-1,z_0}^*+h_P\), proving
\eqref{eq:location_local_limit_P}.
\end{proof}
\clearpage
\section{Superconsistency of common break-date estimators}
\label{app:superconsistency}

For a single break, the test theory requires
\(\widehat k_0-k_0=O_P(1)\), or equivalently
\(\widehat z_0-z_0=O_P(T^{-1})\). We first relate this condition to
existing break-date results and then verify it for the CUSUM estimator
under the local model \eqref{eq:location_local_model}.

\subsection{Existing break-date results}

For the CUSUM estimator \(\widehat k_Q\), a directly related result is
Theorem 3 of \cite{AueRiceSonmez2018}. Their functional CUSUM estimator
reduces to \eqref{eq:location_cusum_break_date} on a fixed
finite-dimensional subspace with an orthonormal basis. For a fixed
nonzero mean break, they establish a limiting distribution for the date
error and hence \(\widehat k-k_0=O_P(1)\). Their Assumption 1 requires
stationary causal, \(L^p\)-\(m\)-approximable errors with \(p>2\),
whereas our Assumption \ref{as:mixing} imposes strong-mixing conditions
without requiring stationarity.

For least-squares dating, the fixed-break rate is established in scalar
mean-shift models by \cite{Bai1994}, in single-break regressions by
Proposition 1 of \cite{Bai1997b}, and in multiple-break regressions by
Proposition 2 of \cite{BaiPerron1998}, under their respective regularity
conditions. \cite{NgVogelsang2002} discuss least-squares break-date
estimation in stable VARs, including common-date estimation by minimizing
the sum of equation-specific residual sums of squares. Their setting
assumes white-noise innovations with finite fourth moments.

For likelihood-based dating in multivariate systems, Theorem 2 of
\cite{BaiLumsdaineStock1998} establishes the fixed-break rate under
their assumptions. For \(\widehat{\boldsymbol k}_{\mathrm{LR}}\) in Section
\ref{sec:reg_breakest}, our model is a restricted case of the framework
of \cite{QuPerron2007}. Specifically, write
\(a_j=c+\sum_{h<j}\Delta_h\) and write their design matrix and
regime coefficient vector as \(x_t'=[I_d,X_t]\) and
\(\beta_j=(a_j',\theta')'\), respectively, with the slope vector and
contemporaneous error covariance matrix restricted to be common
across regimes. Their fixed-shift case corresponds to \(v_T = 1\),
coefficient shifts \((\Delta_j',0')'\), and covariance shifts
\(\Phi_j=0\). Under their Assumptions A1--A9 for this specification,
with a common true contemporaneous error covariance matrix,
Lemma 1 of \cite{QuPerron2007} gives
\(\max_{1\leq j\leq m}|\widehat k_{\mathrm{LR},j}-k_{0,j}|=O_P(1)\).
Their additional conditions on the regressors and the error process
do not follow from Assumption \ref{ass:regression}, so we retain
Assumption \ref{ass:breakest} separately.

In the local model \eqref{eq:location_local_model}, the common break
\(\Delta\neq0\) remains fixed, while \(T^{-1/2}g(t/T)\) adds mean
changes that need not belong to the fitted single-break model.
The cited results do not directly establish the required rate under
this model and Assumption \ref{as:mixing}. The following lemma verifies
it for \(\widehat k_Q\), using the probability bounds from Appendix
\ref{sec:auxiliary}.
\subsection{Rate of the CUSUM break-date estimator}

\begin{regprooflemma}\label{lem:cusum_break_rate}
Suppose Assumption \ref{as:mixing} holds and the observations follow
\eqref{eq:location_local_model}, with fixed \(\Delta\neq0\),
\(z_0\in(0,1)\), and bounded \(g:[0,1]\to\mathbb R^d\).
For the estimator \(\widehat k_Q\) in
\eqref{eq:location_cusum_break_date},
\[
\widehat k_Q-k_0=O_P(1),\qquad
\widehat z_Q-z_0=O_P(T^{-1}),\qquad
\widehat z_Q=\widehat k_Q/T.
\]
\end{regprooflemma}

The case \(g=0\) verifies Assumption \ref{as:location_breakest}.
For the local alternatives of Section \ref{Sec:localpower}, the
lemma verifies Assumption \ref{as:location_local_breakest}.
Only boundedness of \(g\) is needed for the break-date rate.

\begin{proof}
Write \(\mu_t^{(0)}=\mu_0+\mathbf 1\{t>k_0\}\Delta\) and
\(g_t=g(t/T)\). By linearity of the CUSUM operator,
\[
q(k):=\mathcal Q_T(k/T;Y_{1:T})
=q_\mu(k)+q_\varepsilon(k)+q_g(k),
\]
where \(q_\mu(k)=\mathcal Q_T(k/T;\mu_{1:T}^{(0)})\),
\(q_\varepsilon(k)=\mathcal Q_T(k/T;\varepsilon_{1:T})\), and
\(q_g(k)=\mathcal Q_T(k/T;T^{-1/2}g_{1:T})\).
Put \(r_T(k)=q_\varepsilon(k)+q_g(k)\). The squared criterion
difference is
\begin{equation}\label{eq:date_criterion_difference}
\|q(k)\|_2^2-\|q(k_0)\|_2^2=D_T(k)+R_T(k),
\end{equation}
where \(D_T(k)=\|q_\mu(k)\|_2^2-\|q_\mu(k_0)\|_2^2\) and
\begin{align}
R_T(k)
&=\|r_T(k)\|_2^2-\|r_T(k_0)\|_2^2
+2q_\mu(k)'r_T(k)-2q_\mu(k_0)'r_T(k_0)
\label{eq:date_remainder_identity}\\
&=[r_T(k)+r_T(k_0)]'[r_T(k)-r_T(k_0)]
+2[q_\mu(k)-q_\mu(k_0)]'r_T(k)
+2q_\mu(k_0)'[r_T(k)-r_T(k_0)].\notag
\end{align}

We first bound \(D_T(k)\). With \(z_{0,T}=k_0/T\),
\begin{equation}\label{eq:date_mean_cusum}
q_\mu(k)=-\frac1{\sqrt T}
\begin{cases}
k(1-z_{0,T})\Delta,&k\leq k_0,\\
(T-k)z_{0,T}\Delta,&k>k_0.
\end{cases}
\end{equation}
Consequently,
\[
D_T(k)=
\begin{cases}
-\dfrac{(k_0-k)(k_0+k)}{T}(1-z_{0,T})^2\|\Delta\|_2^2,
&k\leq k_0,\\[4pt]
-\dfrac{(k-k_0)(2T-k-k_0)}{T}z_{0,T}^2\|\Delta\|_2^2,
&k>k_0.
\end{cases}
\]
Since \((k_0+k)/T\geq z_{0,T}\) in the first case and
\((2T-k-k_0)/T\geq1-z_{0,T}\) in the second,
\(z_{0,T}\to z_0\in(0,1)\) gives a constant \(c>0\) such that,
for all sufficiently large \(T\),
\begin{equation}\label{eq:date_deterministic_bound}
D_T(k)\leq-c|k-k_0|,\qquad 1\leq k<T.
\end{equation}
Equation \eqref{eq:date_mean_cusum} also gives
\begin{equation}\label{eq:date_mean_increment}
\|q_\mu(k)-q_\mu(k_0)\|_2
\leq\frac{|k-k_0|}{\sqrt T}\|\Delta\|_2,\qquad
\|q_\mu(k_0)\|_2\leq\frac{\sqrt T}{4}\|\Delta\|_2.
\end{equation}

We next bound \(R_T(k)\) away from \(k_0\).
For an integer \(M\geq1\), define
\[
\mathcal I_{T,M}=\{k\in\{1,\ldots,T-1\}:|k-k_0|>M\}.
\]
We first bound \(q_\varepsilon\) and its increments.
Write \(S_n=\sum_{t=1}^n\varepsilon_t\) and put
\(A_T=T^{-1}\max_{0\leq n\leq T}\|S_n\|_2\).
Lemma \ref{lem:mixingHR} gives \(A_T=O_P(T^{-1/2})\). Then
\[
\max_{1\leq k<T}\|q_\varepsilon(k)\|_2
=\frac1{\sqrt T}\max_{1\leq k<T}\|S_k-(k/T)S_T\|_2
\leq2\sqrt T A_T=O_P(1).
\]
For the increments,
\[
q_\varepsilon(k)-q_\varepsilon(k_0)
=\frac1{\sqrt T}\bigg[S_k-S_{k_0}-\frac{k-k_0}{T}S_T\bigg].
\]
Put \(H_{T,M}=\max_{k\in\mathcal I_{T,M}}
\|S_k-S_{k_0}\|_2/|k-k_0|\).
For \(k\in\mathcal I_{T,M}\), the triangle inequality gives
\[
\frac{\|q_\varepsilon(k)-q_\varepsilon(k_0)\|_2}{|k-k_0|}
\leq\frac1{\sqrt T}\bigg[
\frac{\|S_k-S_{k_0}\|_2}{|k-k_0|}+\frac{\|S_T\|_2}{T}\bigg]
\leq\frac{H_{T,M}+A_T}{\sqrt T}.
\]
Applying the forward and reverse inequalities of Lemma
\ref{lem:mixingHR} at \(k_0\) gives, for every \(\lambda>0\),
\begin{equation}\label{eq:date_increment_probability}
P(H_{T,M}>\lambda)
\leq P\bigg(\sup_{h\geq M}\frac1h
\bigg\|\sum_{t=1}^h\varepsilon_{k_0+t}\bigg\|_2>\lambda\bigg)
+P\bigg(\sup_{h\geq M}\frac1h
\bigg\|\sum_{t=1}^h\varepsilon_{k_0-t+1}\bigg\|_2>\lambda\bigg)
\leq\frac{2L}{\lambda^2M},
\end{equation}
where \(L\) does not depend on \(T\) or \(M\).
In particular, \(H_{T,M}=O_P(1)\) for each fixed \(M\).

Let \(C_g=\sup_{u\in[0,1]}\|g(u)\|_2\). Since
\(q_g(k)=T^{-1}[\sum_{t=1}^k g_t-(k/T)\sum_{t=1}^T g_t]\),
\[
\max_{1\leq k<T}\|q_g(k)\|_2\leq2C_g,\qquad
\|q_g(k)-q_g(k_0)\|_2\leq\frac{2C_g}{T}|k-k_0|.
\]
Since \(r_T=q_\varepsilon+q_g\), the bounds for their norms and
increments give, respectively,
\begin{equation}\label{eq:date_remainder_process_bounds}
\begin{gathered}
B_T:=\max_{1\leq k<T}\|r_T(k)\|_2
\leq2\sqrt T A_T+2C_g=O_P(1),\\
\max_{k\in\mathcal I_{T,M}}
\frac{\|r_T(k)-r_T(k_0)\|_2}{|k-k_0|}
\leq\frac{H_{T,M}+A_T}{\sqrt T}+\frac{2C_g}{T}.
\end{gathered}
\end{equation}
Applying the Cauchy--Schwarz inequality to the three terms in the
last line of \eqref{eq:date_remainder_identity}, in the same order, and using
\eqref{eq:date_mean_increment} and
\eqref{eq:date_remainder_process_bounds} gives
\begin{align}
\max_{k\in\mathcal I_{T,M}}\frac{|R_T(k)|}{|k-k_0|}
&\leq2B_T\bigg(\frac{H_{T,M}+A_T}{\sqrt T}+\frac{2C_g}{T}\bigg)
+\frac{2\|\Delta\|_2B_T}{\sqrt T}
+\frac{\sqrt T}{2}\|\Delta\|_2
\bigg(\frac{H_{T,M}+A_T}{\sqrt T}+\frac{2C_g}{T}\bigg)\notag\\
&=\frac{\|\Delta\|_2}{2}H_{T,M}+o_P(1)
\label{eq:date_remainder_bound}
\end{align}
for each fixed \(M\). The first two summands are
\(O_P(T^{-1/2})\), since \(A_T=O_P(T^{-1/2})\),
\(B_T=O_P(1)\), and \(H_{T,M}=O_P(1)\).

Finally, fix \(M\geq1\). On the event
\(|\widehat k_Q-k_0|>M\), the maximizing property gives
\(\|q(\widehat k_Q)\|_2^2\geq\|q(k_0)\|_2^2\).
Hence, by \eqref{eq:date_criterion_difference} and
\eqref{eq:date_deterministic_bound}, for all sufficiently large \(T\),
\[
\frac{R_T(\widehat k_Q)}{|\widehat k_Q-k_0|}
\geq\frac{-D_T(\widehat k_Q)}{|\widehat k_Q-k_0|}
\geq c.
\]
Consequently,
\[
\begin{aligned}
\limsup_{T\to\infty}P(|\widehat k_Q-k_0|>M)
&\leq\limsup_{T\to\infty}P\bigg(\max_{k\in\mathcal I_{T,M}}
\frac{|R_T(k)|}{|k-k_0|}\geq c\bigg)\\
&\leq\limsup_{T\to\infty}P(H_{T,M}>c/\|\Delta\|_2)\\
&\leq\frac{2L\|\Delta\|_2^2}{c^2M}.
\end{aligned}
\]
For the second inequality, \eqref{eq:date_remainder_bound} shows
that, on \(H_{T,M}\leq c/\|\Delta\|_2\), the leading term is
at most \(c/2\). The probability that the \(o_P(1)\) remainder
is at least \(c/2\) tends to zero. The last inequality follows
from \eqref{eq:date_increment_probability}.
Letting \(M\to\infty\) proves \(\widehat k_Q-k_0=O_P(1)\).
Since \(|\widehat z_Q-z_0|\leq(|\widehat k_Q-k_0|+1)/T\),
we also obtain \(\widehat z_Q-z_0=O_P(T^{-1})\).
\end{proof}
\clearpage
\bibliographystyle{ecta}
\bibliography{references}

\end{document}